\documentclass[preprint,12pt,authoryear]{elsarticle}
\usepackage{amsmath,amssymb,amsthm,bm,booktabs,graphicx}
\usepackage{microtype}
\usepackage{float}
\usepackage[font=small,labelfont=bf,labelsep=period,singlelinecheck=false]{caption}
\usepackage{xcolor}
\definecolor{LinkBlue}{RGB}{22,67,103}
\usepackage[unicode,bookmarksnumbered,bookmarksopen=false,colorlinks=true,
 linkcolor=LinkBlue,citecolor=LinkBlue,urlcolor=LinkBlue]{hyperref}
\usepackage{bookmark}
\bibpunct{(}{)}{;}{a}{,}{,}

\allowdisplaybreaks[2]
\newcommand{\E}{\mathrm E}
\renewcommand{\Pr}{\mathop{\mathrm P}\nolimits}
\newcommand{\R}{\mathbb R}
\newcommand{\I}{\mathbf I}
\newcommand{\Sig}{\boldsymbol{\Sigma}}
\newcommand{\D}{\bm\delta}
\newcommand{\tp}{\xrightarrow{\mathrm P}}
\newcommand{\td}{\xrightarrow{\mathrm d}}
\newcommand{\PP}{\mathcal P}
\newcommand{\op}{\mathrm{op}}
\newcommand{\ind}{\mathbf 1}
\newcommand{\RR}{\mathbf R}
\newcommand{\hh}{\widehat}
\newcommand{\vv}{\bm v}
\newcommand{\uu}{\bm u}
\newcommand{\avec}{\bm a}
\newcommand{\xx}{\bm x}
\newcommand{\Ga}{\bm G}
\newcommand{\ww}{\bm w}
\newcommand{\bb}{\bm b}
\newcommand{\U}{\bm U}
\newcommand{\Y}{\bm Y}
\newcommand{\Fbar}{\bar\Phi}
\newcommand{\calT}{\mathcal T}
\DeclareMathOperator{\diag}{diag}
\DeclareMathOperator{\tr}{tr}
\DeclareMathOperator{\Var}{Var}

\newcommand{\mJ}{\mathbf J}
\newcommand{\mA}{\mathbf A}
\newcommand{\mB}{\mathbf B}
\newcommand{\mC}{\mathbf C}
\newcommand{\mD}{\mathbf D}
\newcommand{\mE}{\mathbf E}
\newcommand{\mF}{\mathbf F}
\newcommand{\mG}{\mathbf G}
\newcommand{\mH}{\mathbf H}
\newcommand{\mK}{\mathbf K}
\newcommand{\mL}{\mathbf L}
\newcommand{\mM}{\mathbf M}
\newcommand{\mO}{\mathbf O}
\newcommand{\mP}{\mathbf P}
\newcommand{\mQ}{\mathbf Q}
\newcommand{\mS}{\mathbf S}
\newcommand{\mU}{\mathbf U}
\newcommand{\mV}{\mathbf V}
\newcommand{\mW}{\mathbf W}
\newcommand{\mX}{\mathbf X}
\newcommand{\mZ}{\mathbf Z}
\newcommand{\Om}{\boldsymbol{\Omega}}
\theoremstyle{plain}
\newtheorem{theorem}{Theorem}

\newtheorem{proposition}{Proposition}
\newtheorem{lemma}{Lemma}
\newtheorem{corollary}{Corollary}

\theoremstyle{definition}

\newtheorem{example}{Example}
\newtheorem{assumption}{Assumption}

\newcommand{\preprintdoi}[1]{\href{https://doi.org/10.48550/arXiv.#1}{\nolinkurl{10.48550/arXiv.#1}}}
\hypersetup{pdftitle={Projected Hettmansperger–Randles Tests for High-Dimensional Two-Sample Problems},pdfauthor={Ping Zhao},
 pdfsubject={High-dimensional two-sample testing under strong dependence},
 pdfkeywords={Cauchy combination, elliptical distribution, Gaussian approximation, random projection, spatial median}}
\begin{document}
\hypersetup{linkcolor=LinkBlue,citecolor=LinkBlue,urlcolor=LinkBlue}
\pdfbookmark[0]{Projected Hettmansperger–Randles Tests for High-Dimensional Two-Sample Problems}{article-title}
\begin{frontmatter}
\title{Projected Hettmansperger--Randles Tests for High-Dimensional Two-Sample Problems}
\author{Ping Zhao\corref{cor}}
\ead{zhaoping@tiangong.edu.cn}
\cortext[cor]{Corresponding author.}
\affiliation{organization={School of Mathematical Sciences, Tiangong University},
             addressline={399 Binshuixi Road, Xiqing District},
             city={Tianjin}, postcode={300387}, country={China}}
\begin{abstract}
We consider the problem of testing the equality of two high-dimensional mean vectors under elliptical distributions. We propose a robust test by combining the Hettmansperger--Randles estimator with random projections. When the projection dimension grows proportionally to the sample size, we establish the joint asymptotic distributions of the projected test statistics under the null and local alternatives. Our theoretical results require no uniform bounds on the eigenvalues of the covariance matrix, allowing for strong dependence among coordinates. We further investigate the effect of strong common factors on the asymptotic power of the proposed test. To accommodate sparse alternatives, we develop a maximum-type test based on spatial medians and establish the validity of a sign bootstrap procedure. The two tests are combined using the Cauchy combination method. Simulation studies demonstrate that the proposed tests exhibit substantial power advantages under strong dependence and heavy-tailed distributions.
\end{abstract}
\end{frontmatter}

\section{Introduction}
Testing the equality of two high-dimensional mean vectors is a fundamental problem in comparing populations measured on many related variables. In a gene expression study, a primary question is whether a biological pathway shows a systematic difference between patients and controls. A change shared by many genes can be difficult to detect in separate analyses of individual genes. A change confined to a few genes can be obscured by variation in the rest of the pathway. A global test should be sensitive to both patterns and account for the dependence among the measurements. These requirements are particularly important when the number of variables exceeds the available degrees of freedom and the sample covariance matrix in Hotelling's $T^2$ test is singular.

Tests based on sample means differ in how they aggregate the coordinate differences. Sum-type tests accumulate squared differences across coordinates. For example, \citet{bs} corrected the squared Euclidean distance between the two sample means for its noise contribution. Such aggregation is effective when many small changes contribute to the total signal. For sparse alternatives, \citet{clx} studied maxima of standardized coordinate differences, both directly and after a precision transformation. Since the number of affected coordinates is usually unknown, \citet{fjll} combined sum-type and maximum-type tests using their asymptotic independence. \citet{xu2016} developed an adaptive test that combines several finite powers of the mean differences with a maximum, allowing for intermediate degrees of sparsity.

Random projection provides a way to incorporate covariance information in a quadratic test. \citet{lopes} mapped both samples into the same lower-dimensional space and applied Hotelling's test there. Inverting the projected covariance discounts variation along directions of high variability. This adjustment can be particularly useful when a strong common factor accounts for much of the variation and the mean difference is nearly orthogonal to its loading vector. \citet{lan} exploited this feature in testing asset pricing models with nonsparse idiosyncratic covariance. Since the amount of signal retained varies across projections, \citet{ouyang} aggregated projected Hotelling probabilities by the Cauchy rule of \citet{liu} and considered a screening term for power enhancement \citep{fan}.

Heavy tails can reduce the power of these mean-based tests. An observation with a large radial component can have a substantial effect on both the sample mean and the sample covariance, even after projection. Spatial signs reduce this sensitivity by using the direction of a residual. For two-sample location problems, \citet{feng} constructed a scale-invariant test from cross-products of spatial signs, \citet{liwz} corrected the null calibration of a spatial-sign statistic, and \citet{fzl} developed a related spatial-rank test. \citet{czl} used one subsample to estimate a projection direction for weighted spatial signs and the remaining observations to test the projected location contrast. Spatial medians provide a complementary approach to sparse alternatives. \citet{cheng} established Gaussian and bootstrap approximations for a spatial median, and \citet{clp} developed a maximum of standardized differences between group medians with a residual sign bootstrap. Related work combines spatial-sign sums and maxima \citep{maxsum}, contrasts spatial medians across candidate change points \citep{cp} and aggregates several norms of a spatial median \citep{agg}.

We combine random projection with the joint location and shape estimator of \citet{hr}. Under our elliptical model the center is the population mean. The Hettmansperger--Randles (HR) equations estimate location and shape by standardizing the first two empirical moments of spatial signs. Recent work has developed a high-dimensional HR estimator and a quadratic one-sample test \citep{yan}, as well as a combination of regularized one-sample tests \citep{zhao}. We first project the observations onto independent random subspaces. In each subspace we fit two locations and a common shape, form a quadratic statistic from the fitted location difference and combine the resulting probabilities across projections by the Cauchy rule. An isolated coordinate shift can be spread over many projected coordinates. We therefore retain the original coordinates for a second test based on the largest absolute standardized difference between the two spatial medians.

Our first contribution is a joint distribution theory for the projected HR statistics under the null and local alternatives when the projection dimension is proportional to sample size. Estimating both centers changes the leading centering of the quadratic statistic. Existing concentration results for scatter estimation treat the center as fixed \citep{romanov}. We derive the correction for estimating both centers and express the dependence between projections through the overlap of their whitened spaces. The resulting power formula separates the variation shared by the tests from the signal retained by each projection. The projected analysis allows the largest covariance eigenvalue to diverge and the smallest to approach zero.

Our second contribution concerns inference for the spatial median maximum under strong dependence. We estimate the full derivative of the spatial median equations and establish validity of a residual sign bootstrap that refits both medians and their standard errors. We give a sufficient condition for asymptotic agreement with the sign bootstrap test of \citet{clp}. Under equicorrelation, the same scale factor enters the statistic and its critical value. With unequal correlation blocks, the relative power of the two tests depends on which block carries the signal. Finally, we establish consistency and derive local power bounds for the weighted Cauchy combination without assuming independence of its components.

Section~\ref{sec:method} derives the null distribution and power of the projected HR test. Section~\ref{sec:sm} develops the spatial median maximum, its sign bootstrap and the combined test. Section~\ref{sec:mc} reports the simulation results. Section~\ref{sec:data} compares the mean leaf outlines of two OSULeaf classes. Section~\ref{sec:end} concludes. Appendices~\ref{sec:hdfit}--\ref{app:joint} contain all proofs.

\emph{Notation.} Vectors are columns. We use $\|\cdot\|$ for Euclidean length, $\|\cdot\|_{\op}$ and $\|\cdot\|_{\rm F}$ for operator and Frobenius norms, $\tr$ for trace, and $\I_j$ for the identity of order $j$. The standard normal distribution and survival functions are $\Phi$ and $\Fbar$, and $z_u=\Phi^{-1}(u)$. Put $\U(\xx)=\xx/\|\xx\|$ for $\xx\ne\bm0$ and $\U(\bm0)=\bm0$.

\section{Projected HR test}\label{sec:method}
\subsection{Model and test statistic}\label{sec:hrstat}
Consider two samples $\bm X_{gi}$ with locations $\bm\mu_g$, $i\in\{1,\ldots,n_g\}$ and $g\in\{1,2\}$. Put $\D=\bm\mu_1-\bm\mu_2$. We test $H_0:\D=\bm0$ against $H_1:\D\ne\bm0$. Define
\begin{gather*}
 N=n_1+n_2,\qquad n=N-2,\qquad m=n_1n_2/N,\\ \tau_g=n_g/N,\qquad \avec=(\sqrt{m/n_1},-\sqrt{m/n_2})^{\top}.
\end{gather*}
\begin{assumption}\label{a:model}
The observations are independent with
$\bm X_{gi}=\bm\mu_g+R_{gi}\Sig^{1/2}\bm V_{gi}$, where $\Sig=(\sigma_{jr})\succ0$.
The pairs $(R_{gi},\bm V_{gi})$ are identically distributed. The positive radius $R$ is independent of the uniform direction $\bm V$ on the unit sphere in $\R^p$. For $s=\sqrt p/R$ and some $\eta>0$,
\[
 \E s^{-2}=1,\qquad \sup_p\E(s^{4+\eta}+s^{-2-\eta})<\infty .
\]
\end{assumption}
\begin{assumption}\label{a:dim}
As $N\to\infty$, $\tau_1\to\tau\in(0,1)$, $k\le p$ and $c=k/N\to c_*\in(0,1)$. For fixed $B\ge1$, the $k\times p$ matrices $\mA_1,\ldots,\mA_B$ have mutually independent standard normal entries, independent of the observations. Write $\PP=(\mA_1,\ldots,\mA_B)$.
\end{assumption}
The moment bounds apply for all sufficiently large $p$. The normalization makes $\Sig$ the covariance. Its largest eigenvalue may diverge and its smallest may approach zero at arbitrary rates. The moment bounds allow covariance-standardized multivariate $t$ laws with any fixed degrees of freedom greater than two. The inverse moment controls the largest fitted weights and the fluctuations of their second moments. Put $q=1-c$. In particular, $k=\lfloor n/2\rfloor$ gives $c_*=1/2$. We use the actual $c$ throughout. The finite-sample construction takes $n_g\ge2$ and $2\le k\le N-3$ for the sign correction and the deletion pilot. Both hold eventually.

For each projection, fit two HR centers $\hh{\bm\theta}_{gb}$ and a common shape $\hh{\mS}_b\succ0$ of trace $k$ to $\Y_{gib}=\mA_b\bm X_{gi}$. For standardized residuals $\bm e_{gib}=\hh{\mS}_b^{-1/2}(\Y_{gib}-\hh{\bm\theta}_{gb})$ and $\hh{\uu}_{gib}=\U(\bm e_{gib})$, solve
\begin{equation}\label{eq:hr}
 \sum_i\hh{\uu}_{gib}=\bm0\quad(g=1,2),\qquad
 \frac{k}{N}\sum_{g,i}\hh{\uu}_{gib}\hh{\uu}_{gib}^{\top}=\I_k .
\end{equation}
These equations extend the full HR update of \citet[Algorithm~1]{yan} to two groups. Appendix~\ref{sec:hdfit} specifies a local root using observable distances. Write $\hh{\D}_b=\hh{\bm\theta}_{1b}-\hh{\bm\theta}_{2b}$ and $\hh\zeta_b=N^{-1}\sum_{g,i}\|\bm e_{gib}\|^{-1}$. Following the quadratic form of \citet[Eq.~(6)]{yan}, put
\begin{equation}\label{eq:wald}
 T_b=f_k\,m k\,\hh\zeta_b^2\,\hh{\D}_b^{\top}\hh{\mS}_b^{-1}\hh{\D}_b,\qquad f_k=(1-1/k)^2 .
\end{equation}
The factor $f_k$ is the squared finite-dimensional derivative correction for the spatial sign. It cancels from the studentized statistic. Rescaling $\hh{\mS}_b$ preserves both $T_b$ and the normalized weights $w_{gib}^{\,\circ}=\|\bm e_{gib}\|^{-1}/\hh\zeta_b$.

Define the within-group moments and the overall relative variance of inverse residual lengths by
\[
 u_{gb}=n_g^{-1}\sum_i w_{gib}^{\,\circ},\qquad
 v_{gb}=n_g^{-1}\sum_i (w_{gib}^{\,\circ})^2,\qquad
 \hh r_b=\sum_g\tau_g v_{gb}-1.
\]
The centering, scale and marginal probability are
\begin{align}
 \hh M_b&=\frac{k}{q}\sum_{g=1}^2\frac{a_g^2}{q u_{gb}^2+c v_{gb}},
 &\hh S_b&=\sqrt{\frac{2k}{q^3}}\frac{1+c^2\hh r_b}{(1+c\hh r_b)^2},\label{eq:cs}\\
 Z_b&=\frac{T_b/f_k-\hh M_b}{\hh S_b}, &p_b&=\Fbar(Z_b).\label{eq:zb}
\end{align}
The two group moments in $\hh M_b$ account for the estimation of separate locations. The overall moment suffices for $\hh S_b$.

Following \citet{ouyang}, we combine the $B$ projection probabilities with equal weights. The Cauchy combination of projected HR tests (CHR) uses the statistic
\begin{equation}\label{eq:comb}
 C=B^{-1}\sum_{b=1}^B\cot(\pi p_b).
\end{equation}
The analytic rule rejects for $C\ge t_\alpha=\cot(\pi\alpha)$. The fitted null distribution in Section~\ref{sec:null} accounts for dependence across projections.

\subsection{Joint null distribution and calibration}\label{sec:null}
Define population quantities, which may depend on $p$,
\begin{gather*}
 \mu=\E s,\quad \nu=\E s^2,\quad r=\nu/\mu^2-1,\\
 D=1+cr,\quad H=1+c^2 r,\quad
 M_0=\frac{c}{qD},\quad S_0^2=\frac{2c H^2}{q^3D^4}.
\end{gather*}
For a projection $\mA_b$, put $\boldsymbol\Lambda_b=\mA_b\Sig\mA_b^{\top}$ and $\mQ_b=\boldsymbol\Lambda_b^{-1/2}\mA_b\Sig^{1/2}$. The rows of $\mQ_b$ are orthonormal almost surely. Define
\begin{equation}\label{eq:overlap}
 \omega_{bh}=\frac1k\|\mQ_b\mQ_h^{\top}\|_{\rm F}^2,\qquad
 R_{bh}=\frac{q\,\omega_{bh}}{1-c\omega_{bh}},\qquad \RR=(R_{bh})_{b,h\le B}.
\end{equation}
Here $\omega_{bh}$ is the mean squared cosine of the principal angles between the two whitened row spaces. It ranges from zero for orthogonal spaces to one for identical spaces.

Let $\hh{\mU}_b$ have rows $\hh{\uu}_{gib}^{\top}$ in common sample order. Put
\begin{equation}\label{eq:rest}
 \mP_b=(k/N)\hh{\mU}_b\hh{\mU}_b^{\top},\qquad
 \hh R_{bh}=\frac{\tr(\mP_b\mP_h)/N-c^2}{cq},\qquad
 \hh{\RR}=(\hh R_{bh})_{b,h\le B}.
\end{equation}
Each $\mP_b$ is a rank-$k$ orthogonal projector with diagonal $c$. The necessary condition $c\le 1-1/n_g$ for each $g$ holds eventually under Assumption~\ref{a:dim} (Appendix~\ref{sec:hdfit}). The matrix $\hh{\RR}$ is the Gram matrix of the unit Frobenius norm matrices $(\mP_b-c\I_N)/\sqrt{Ncq}$. Write $\Pr_{\mC}$ for probabilities under $\Ga\sim N_B(\bm0,\mC)$ and $Q_\alpha(\mC)$ for the upper $\alpha$-quantile of
\[
 \calT(\Ga)=B^{-1}\sum_b\cot\{\pi\Fbar(G_b)\}.
\]
With $\bm Z=(Z_1,\ldots,Z_B)^{\top}$, the statistic in \eqref{eq:comb} equals $\calT(\bm Z)$. The fitted CHR test rejects for $C\ge Q_\alpha(\hh{\RR})$. Its $p$-value is the $B$-dimensional Gaussian probability
\begin{equation}\label{eq:pr}
 P_r=\Pr_{\hh{\RR}}\{\calT(\Ga)\ge C\}.
\end{equation}

\begin{theorem}\label{th:null}
Under Assumptions~\ref{a:model} and~\ref{a:dim} and $H_0$, $\hh M_b/N=M_0+O_{\mathrm P}(N^{-1/2})$, $\hh S_b/\sqrt N=S_0+O_{\mathrm P}(N^{-1/2})$ and $\|\hh{\RR}-\RR\|_{\op}\tp0$. Moreover,
\[
 \sup_{\xx\in\R^B}\left|\Pr(\bm Z\le\xx\mid\PP)-\Pr_{\RR}(\Ga\le\xx)\right|\tp0,\quad
 T_b/(k f_k)=1/(qD)+O_{\mathrm P}(N^{-1/2}).
\]
\end{theorem}
The fluctuation of $\hh M_b$ can be of order $\sqrt N$. It is only $O_{\mathrm P}(1)$ for a constant radius or Gaussian errors. At $c_*=1/2$ the limiting ratio $T_b/k$ is $2$ for Gaussian observations and $4/(1+3\pi/8)$ for standardized $t_3$ observations. Theorem~\ref{th:raw} gives the variance with deterministic centering.

\begin{theorem}\label{th:size}
Under Assumptions~\ref{a:model} and~\ref{a:dim} and $H_0$, for fixed $0<\alpha<1$,
\[
 \Pr\{C\ge Q_\alpha(\hh{\RR})\}\to\alpha,\qquad
 \lim_{\alpha\downarrow0}\limsup_{N\to\infty}|\Pr(C\ge t_\alpha)/\alpha-1|=0 .
\]
If $\omega_{bh}\tp0$ for each $b\ne h$, then $\Pr(C\ge t_\alpha)\to\alpha$ at fixed $\alpha$.
\end{theorem}
The Cauchy tail approximation holds uniformly over the projection overlaps. The fitted calibration also applies when the limiting correlation matrix is singular.

To calibrate \eqref{eq:zb}, generate all $L(n_1+n_2)$ reference observations independently from $N_k(\bm0,\I_k)$, independently of the data and projections. Form $L$ pairs of samples of sizes $n_1$ and $n_2$. Compute $Z^0_1,\ldots,Z^0_L$ by the same HR fit and studentization. Use
\begin{equation}\label{eq:ref}
 \widetilde p_b=\frac{1/2+\sum_{j=1}^L\ind\{Z^0_j\ge Z_b\}}{L+1}.
\end{equation}
Use one table for all $B$ projections. Let $\widetilde C$ denote \eqref{eq:comb} with $p_b$ replaced by $\widetilde p_b$, retaining the fitted Gaussian reference. For Gaussian errors the null law of an individual score computed in isolation is pivotal. If any projected fit fails, we assign CHR a $p$-value of $1/2$ under either calibration. Under the elliptical model the two Cauchy statistics differ by $o_{\mathrm P}(1)$ under $H_0$ and bounded local shifts as $N,L\to\infty$ (Proposition~\ref{prop:table} in Appendix~\ref{sec:calibration}).

\subsection{Distribution under alternatives and power}\label{sec:power}
Write $\bm d_b=\boldsymbol\Lambda_b^{-1/2}\mA_b\D$, $\Delta_b=\|\bm d_b\|$ and $\lambda_b=m\Delta_b^2/N$. To state the law of the original quadratic form, define
\begin{align*}
 \xi_g(s)&= M_0\left\{\frac{2(s-\mu)}{\mu}-
 \frac{a_g^2}{\tau_g}\frac{2q\mu(s-\mu)+c(s^2-\nu)}{\mu^2D}\right\},\\
 V(\lambda)&=\frac{2}{q^3}
 \left(\frac{cH^2}{D^4}+\frac{2\lambda\mu^2 H}{D^2}+\lambda^2\mu^4\right)
 +\sum_g\tau_g\E\left\{\xi_g(s)+\frac{2\lambda\mu}{q}(s-\mu)\right\}^2 .
\end{align*}
The first variance component arises from the Gaussian directions. The second comes from estimating the two centers and the overall scale with random radial weights.

\begin{theorem}\label{th:raw}
Under Assumptions~\ref{a:model} and~\ref{a:dim}, for any sequence of location differences and each $b$,
\[
 \sup_x\left|\Pr\left\{\left.
 \frac{T_b/f_k-N M_0-m\mu^2\Delta_b^2/q}{\sqrt{N V(\lambda_b)}}\le x
 \ \right|\PP\right\}-\Phi(x)\right|\tp0 .
\]
\end{theorem}
Under $H_0$, $V(0)=S_0^2+\sum_g\tau_g\E\xi_g(s)^2$. Subtracting $\hh M_b$ removes the second term to first order. To describe local power write
\begin{equation}\label{eq:eta}
 \kappa=\mu^2D^2/H,\qquad
 h_b=\frac{m\Delta_b^2\sqrt q}{\sqrt{2k}}\kappa,\qquad
 \bm h=(h_1,\ldots,h_B)^{\top} .
\end{equation}
In the following statement $(a,\hh a)$ is either $(t_\alpha,t_\alpha)$ or $(Q_\alpha(\RR),Q_\alpha(\hh{\RR}))$, where $0<\alpha<1$.

\begin{theorem}\label{th:power}
Under Assumptions~\ref{a:model} and~\ref{a:dim}, if $\max_b h_b=O_{\mathrm P}(1)$, the joint approximation in Theorem~\ref{th:null} holds for $\bm Z-\bm h$, and
\begin{align*}
 \Pr(p_b\le\alpha\mid\PP)&=\Fbar(z_{1-\alpha}-h_b)+o_{\mathrm P}(1),\\
 \Pr(C\ge\hh a\mid\PP)&=\Pr_{\RR}\{\calT(\Ga+\bm h)>a\}+o_{\mathrm P}(1).
\end{align*}
If $\max_b h_b\tp\infty$, the test in \eqref{eq:comb} is consistent for either calibration.
\end{theorem}
Averaging the Gaussian probability over the projections gives unconditional power. When $c_*=1/2$, $h_b=(1+o(1))m\Delta_b^2\kappa/\sqrt{2N}$. Under normality, $\kappa\to1$. For covariance-standardized $t_{\nu_0}$ errors with $\nu_0>2$,
\[
 \mu=\sqrt{\frac{2}{\nu_0-2}}\frac{\Gamma((\nu_0+1)/2)}{\Gamma(\nu_0/2)}+O(p^{-1}),
 \qquad \nu=\frac{\nu_0}{\nu_0-2}+O(p^{-1}).
\]
For $\nu_0=3$ and $c_*=1/2$, the limiting value of $\kappa$ is approximately $2.89$. The ratio $\kappa$ compares the local shift with that for projected Hotelling under Gaussian sampling with the same covariance. The Cauchy power depends on both $\bm h$ and $\RR$.

\subsection{Power under a strong common factor}\label{sec:factor}
To study how the direction of a shift affects power, let $\Sig=\sigma^2(\I_p+\theta\vv\vv^{\top})$ with $\sigma>0$, $\|\vv\|=1$ and $\theta\ge0$. The parameters may vary with $p$. Put $\lambda_*=k/p$.
\begin{corollary}\label{co:spike}
Under Assumption~\ref{a:dim}, in this factor model, $\omega_{bh}=\lambda_*+o_{\mathrm P}(1)$ for $b\ne h$. For nonzero shifts,
\[
 \frac{\sigma^2\Delta_b^2}{\|\D\|^2}
 =\begin{cases}
 \lambda_*\{1+O_{\mathrm P}(k^{-1/2})\},&\vv^{\top}\D=0,\\
 \lambda_*(1+\theta\lambda_*)^{-1}\{1+O_{\mathrm P}(k^{-1/2})\},&\D\text{ parallel to }\vv .
 \end{cases}
\]
The bounds are uniform over $\theta\ge0$.
\end{corollary}
Thus the orthogonal shift in \eqref{eq:eta} is asymptotic to $m\sqrt{kq}\,\kappa\|\D\|^2/(\sqrt2 p\sigma^2)$. For a parallel shift the attenuation factor is $(1+\theta k/p)^{-1}$. In the equicorrelated model with off-diagonal correlation $\rho\ge0$ and unit marginal variances, $\vv=p^{-1/2}\bm1$, $\sigma^2=1-\rho$ and $\theta=p\rho/(1-\rho)$. A zero-sum contrast therefore benefits from decreasing residual variance. A common shift has a different detection boundary.

\begin{corollary}\label{co:oracle}
Under Assumptions~\ref{a:model} and~\ref{a:dim} in the factor model, if $\vv^{\top}\D=0$ and $m\sqrt k\|\D\|^2/(p\sigma^2)\to\infty$, the projected combination is consistent under either calibration. If the errors are Gaussian and additionally $(\sqrt p+m\|\D\|^2/\sigma^2)/\theta\to0$, the test based on $m\|\bar{\bm X}_1-\bar{\bm X}_2\|^2$ with its exact null critical value has limiting power $\alpha$.
\end{corollary}
For example, with fixed $0<\rho<1$ both requirements hold when $m\|\D\|^2/\sigma^2=p/k^{1/4}$. The gain derives from the orientation of the signal relative to the factor.

\section{A maximum test based on spatial medians}\label{sec:sm}
\subsection{Test statistic and Gaussian approximation}\label{sec:smstat}
A projection can spread an isolated shift over many coordinates. We therefore compare the two spatial medians in the original coordinates. Define
\[
 \hh{\bm\eta}_g=\arg\min_{\bm y\in\R^p}\sum_i\|\bm X_{gi}-\bm y\|,
 \quad \hh{\bm e}_{gi}=\bm X_{gi}-\hh{\bm\eta}_g,\quad
 \hh{\bm v}_{gi}=\U(\hh{\bm e}_{gi}).
\]
Pool the within-group residuals to estimate the derivative and the covariance of the influence vector,
\begin{equation}\label{eq:smcov}
 \hh{\mA}_s=\frac1N\sum_{g,i}
 \frac{\I_p-\hh{\bm v}_{gi}\hh{\bm v}_{gi}^{\top}}{\|\hh{\bm e}_{gi}\|},\quad
 \hh{\bm\psi}_{gi}=\hh{\mA}_s^{-1}\hh{\bm v}_{gi},\qquad
 \hh{\Om}=\frac1N\sum_{g,i}\hh{\bm\psi}_{gi}\hh{\bm\psi}_{gi}^{\top} .
\end{equation}
The spatial median test (SMT) uses the statistic
\begin{equation}\label{eq:smmax}
 M=\max_{j\le p}\frac{\sqrt m\,|\hh\eta_{1j}-\hh\eta_{2j}|}{\sqrt{\hh\Omega_{jj}}}.
\end{equation}
The full derivative accounts for common factors. A fit is regular if both medians are unique, all residuals are nonzero, $\hh{\mA}_s$ is invertible and every $\hh\Omega_{jj}$ is positive. Set the maximum to zero for an irregular fit. On an irregular original fit set all its bootstrap maxima to zero as well.
For a generic error $\bm e=\bm X_{gi}-\bm\mu_g$, let $\bm v_s=\U(\bm e)$,
$\mA_s=\E\{(\I_p-\bm v_s\bm v_s^{\top})/\|\bm e\|\}$, $\Om=\E(\mA_s^{-1}\bm v_s\bm v_s^{\top}\mA_s^{-1})$ and $\boldsymbol{\Gamma}=\mathrm{corr}(\Om)$. Define
\begin{gather*}
 b_j=\sqrt m\,\delta_j/\sqrt{\Omega_{jj}},\qquad
 F_{\bb}(x)=\Pr\{\|\Ga_s+\bb\|_\infty\le x\},\\
 \Ga_s\sim N_p(\bm0,\boldsymbol{\Gamma}),\qquad u_a=F_{\bm0}^{-1}(1-a).
\end{gather*}
\begin{assumption}\label{a:sm}
As $N\to\infty$, $p\to\infty$. With $L_p=\ln(2p)$, $\ell=\ln(pN)$ and $D_s^2=p\bm V^{\top}\Sig\bm V/\tr\Sig$, $\ell^9=o(N)$ and $\sup_p\E D_s^{-4-\eta}<\infty$ for some $\eta>0$.
\end{assumption}
This inverse moment controls the probability of very small lengths relative to the overall scale. For fixed $0\le\rho<1$ in the equicorrelation model, $D_s^2\ge1-\rho$ even when the leading eigenvalue grows linearly in $p$. We use this condition only for the spatial median approximation and results that invoke it.

\begin{theorem}\label{th:sm}
Suppose Assumptions~\ref{a:model} and~\ref{a:sm} hold and $\tau_1\to\tau\in(0,1)$. Under $H_0$ and under alternatives with $\|\bb\|_\infty=O(\sqrt\ell)$,
\[
 \sup_{x\in\R}|\Pr(M\le x)-F_{\bb}(x)|\to0 .
\]
If $\|\bb\|_\infty-\sqrt{2\ln(2p)}\to\infty$, then $M-\sqrt{2\ln(2p)}\tp\infty$.
\end{theorem}

\subsection{Sign bootstrap calibration and power}\label{sec:sb}
To calibrate SMT, let $\Pr_*$ denote probability conditional on the data and projections. Draw independent signs $\varepsilon_{gi}$ with $\Pr_*(\varepsilon_{gi}=1)=\Pr_*(\varepsilon_{gi}=-1)=1/2$ and set
\begin{equation}\label{eq:sb}
 \bm X_{gi}^*=\varepsilon_{gi}\hh{\bm e}_{gi},\qquad
 M^*=\max_{j\le p}\frac{\sqrt m\,|\hh\eta_{1j}^*-\hh\eta_{2j}^*|}
 {\sqrt{\hh\Omega_{jj}^*}},\qquad
 p_M^{\rm sb}=\Pr_*(M^*\ge M).
\end{equation}
One sign multiplies each residual vector. Conditional on the data, each signed residual is symmetric about zero. We refit both medians and recompute the pooled derivative and covariance in \eqref{eq:smcov} in every draw.

\begin{theorem}\label{th:sb}
Under Assumptions~\ref{a:model} and~\ref{a:sm} with $\tau_1\to\tau\in(0,1)$, for any sequence of location differences,
\[
 \sup_x|\Pr_*(M^*\le x)-F_{\bm0}(x)|\tp0 .
\]
Under $H_0$, $p_M^{\rm sb}\td\mathrm{Unif}(0,1)$. If $\|\bb\|_\infty=O(\sqrt\ell)$, then for each $0<a<1$,
\[
 \Pr(p_M^{\rm sb}\le a)=1-F_{\bb}(u_a)+o(1).
\]
If $\|\bb\|_\infty-\sqrt{2\ln(2p)}\to\infty$, then $p_M^{\rm sb}\tp0$.
\end{theorem}

\subsection{When the two spatial median maxima agree}\label{sec:sscompare}

We implement the two-sample maximum of \citet{clp} (CLP) with standardization exponent one. Its numerator agrees with \eqref{eq:smmax}. Write
\[
 \hh c_g=\frac1{n_g}\sum_i\|\hh{\bm e}_{gi}\|^{-1},\qquad
 \hh B_{gj}=\frac1{n_g}\sum_i\hh v_{gij}^2,\qquad
 \hh w_{\circ j}=\tau_2\frac{\hh B_{1j}}{\hh c_1^2}
             +\tau_1\frac{\hh B_{2j}}{\hh c_2^2}.
\]
Since $m/n_1=\tau_2$ and $m/n_2=\tau_1$, their statistic and sign bootstrap probability are
\begin{equation}\label{eq:ssmaximum}
 M_{\rm CLP}=\max_{j\le p}
 \frac{\sqrt m\,|\hh\eta_{1j}-\hh\eta_{2j}|}{\sqrt{\hh w_{\circ j}}},
 \qquad p_{\rm CLP}=\Pr_*(M_{\rm CLP}^*\ge M_{\rm CLP}).
\end{equation}
Using the same signs as SMT, we refit both medians and divide by $\sqrt{\hh w_{\circ j}^*}$ computed from the refitted residuals in each draw \citep[Eq.~(9)]{clp}. We apply the same irregular-fit convention to CLP, including a zero denominator in \eqref{eq:ssmaximum}. Under the common error law, put
\[
 c_\circ=\E\|\bm e\|^{-1},\qquad
 w_{\circ j}=\E v_{sj}^2/c_\circ^2,\qquad
 r_j=\sqrt{\Omega_{jj}/w_{\circ j}}.
\]
The ratio $r_j$ compares the standard error from the full derivative with that from the scalar $c_\circ$. A factor common to all coordinates rescales both the maximum and its bootstrap critical value.

\begin{corollary}\label{co:ssequiv}
Suppose Assumptions~\ref{a:model} and~\ref{a:sm} hold, $\tau_1\to\tau\in(0,1)$ and, for some deterministic $r_\circ=r_\circ(p,N)>0$,
\begin{equation}\label{eq:ssproportion}
 \Delta_r=\max_{j\le p}|r_j/r_\circ-1|=o(L_p^{-1}).
\end{equation}
Under $H_0$ both sign bootstrap probabilities converge in distribution to $\mathrm{Unif}(0,1)$. Under $H_0$ and alternatives with $\|\bb\|_\infty=O(\sqrt{L_p})$, for every fixed $0<\alpha<1$,
\begin{gather*}
 M_{\rm CLP}/r_\circ-M=o_{\mathrm P}(L_p^{-1/2}),\quad
 |p_{\rm CLP}-p_M^{\rm sb}|\tp0,\\
 \Pr\{\ind(p_{\rm CLP}\le\alpha)\ne\ind(p_M^{\rm sb}\le\alpha)\}\to0,\\
 \Pr(p_{\rm CLP}\le\alpha)=1-F_{\bb}(u_\alpha)+o(1).
\end{gather*}
\end{corollary}

For $\Sig=(1-\rho)\I_p+\rho\bm1_p\bm1_p^\top$ and fixed $0\le\rho<1$, we have $\Delta_r=0$. Here $r_\circ=p/(p-1)$ at $\rho=0$ and $r_\circ$ tends to a constant greater than one for $\rho>0$. Thus the calibrated tests agree to first order even when their population scales differ by a nonvanishing fraction. A second sufficient condition is $L_p\lambda_{\max}(\Sig)/\tr\Sig\to0$, which permits $r_\circ=1$. Appendices~\ref{sec:smapp} and~\ref{app:sscompare} establish these results and give the proof of the following example.

\begin{example}[Unequal correlation blocks]\label{ex:ssblocks}
Partition the coordinates into ten blocks $\mathcal I_t$ of sizes $p\pi_t$, where $p$ is a multiple of 20, $\pi_1=11/20$ and $\pi_2=\cdots=\pi_{10}=1/20$. For each observation take independent standard normals $Z_1,\ldots,Z_{10},\xi_1,\ldots,\xi_p$ and set
\begin{equation}\label{eq:ssblocks}
 e_j=W(Z_t+p^{-1}\xi_j),\qquad j\in\mathcal I_t .
\end{equation}
The independent positive scale $W$ has $\E W^2=1$ and $\E(W^{2+\eta}+W^{-4-\eta})<\infty$ for some $\eta>0$. This includes $W=1$. The ten largest eigenvalues of $\Sig$ grow linearly in $p$, and the others equal $p^{-2}$. Let $\gamma=1/\E(W^{-1})$. For $j\in\mathcal I_t$ the limiting scales satisfy
\begin{equation}\label{eq:ssblockscale}
 \begin{gathered}
 r_j\to r_{[t]},\qquad \sqrt{\Omega_{jj}}\to\gamma\omega_t,\\
 (r_{[t]},\omega_t)\simeq
 \begin{cases}
 (1.49186,1.05561),& t=1,\\
 (1.08047,1.04686),& 2\le t\le10 .
 \end{cases}
 \end{gathered}
\end{equation}
Let $\tau_1\to\tau\in(0,1)$ and $\ell^9=o(N)$ as $p,N\to\infty$. Under block shifts $\sqrt m\,\delta_j=\gamma\omega_t\theta_t$ for $j\in\mathcal I_t$ and fixed $\bm\theta\in\R^{10}$,
\[
 (M_{\rm CLP},M)\td
 \left(\max_{t\le10}r_{[t]}|G_t+\theta_t|,\ 
       \max_{t\le10}|G_t+\theta_t|\right),
\]
where the $G_t$ are independent standard normals. With shared signs, the joint conditional bootstrap law converges in probability to this law at $\bm\theta=\bm0$.

For each test write $\bm\zeta$ for the vector of acceptance half-widths on the standardized block coordinates. For $0<\alpha<1$, choose $q_{\rm CLP}$ and $q_{\rm SMT}$ so that
\begin{align*}
 \zeta_{{\rm CLP},t}&=q_{\rm CLP}/r_{[t]},\qquad \zeta_{{\rm SMT},t}=q_{\rm SMT},\qquad
 H_{\bm0}(\bm\zeta_{\rm CLP})=H_{\bm0}(\bm\zeta_{\rm SMT})=1-\alpha,\\
 H_{\bm\theta}(\bm\zeta)&=\prod_{t=1}^{10}\{\Phi(\zeta_t-\theta_t)-\Phi(-\zeta_t-\theta_t)\}.
\end{align*}
For each sign bootstrap test, the limiting power is $1-H_{\bm\theta}(\bm\zeta)$. Under $H_0$ the limiting probability of different decisions is
\[
 2\{1-\alpha-H_{\bm0}(\bm\zeta_{\rm CLP}\wedge\bm\zeta_{\rm SMT})\}>0,
\]
where $\wedge$ takes coordinatewise minima. At $\alpha=0.05$ this probability is approximately $0.0446$. CLP has half-width $2.191$ in the large block and $3.025$ in each small block. SMT has half-width $2.800$ throughout. For a shift of $2.5$ in one component of $\bm\theta$, the limiting powers of CLP and SMT are $0.630$ and $0.410$ in the large block, and $0.333$ and $0.410$ in a small block.
For any nonzero single-block shift of this form, CLP has higher limiting power in the large block and SMT in a small block.
\end{example}

\subsection{Weighted Cauchy combination of CHR and SMT}\label{sec:cc}
To detect both dispersed and sparse shifts, we combine the CHR $p$-value $P_r$ in \eqref{eq:pr} with the SMT $p$-value $P_s=p_M^{\rm sb}$ in \eqref{eq:sb}. For fixed $0<w<1$, the weighted Cauchy combination (CC) is
\begin{equation}\label{eq:outer}
 T=w\cot(\pi P_r)+(1-w)\cot(\pi P_s),\qquad
 P_{\rm C}=\tfrac12-\pi^{-1}\arctan T .
\end{equation}
We use $w=0.8$ for CHR and $1-w=0.2$ for SMT and reject when $P_{\rm C}\le\alpha$. Since $0<P_r<1$ by Lemma~\ref{lem:cont} in Appendix~\ref{sec:cauchy}, we extend \eqref{eq:outer} by continuity at $P_s=0$ and $P_s=1$.

For the local power analysis, write $r(x)=1/2-\arctan(x)/\pi$ and $y_\alpha(x)=(t_\alpha-wx)/(1-w)$. The power functions of CHR and SMT at level $r(x)$ are approximated by
\[
 \pi_r(x)=\E_{\PP}\Pr_{\RR}\{\calT(\Ga+\bm h)>Q_{r(x)}(\RR)\},\qquad
 \pi_s(x)=1-F_{\bb}(u_{r(x)}).
\]

\begin{theorem}\label{th:outer}
Suppose Assumptions~\ref{a:model}, \ref{a:dim} and~\ref{a:sm} hold. Fix $0<\alpha<1$ and $x\in\R$, and put $y=y_\alpha(x)$. Under local alternatives with $\max_b h_b=O_{\mathrm P}(1)$ and $\|\bb\|_\infty=O(\sqrt\ell)$,
\begin{equation}\label{eq:powerbounds}
 [\pi_r(x)+\pi_s(y)-1]_++o(1)\ \le\ \Pr(P_{\rm C}\le\alpha)\
 \le\ \min\{1,\pi_r(x)+\pi_s(y)\}+o(1).
\end{equation}
If $\max_b h_b\tp\infty$ or $\|\bb\|_\infty-\sqrt{2\ln(2p)}\to\infty$, then $P_{\rm C}\tp0$.
\end{theorem}

Thus CC inherits consistency from either a sufficiently strong projected contrast or a sufficiently large standardized coordinate shift.

\section{Simulation}\label{sec:mc}
We compare CHR, SMT and CC with nine benchmarks at the 5\% level.
\begin{itemize}
\setlength{\itemsep}{2pt}
\item BS uses the squared distance between the sample means after correcting for the contribution of sampling variation \citep{bs}.
\item CLX takes the largest squared standardized mean difference across the original coordinates, using the identity transformation and pooled marginal variances \citep{clx}.
\item LJW applies Hotelling's test after a single random projection \citep{lopes}.
\item OPXQ combines projected Hotelling probabilities by the Cauchy rule \citep{ouyang}.
\item OPXQ-PE adds a screening term for large standardized mean differences to OPXQ, with the screening coefficient set to one \citep{ouyang}.
\item XLWP adaptively combines the weighted sum-of-powers tests of orders one through six with the maximum test \citep{xu2016}.
\item FZW aggregates cross-products of spatial signs using leave-one-out location and diagonal scale estimates \citep{feng}.
\item CLP takes the largest standardized spatial median difference and refits the group scales in each sign bootstrap sample \citep{clp}.
\item CZL estimates a projection direction from spatial signs weighted by inverse radii using 40\% of each sample, then tests the projected difference on the remaining observations \citep{czl}.
\end{itemize}

CHR uses 50 independent Gaussian projections of dimension $k=\lfloor n/2\rfloor$, a marginal reference sample of size 100,000 and 1,999 Gaussian draws for joint calibration. SMT and CLP use the same 199 sign vectors. We use the midpoint convention in \eqref{eq:ref} for CHR, SMT and CLP, counting ties as exceedances. CC assigns weights 0.8 and 0.2 to CHR and SMT, respectively.

\begin{table}[!b]
\caption{Empirical size (\%) for Gaussian errors at the 5\% level. Each row uses 2,000 replications with $n_1=n_2=h$ and $k=h-1$.}\label{tab:sizeg}
\centering
\begingroup%
\footnotesize
\setlength{\tabcolsep}{1pt}\renewcommand{\arraystretch}{1.12}%
\begin{tabular*}{\linewidth}{@{\extracolsep{\fill}}rrr*{12}{r}@{}}
\toprule[.45pt]
$h$ & $p$ & $\rho$ & BS & CLX & LJW & OPXQ & OPXQ-PE & XLWP & FZW & CLP & CZL & CHR & SMT & CC\\
\midrule
25 & 100 & 0.0 & 5.75 & 10.20 & 5.25 & 7.50 & 35.30 & 11.75 & 3.85 & 4.00 & 4.70 & 4.20 & 4.25 & 4.30\\
 &  & 0.6 & 7.05 & 3.95 & 5.35 & 7.45 & 18.30 & 4.65 & 6.15 & 5.30 & 4.95 & 4.10 & 4.80 & 4.75\\
 &  & 0.9 & 6.95 & 1.10 & 5.20 & 7.60 & 10.05 & 3.85 & 6.05 & 6.65 & 5.15 & 4.00 & 5.45 & 5.45\\
\addlinespace[2pt]
25 & 200 & 0.0 & 5.60 & 11.70 & 4.50 & 6.05 & 34.75 & 14.35 & 3.75 & 4.70 & 5.05 & 3.75 & 4.65 & 4.35\\
 &  & 0.6 & 6.50 & 4.40 & 4.60 & 6.20 & 17.05 & 4.30 & 6.75 & 5.45 & 5.20 & 4.10 & 4.60 & 4.40\\
 &  & 0.9 & 6.55 & 0.70 & 4.70 & 6.35 & 8.00 & 3.45 & 6.85 & 7.05 & 5.75 & 3.95 & 6.20 & 5.15\\
\addlinespace[2pt]
40 & 100 & 0.0 & 5.05 & 7.20 & 4.30 & 7.75 & 22.35 & 8.90 & 4.30 & 5.00 & 5.60 & 3.50 & 4.95 & 4.00\\
 &  & 0.6 & 7.30 & 3.80 & 4.55 & 7.80 & 13.90 & 4.20 & 6.80 & 5.00 & 6.00 & 4.20 & 4.75 & 4.90\\
 &  & 0.9 & 7.05 & 1.05 & 4.55 & 7.55 & 9.10 & 3.95 & 7.05 & 6.35 & 5.60 & 4.15 & 5.75 & 5.15\\
\addlinespace[2pt]
40 & 200 & 0.0 & 6.00 & 9.00 & 4.90 & 7.45 & 22.85 & 11.10 & 5.00 & 5.55 & 5.60 & 4.10 & 5.60 & 5.05\\
 &  & 0.6 & 6.35 & 3.40 & 4.55 & 7.40 & 12.90 & 4.50 & 6.15 & 5.15 & 5.25 & 4.45 & 4.85 & 4.45\\
 &  & 0.9 & 6.55 & 0.50 & 4.50 & 7.65 & 8.70 & 4.10 & 6.10 & 5.95 & 4.95 & 4.30 & 5.30 & 4.75\\
\addlinespace[2pt]
50 & 100 & 0.0 & 6.05 & 7.10 & 5.70 & 7.95 & 18.80 & 8.05 & 5.25 & 5.20 & 4.90 & 4.80 & 5.10 & 5.30\\
 &  & 0.6 & 6.30 & 2.50 & 5.80 & 8.15 & 12.25 & 3.85 & 6.30 & 4.50 & 5.40 & 5.15 & 3.80 & 4.80\\
 &  & 0.9 & 6.35 & 0.55 & 5.80 & 8.15 & 8.95 & 3.45 & 6.35 & 5.55 & 4.90 & 5.20 & 4.55 & 5.00\\
\addlinespace[2pt]
50 & 200 & 0.0 & 5.35 & 7.25 & 5.40 & 6.55 & 16.65 & 9.10 & 4.50 & 3.90 & 4.80 & 4.15 & 3.85 & 4.55\\
 &  & 0.6 & 6.45 & 3.20 & 5.65 & 6.85 & 10.10 & 4.50 & 6.35 & 5.15 & 4.50 & 4.45 & 4.65 & 4.85\\
 &  & 0.9 & 6.85 & 0.70 & 5.60 & 7.00 & 7.90 & 4.50 & 6.95 & 5.85 & 4.60 & 4.10 & 5.00 & 4.90\\
\bottomrule[.45pt]
\end{tabular*}%
\endgroup%

\end{table}

Let $n_1=n_2=h$, $\bm\mu_2=\bm0$ and $\Sig_\rho=(1-\rho)\I_p+\rho\bm1_p\bm1_p^\top$. Both groups follow the same error law. We consider three laws with covariance $\Sig_\rho$,
\[
 N_p(\bm0,\Sig_\rho),\qquad t_{3,p}(\bm0,\Sig_\rho/3),\qquad
 0.9\,N_p(\bm0,\Sig_\rho/1.8)+0.1\,N_p(\bm0,9\Sig_\rho/1.8).
\]
The second distribution has three degrees of freedom. The mixture uses one component label per observation. The largest eigenvalue is $1+(p-1)\rho$. At fixed positive $\rho$, the covariance row sums of absolute powers grow linearly with $p$, beyond the range in Theorem~1 of \citet{clp}.

Tables~\ref{tab:sizeg}--\ref{tab:sizem} report the rejection frequencies under $H_0$ using each method's own calibration. Each entry uses 2,000 replications. The group sizes are $25$, $40$ and $50$, the dimensions are $100$ and $200$, and the correlations are $0$, $0.6$ and $0.9$.

\begin{table}[!b]
\caption{Empirical size (\%) for multivariate $t_3$ errors at the 5\% level. Each row uses 2,000 replications with $n_1=n_2=h$ and $k=h-1$.}\label{tab:sizet}
\centering
\begingroup%
\footnotesize
\setlength{\tabcolsep}{1pt}\renewcommand{\arraystretch}{1.12}%
\begin{tabular*}{\linewidth}{@{\extracolsep{\fill}}rrr*{12}{r}@{}}
\toprule[.45pt]
$h$ & $p$ & $\rho$ & BS & CLX & LJW & OPXQ & OPXQ-PE & XLWP & FZW & CLP & CZL & CHR & SMT & CC\\
\midrule
25 & 100 & 0.0 & 0.15 & 5.80 & 3.55 & 3.55 & 27.70 & 6.95 & 3.65 & 4.20 & 5.15 & 4.20 & 4.30 & 4.20\\
 &  & 0.6 & 6.25 & 2.65 & 4.20 & 4.05 & 14.35 & 12.80 & 6.20 & 5.85 & 4.65 & 3.85 & 5.35 & 4.75\\
 &  & 0.9 & 7.00 & 0.65 & 4.15 & 3.90 & 6.25 & 8.10 & 6.00 & 6.85 & 4.80 & 3.90 & 5.85 & 5.15\\
\addlinespace[2pt]
25 & 200 & 0.0 & 0.00 & 7.15 & 3.55 & 3.00 & 25.55 & 7.55 & 3.40 & 4.95 & 4.85 & 3.70 & 4.75 & 3.85\\
 &  & 0.6 & 5.40 & 2.35 & 3.85 & 3.25 & 11.75 & 11.65 & 6.85 & 5.85 & 4.80 & 3.45 & 5.30 & 4.00\\
 &  & 0.9 & 6.15 & 0.70 & 3.75 & 3.05 & 4.70 & 7.35 & 7.05 & 7.55 & 5.05 & 3.55 & 6.80 & 5.55\\
\addlinespace[2pt]
40 & 100 & 0.0 & 0.20 & 4.55 & 4.25 & 4.15 & 16.10 & 5.90 & 4.50 & 5.00 & 5.70 & 3.80 & 5.00 & 4.45\\
 &  & 0.6 & 6.40 & 2.15 & 4.30 & 4.25 & 9.20 & 8.85 & 6.65 & 5.40 & 5.95 & 4.00 & 5.10 & 4.90\\
 &  & 0.9 & 7.00 & 0.55 & 4.50 & 4.35 & 5.70 & 7.00 & 7.00 & 7.00 & 5.20 & 3.90 & 6.30 & 5.00\\
\addlinespace[2pt]
40 & 200 & 0.0 & 0.05 & 4.50 & 4.00 & 3.15 & 15.15 & 6.45 & 4.80 & 5.60 & 5.30 & 3.35 & 5.65 & 4.20\\
 &  & 0.6 & 6.95 & 1.95 & 4.15 & 3.00 & 7.35 & 9.30 & 6.20 & 5.45 & 4.65 & 4.05 & 5.20 & 3.90\\
 &  & 0.9 & 7.30 & 0.35 & 4.10 & 3.00 & 3.70 & 6.35 & 6.35 & 6.20 & 5.15 & 4.15 & 5.25 & 4.80\\
\addlinespace[2pt]
50 & 100 & 0.0 & 0.25 & 3.85 & 3.90 & 4.85 & 12.75 & 5.65 & 4.90 & 5.20 & 4.50 & 4.75 & 5.35 & 4.95\\
 &  & 0.6 & 5.90 & 1.85 & 4.25 & 4.30 & 7.55 & 8.15 & 6.20 & 4.50 & 5.00 & 5.10 & 4.10 & 4.90\\
 &  & 0.9 & 6.05 & 0.50 & 4.20 & 4.30 & 5.05 & 5.80 & 6.30 & 5.90 & 5.00 & 4.95 & 5.25 & 5.25\\
\addlinespace[2pt]
50 & 200 & 0.0 & 0.25 & 3.80 & 3.90 & 3.40 & 10.00 & 4.50 & 4.65 & 4.30 & 5.40 & 4.50 & 4.20 & 4.70\\
 &  & 0.6 & 5.90 & 1.95 & 4.20 & 3.25 & 6.40 & 8.45 & 6.35 & 5.00 & 4.35 & 4.00 & 4.90 & 5.00\\
 &  & 0.9 & 6.30 & 0.40 & 4.25 & 3.20 & 3.90 & 5.85 & 6.90 & 6.05 & 5.15 & 3.95 & 5.70 & 4.65\\
\bottomrule[.45pt]
\end{tabular*}%
\endgroup%

\end{table}

Under Gaussian errors, CC maintains size close to the nominal level across sample sizes and dimensions. CHR is slightly conservative, and SMT remains close to the target even under strong dependence. CZL also controls size well. CLX rejects less often as correlation increases, whereas screening inflates the size of OPXQ-PE most under weak dependence in small samples.

Under multivariate $t$ errors, CC stays close to the nominal level across the correlation settings. CHR controls size across the designs. SMT and CLP have nearly identical size at zero correlation, as Corollary~\ref{co:ssequiv} suggests. Under strong correlation, SMT reduces the overrejection seen with CLP. BS is conservative at zero correlation.

\begin{table}[!t]
\caption{Empirical size (\%) for normal mixture errors at the 5\% level. Each row uses 2,000 replications with $n_1=n_2=h$ and $k=h-1$.}\label{tab:sizem}
\centering
\begingroup%
\footnotesize
\setlength{\tabcolsep}{1pt}\renewcommand{\arraystretch}{1.12}%
\begin{tabular*}{\linewidth}{@{\extracolsep{\fill}}rrr*{12}{r}@{}}
\toprule[.45pt]
$h$ & $p$ & $\rho$ & BS & CLX & LJW & OPXQ & OPXQ-PE & XLWP & FZW & CLP & CZL & CHR & SMT & CC\\
\midrule
25 & 100 & 0.0 & 0.10 & 6.75 & 4.50 & 5.50 & 30.90 & 7.55 & 3.80 & 3.85 & 5.20 & 3.90 & 3.80 & 3.85\\
 &  & 0.6 & 6.35 & 3.10 & 4.75 & 5.60 & 15.85 & 4.20 & 6.20 & 5.35 & 4.90 & 3.65 & 4.90 & 4.55\\
 &  & 0.9 & 6.35 & 1.10 & 4.70 & 5.45 & 7.85 & 3.80 & 6.15 & 6.70 & 4.80 & 3.60 & 5.25 & 4.80\\
\addlinespace[2pt]
25 & 200 & 0.0 & 0.00 & 7.70 & 4.30 & 4.70 & 29.05 & 8.70 & 3.65 & 4.30 & 4.60 & 3.80 & 4.55 & 3.90\\
 &  & 0.6 & 6.60 & 3.10 & 4.20 & 5.25 & 14.40 & 5.00 & 6.70 & 5.40 & 5.70 & 4.10 & 4.80 & 4.20\\
 &  & 0.9 & 7.20 & 0.50 & 4.20 & 5.45 & 7.00 & 4.40 & 7.00 & 6.90 & 5.95 & 4.00 & 6.05 & 5.15\\
\addlinespace[2pt]
40 & 100 & 0.0 & 0.45 & 5.80 & 4.50 & 6.20 & 18.65 & 6.25 & 4.40 & 5.05 & 5.50 & 3.65 & 5.00 & 4.20\\
 &  & 0.6 & 7.00 & 2.80 & 4.15 & 5.80 & 11.30 & 4.30 & 6.60 & 5.15 & 5.50 & 3.75 & 4.85 & 4.30\\
 &  & 0.9 & 7.20 & 1.00 & 4.05 & 5.90 & 7.25 & 3.90 & 7.05 & 6.30 & 5.70 & 3.75 & 6.05 & 5.00\\
\addlinespace[2pt]
40 & 200 & 0.0 & 0.05 & 6.20 & 4.70 & 5.70 & 17.90 & 8.55 & 5.15 & 5.70 & 5.15 & 3.65 & 5.75 & 4.45\\
 &  & 0.6 & 6.50 & 2.00 & 4.60 & 6.00 & 10.65 & 4.15 & 6.20 & 5.30 & 4.65 & 4.05 & 4.85 & 4.15\\
 &  & 0.9 & 6.80 & 0.35 & 4.60 & 6.10 & 6.95 & 3.95 & 6.00 & 6.45 & 4.15 & 3.90 & 5.40 & 4.50\\
\addlinespace[2pt]
50 & 100 & 0.0 & 0.75 & 4.75 & 4.70 & 7.15 & 15.75 & 6.40 & 5.05 & 5.15 & 4.85 & 4.75 & 5.10 & 5.05\\
 &  & 0.6 & 6.40 & 2.55 & 4.75 & 6.90 & 10.70 & 3.75 & 6.20 & 4.35 & 4.90 & 4.65 & 4.25 & 4.80\\
 &  & 0.9 & 6.65 & 0.50 & 4.65 & 6.80 & 7.70 & 3.60 & 6.35 & 5.60 & 4.80 & 4.70 & 4.60 & 5.10\\
\addlinespace[2pt]
50 & 200 & 0.0 & 0.10 & 4.75 & 4.15 & 6.20 & 13.65 & 6.45 & 4.50 & 4.60 & 4.35 & 4.55 & 4.60 & 4.80\\
 &  & 0.6 & 6.40 & 2.55 & 4.75 & 6.30 & 9.30 & 3.55 & 6.40 & 5.20 & 4.05 & 4.60 & 5.10 & 5.30\\
 &  & 0.9 & 6.55 & 0.60 & 4.80 & 6.45 & 7.25 & 3.60 & 7.00 & 5.95 & 4.30 & 4.60 & 5.25 & 5.20\\
\bottomrule[.45pt]
\end{tabular*}%
\endgroup%

\end{table}

For the normal mixture, CHR and SMT show similar size patterns to those under $t$ errors. CC is particularly well calibrated under strong correlation. The variation in size across benchmarks motivates comparing power at a common empirical level.

For power we set $h=40$, $p=200$ and $m=20$. We orient each score so that large values favor rejection and split the 2,000 replications by index parity. For each method, error law and covariance design, let $c$ be the 50th largest null score in the opposite half. If $l$ scores exceed $c$ and $e$ equal $c$ there, the contribution of a held-out alternative score $t$ is
\[
 \ind\{t>c\}+\frac{50-l}{e}\ind\{t=c\}.
\]
Averaging over both halves accounts for boundary ties in simulated probabilities. The correction applies to the final CC score and to each competing score separately. It affects only the power comparisons.

A separate pilot of 320 replications per error law and covariance design guided the choice of signal strength, targeting intermediate power above one half for CC. The profiles were fixed before the main experiment. Changes along a curve reflect both the design variable and the specified signal strength.

\begin{figure}[H]
\centering
\includegraphics[width=\linewidth]{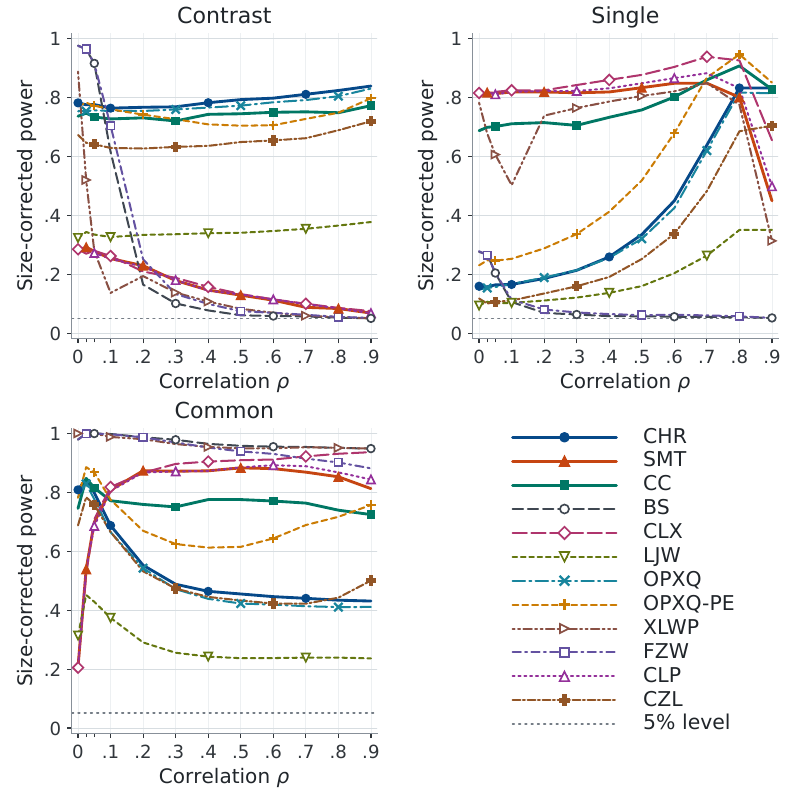}
\caption{Size-corrected power as the correlation varies for Gaussian errors with $n_1=n_2=40$ and $p=200$. Each panel uses the same signal for all twelve tests.}\label{fig:rho1}
\end{figure}

\begin{figure}[H]
\centering
\includegraphics[width=\linewidth]{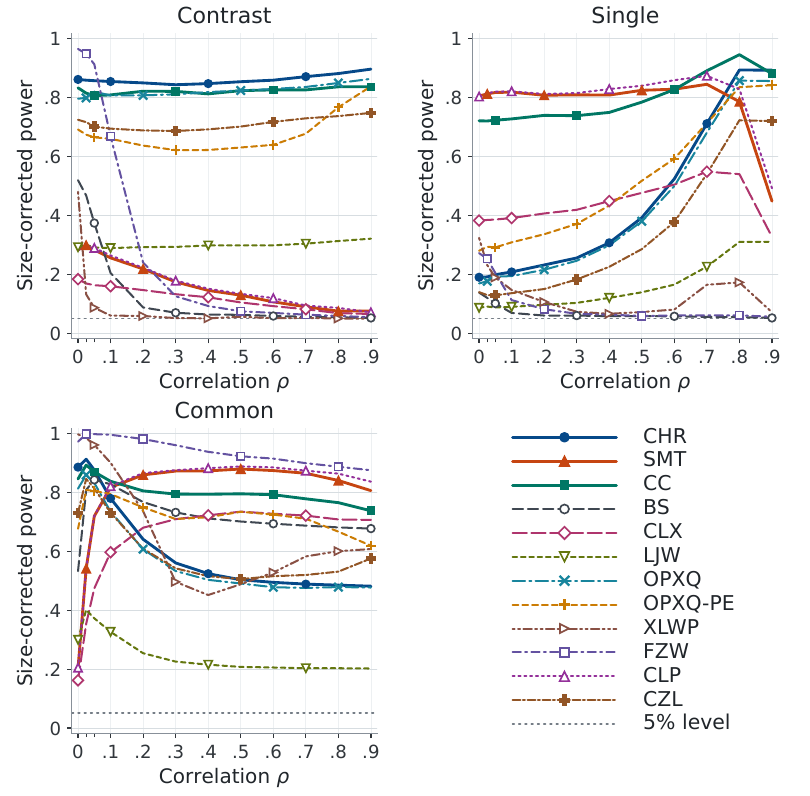}
\caption{Size-corrected power as the correlation varies for multivariate $t_3$ errors with $n_1=n_2=40$ and $p=200$. Each panel uses the same signal for all twelve tests.}\label{fig:rho2}
\end{figure}

\begin{figure}[H]
\centering
\includegraphics[width=\linewidth]{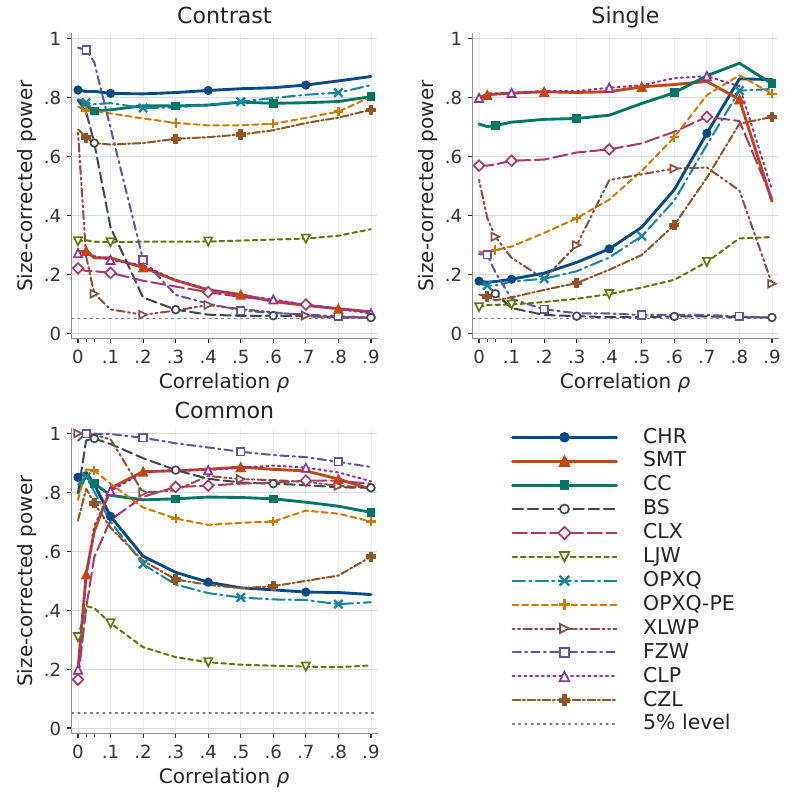}
\caption{Size-corrected power as the correlation varies for normal mixture errors with $n_1=n_2=40$ and $p=200$. Each panel uses the same signal for all twelve tests.}\label{fig:rho3}
\end{figure}

Write an error as $W\bm Z$, where $\bm Z\sim N_p(\bm0,\Sig_\rho)$ is independent of $W>0$. Set $\gamma=1/\E(W^{-1})$. Its values are $1$, $\sqrt{\pi/8}$ and $1/\{\sqrt{1.8}\,(0.9+0.1/3)\}$ for the three laws. At $\rho\in\{0,0.025,0.05,0.1,0.2,\ldots,0.9\}$ the location differences are
\[
 \bm\mu_1=
 \begin{cases}
 A\sum_{j=1}^{80}(-1)^{j+1}\bm e_j & \text{Contrast},\\
 B_1\bm e_1 & \text{Single},\\
 D_1\bm1_p & \text{Common},
 \end{cases}
\]
where $\bm e_j$ is the $j$th coordinate vector and
\begin{align*}
 A&=0.237\gamma(1-\rho)^{0.475},\qquad B_1=\gamma\min\{1.065,2.23\sqrt{1-\rho}\},\\
 D_1&=\gamma\{0.15^2+0.59\rho+0.08(1-e^{-13\rho})e^{-4\rho}\}^{1/2}.
\end{align*}
The variance in the direction of Contrast is $1-\rho$, whereas the variance of the coordinate average is $\rho+(1-\rho)/p$. The Common profile increases rapidly near zero to reflect the change in this latter variance. Figures~\ref{fig:rho1}--\ref{fig:rho3} show the three directions for each distribution.

\begin{figure}[H]
\centering
\includegraphics[width=\linewidth]{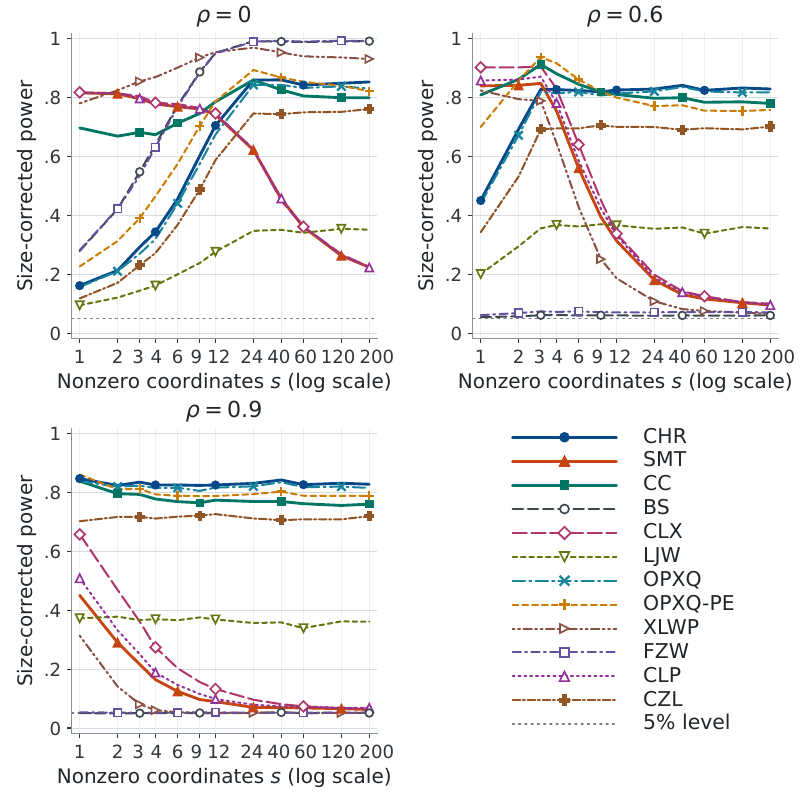}
\caption{Size-corrected power as the support size varies for Gaussian errors with $n_1=n_2=40$ and $p=200$. The horizontal axis is logarithmic.}\label{fig:sparsity1}
\end{figure}

\begin{figure}[H]
\centering
\includegraphics[width=\linewidth]{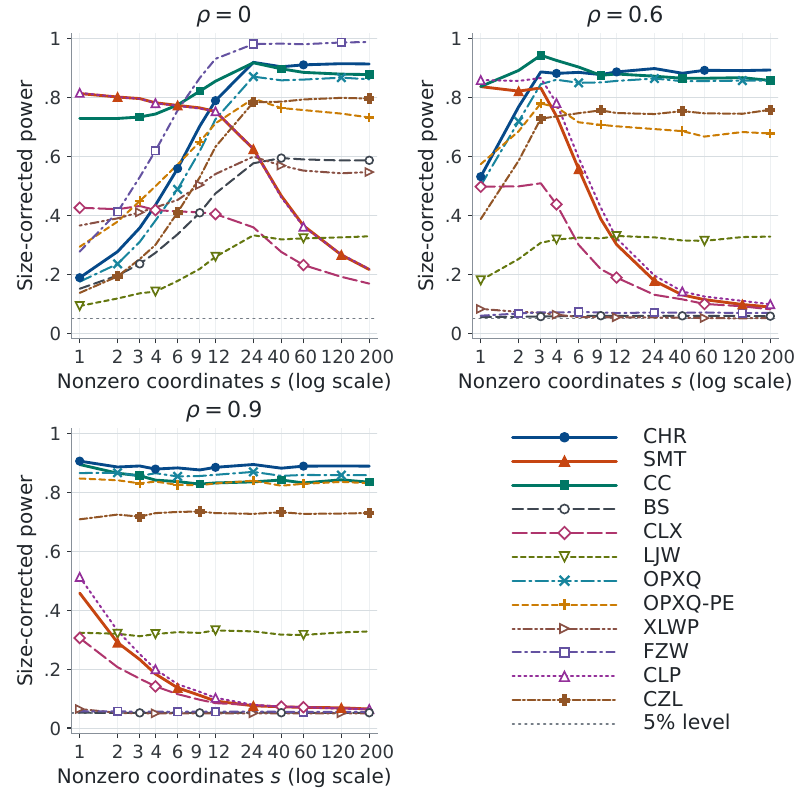}
\caption{Size-corrected power as the support size varies for multivariate $t_3$ errors with $n_1=n_2=40$ and $p=200$. The horizontal axis is logarithmic.}\label{fig:sparsity2}
\end{figure}

\begin{figure}[H]
\centering
\includegraphics[width=\linewidth]{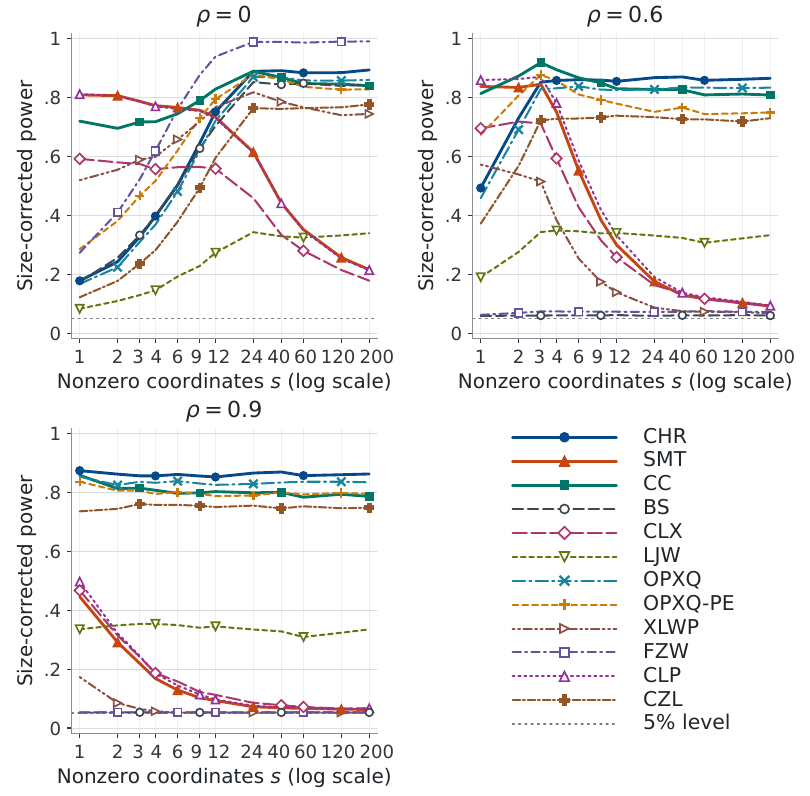}
\caption{Size-corrected power as the support size varies for normal mixture errors with $n_1=n_2=40$ and $p=200$. The horizontal axis is logarithmic.}\label{fig:sparsity3}
\end{figure}

To examine sparsity, fix $\rho$ at $0$, $0.6$ or $0.9$. In each replication choose a uniform random ordering of the coordinates and independent random signs $\epsilon_j$, independently of the observations. For each support size $s$, let $\mathcal S_s$ contain the first $s$ coordinates in this order and set
\begin{align*}
 s&\in\{1,2,3,4,6,9,12,24,40,60,120,200\},\\
 L_\rho(s)&=\gamma\min\{1.065s^{1/4},2.23\sqrt{1-\rho}\},\qquad
 \mu_{1j}=L_\rho(s)s^{-1/2}\epsilon_j\ind\{j\in\mathcal S_s\}.
\end{align*}
The amplitude decreases as $s^{-1/4}$ until the signal length reaches its cap. Thereafter $\|\bm\mu_1\|=2.23\gamma\sqrt{1-\rho}$ and only the allocation changes. On the grid, the length is constant from $s=24$ at $\rho=0$, from $s=4$ at $\rho=0.6$ and throughout at $\rho=0.9$. Figures~\ref{fig:sparsity1}--\ref{fig:sparsity3} use a logarithmic scale for $s$.

For the Gaussian contrast in Fig.~\ref{fig:rho1}, CHR has the highest estimated power under moderate and strong correlation, closely followed by OPXQ. SMT is competitive with CLX for an isolated shift under weak dependence. As correlation strengthens, CC gains power from CHR and can outperform both components. BS and XLWP are especially effective for a common shift.

Under multivariate $t$ errors in Fig.~\ref{fig:rho2}, CHR leads for the balanced contrast over most of the correlation range. For an isolated shift, SMT has power close to CLP and well above CLX under weak and moderate dependence. CC attains the highest power where the projection and maximum tests are both informative. At the strongest correlation CHR leads even for an isolated shift. For a common shift, CC benefits from SMT under strong dependence, and FZW performs particularly well.

The normal mixture in Fig.~\ref{fig:rho3} illustrates why the direction of the shift matters. A balanced contrast is orthogonal to the common factor, and CHR leads under moderate and strong dependence. For an isolated shift, SMT and CLP have similar power at low correlation. CC overtakes both maxima as correlation increases and reaches the highest power before CHR takes the lead. For a common shift, FZW is particularly effective and CC benefits from the sensitivity of SMT.

Figure~\ref{fig:sparsity1} shows how the Gaussian results vary with signal sparsity. At zero correlation, SMT closely tracks CLP and CLX for an isolated shift, while BS and FZW are effective for diffuse signals. At moderate correlation, CC improves on both components when a few coordinates change. Under strong dependence, CHR retains high power across support sizes and performs similarly to OPXQ. CC retains much of this power even as the shift spreads across coordinates.

For multivariate $t$ errors in Fig.~\ref{fig:sparsity2}, SMT and CLP are particularly effective for sparse signals at zero correlation. At moderate correlation, CC has the highest estimated power when a few coordinates change. In this range, individual shifts remain visible to SMT and their joint contribution is large enough for CHR to detect. CHR leads as the support grows. Under strong dependence, CHR outperforms the competing projection tests across the full range of support sizes.

Under the normal mixture in Fig.~\ref{fig:sparsity3}, SMT is competitive with CLP for sparse shifts at zero correlation, while FZW performs well for diffuse signals. At moderate correlation, CC again leads when a few coordinates change. Under strong dependence, CHR leads across support sizes. Random signs place most of the signal outside the common direction.

\begin{figure}[!tp]
\centering
\includegraphics[width=\linewidth]{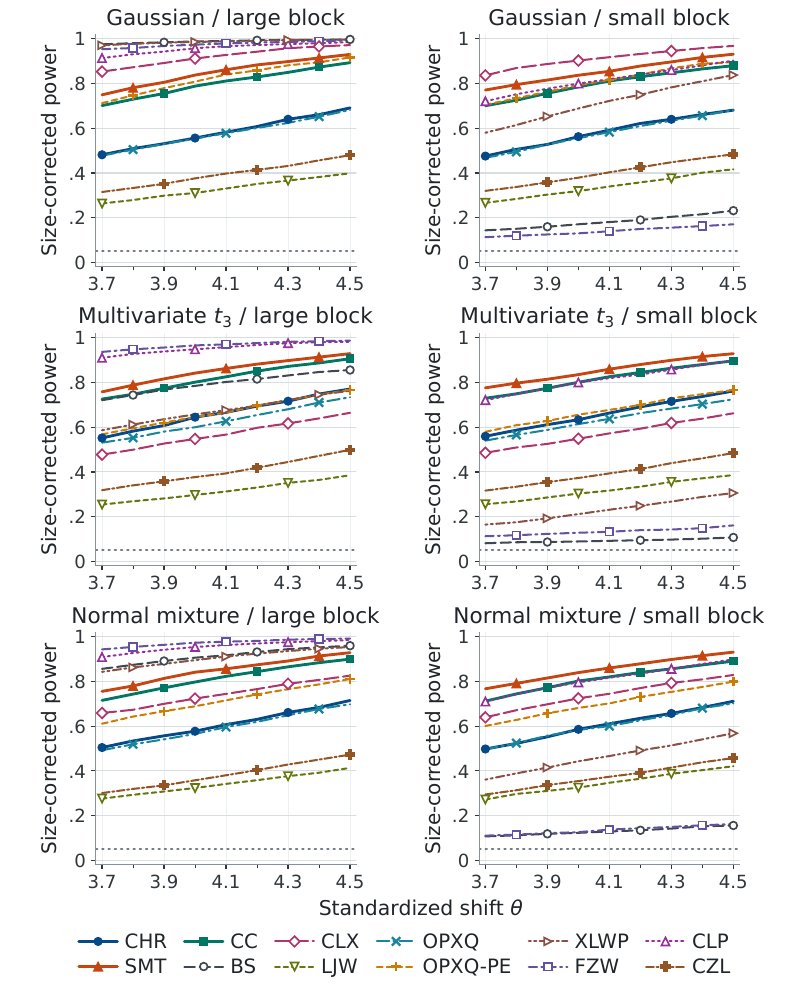}
\caption{Size-corrected power for unequal correlation blocks with $n_1=n_2=40$ and $p=200$. The shift affects 110 coordinates in the left panels and 10 in the right panels.}\label{fig:blocks}
\end{figure}

The second covariance design follows Example~\ref{ex:ssblocks}. We use \eqref{eq:ssblocks} with the same three distributions of $W$. The block sizes are $11p/20$ and $p/20$ for each of the other nine blocks. Coordinates in different blocks are uncorrelated and the within-block correlation is $(1+p^{-2})^{-1}$. Figure~\ref{fig:blocks} compares shifts in a large and a small block. Table~\ref{tab:sizeblock} reports empirical size.

For power, let $h=40$ and $p=200$. We shift all coordinates in either the large block or one small block by the same amount, leaving the remaining coordinates unchanged. With $\omega_t$ defined in \eqref{eq:ssblockscale}, we take
\[
 \delta_j=\frac{\gamma\omega_t}{\sqrt m}\theta\,\ind\{j\in\mathcal I_t\},
 \qquad t\in\{1,2\},\qquad \theta\in\{3.7,3.8,\ldots,4.5\}.
\]
The two alternatives match the limiting standardized shift per affected coordinate. The large block contains more affected coordinates and hence a larger total squared shift.

\begin{table}[!htbp]
\caption{Empirical size (\%) at the 5\% level for unequal correlation blocks. The group sizes are $n_1=n_2=h$.}\label{tab:sizeblock}
\centering
\begingroup%
\footnotesize
\setlength{\tabcolsep}{1pt}\renewcommand{\arraystretch}{1.15}%
\begin{tabular*}{\linewidth}{@{\extracolsep{\fill}}lrr*{12}{r}@{}}
\toprule[.45pt]
Law & $h$ & $p$ & BS & CLX & LJW & OPXQ & OPXQ-PE & XLWP & FZW & CLP & CZL & CHR & SMT & CC\\
\midrule
Gaussian & 40 & 100 & 7.60 & 0.70 & 5.45 & 8.10 & 10.10 & 4.65 & 7.00 & 5.10 & 4.30 & 5.05 & 5.15 & 4.95\\
 & 40 & 200 & 6.65 & 0.45 & 4.70 & 6.95 & 7.70 & 3.75 & 5.80 & 4.95 & 4.50 & 3.70 & 5.40 & 4.35\\
 & 50 & 100 & 7.15 & 0.45 & 5.15 & 6.80 & 7.75 & 4.20 & 6.50 & 4.85 & 4.80 & 4.55 & 4.65 & 4.75\\
\addlinespace[2pt]
$t_3$ & 40 & 100 & 7.55 & 0.60 & 4.10 & 4.80 & 6.60 & 7.40 & 7.20 & 5.80 & 4.70 & 4.25 & 4.85 & 4.85\\
 & 40 & 200 & 5.85 & 0.25 & 3.40 & 2.85 & 3.45 & 6.95 & 5.65 & 5.00 & 4.60 & 3.55 & 5.20 & 4.20\\
 & 50 & 100 & 6.25 & 0.80 & 4.10 & 4.45 & 5.70 & 6.75 & 6.60 & 5.00 & 4.65 & 4.05 & 5.15 & 4.20\\
\addlinespace[2pt]
Mixture & 40 & 100 & 7.65 & 0.65 & 4.60 & 6.95 & 8.50 & 4.45 & 6.85 & 4.85 & 4.70 & 4.55 & 4.95 & 4.45\\
 & 40 & 200 & 6.20 & 0.25 & 3.90 & 5.70 & 6.20 & 3.80 & 5.90 & 5.15 & 5.00 & 3.55 & 5.30 & 3.90\\
 & 50 & 100 & 6.75 & 0.50 & 4.35 & 6.05 & 7.35 & 4.20 & 6.60 & 4.85 & 4.90 & 4.20 & 4.55 & 4.25\\
\bottomrule[.45pt]
\end{tabular*}%
\endgroup%
\end{table}
With unequal blocks, SMT maintains size close to the nominal level under all three error laws. CHR and CC also control size across block designs. SMT and CLP have similar rejection frequencies, yet their rejection regions differ, as Example~\ref{ex:ssblocks} predicts. CZL also controls size well, whereas CLX is conservative within these highly correlated blocks.

Figure~\ref{fig:blocks} confirms the power ordering in Example~\ref{ex:ssblocks}. SMT has higher power than CLP for a shift in a small block under all three error laws. Its coordinatewise standardization gives similar power in the two blocks at matched standardized shifts. The scalar standardization in CLP favors the large block, where CLP has higher power than SMT.

Under both heavy-tailed laws, SMT has the highest power among all tests throughout the small-block experiment. CLX leads in the same block under Gaussian errors. For a large-block shift, BS leads under Gaussian errors and FZW under both heavy-tailed laws.

CC gains substantially over CHR by incorporating the spatial median maximum. This gain persists when the shift moves from the large block to a small one. Both CHR and CC outperform CZL in either block, with little change in power across blocks.

\section{Real data analysis}\label{sec:data}
We study leaf outlines from the \href{https://www.timeseriesclassification.com/description.php?Dataset=OSULeaf}{OSULeaf} dataset in the UCR Time Series Archive \citep{dau}. Each observation records a leaf boundary at $p=427$ successive positions. Combining the training and test sets gives 84 leaf images in class 2 and 75 in class 3. We retain all coordinates and test whether the two classes have the same mean outline.

Within classes 2 and 3, the median sample correlations between adjacent coordinates are 0.998 and 0.996, respectively. Dependence also extends beyond neighboring points. In class 2, the largest eigenvalue of the sample correlation matrix is 172.15, so the first principal component explains 40.32\% of the total variance of the standardized coordinates. In class 3, the corresponding eigenvalue is 91.56 and the explained proportion is 21.44\%.

We apply all twelve tests at the 5\% level. To assess how often the difference remains detectable in smaller samples, we draw $h$ images without replacement from each class, independently across classes. At each $h\in\{20,25,30,35,40\}$, all tests use the same 1,000 pairs of subsamples. An exploratory comparison of public datasets led us to select these classes because CHR and CC frequently detected a difference in small samples. The full-sample $p$-values are unadjusted for this selection. We use fresh subsamples to estimate rejection rates within the selected classes.

SMT and the nine benchmarks share the residual signs in \eqref{eq:sb}. We center each class at its spatial median and refit each statistic after multiplying each residual vector by an independent random sign. We hold the projections, sample split and cross-validation folds fixed within each bootstrap. On the full sample, CZL estimates its direction from 33 and 30 images in the two classes and tests the projected difference on the remaining 51 and 45 images. We use 19,999 sign draws for the full sample and 199 for each subsample pair. CHR uses 50 projections with $k=78$ for the full sample and $k=h-1$ for subsamples. Each marginal calibration in \eqref{eq:ref} uses 100,000 reference values. For the joint calibration in \eqref{eq:pr}, we use 99,999 Gaussian draws for the full sample and 1,999 for each subsample pair. CC assigns weights 0.8 and 0.2 to CHR and SMT, respectively.

\begin{table}[!htbp]
\caption{OSULeaf classes 2 and 3. Full-sample $p$-values and rejection rates (\%) at the 5\% level. Each rate uses 1,000 pairs of subsamples with $h$ images per class. Bold identifies the highest rejection rate in each column.}\label{tab:leaf}
\centering
\begingroup
\small
\setlength{\tabcolsep}{0pt}\renewcommand{\arraystretch}{1.10}
\begin{tabular*}{\linewidth}{@{\extracolsep{\fill}}lcccccc@{}}
\toprule[.5pt]
 & Full sample & \multicolumn{5}{c}{Subsample rejection rate (\%)}\\
\cmidrule(lr){2-2}\cmidrule(lr){3-7}
Method & $p$-value & $h=20$ & $h=25$ & $h=30$ & $h=35$ & $h=40$\\
\midrule
BS & 0.000175 & 42.2 & 55.7 & 73.4 & 82.3 & 89.9\\
CLX & 0.000025 & 45.4 & 65.1 & 75.0 & 86.1 & 94.5\\
LJW & 0.000025 & 54.3 & 72.9 & 87.3 & 94.9 & 97.5\\
OPXQ & 0.000025 & 77.3 & 92.0 & 98.3 & 99.7 & \textbf{100.0}\\
OPXQ-PE & 0.000025 & 78.0 & 93.1 & 98.2 & 99.6 & \textbf{100.0}\\
XLWP & 0.000075 & 42.0 & 55.7 & 70.3 & 81.9 & 89.7\\
FZW & 0.000025 & 56.2 & 69.8 & 85.4 & 91.2 & 97.6\\
CLP & 0.000075 & 57.8 & 73.4 & 84.3 & 92.2 & 96.5\\
CZL & 0.000025 & 50.8 & 64.9 & 73.9 & 86.7 & 92.7\\
\midrule
CHR & 0.000025 & 84.1 & 95.1 & \textbf{99.5} & \textbf{100.0} & \textbf{100.0}\\
SMT & 0.000025 & 54.9 & 69.6 & 82.8 & 90.9 & 96.0\\
CC & 0.000025 & \textbf{85.2} & \textbf{95.4} & \textbf{99.5} & \textbf{100.0} & \textbf{100.0}\\
\bottomrule[.5pt]
\end{tabular*}
\par\smallskip
\begin{minipage}{\linewidth}
\footnotesize
\emph{Note.} A sign bootstrap $p$-value of 0.000025 indicates zero exceedances in 19,999 draws. CHR gives the same value with two exceedances in 99,999 Gaussian draws. Since CHR and SMT agree, CC retains their common value.
\end{minipage}
\endgroup
\end{table}
Table~\ref{tab:leaf} shows that all twelve tests detect a difference between the two mean outlines in the full sample. The clearest separation occurs at the two smallest sample sizes. CHR and CC reject more often than the projected Hotelling tests, and CC has the highest rejection rate at both sizes. The rejection rate of SMT rises steadily and approaches that of CLP in the largest subsamples. As the sample size increases, the rejection rates of the projection tests approach one, leaving little scope to distinguish them.

\section{Conclusion}\label{sec:end}
The projected HR test is sensitive to balanced contrasts under strong common factors, while the spatial median maximum detects isolated shifts. Their weighted combination adapts to both patterns. The two median maxima have the same first-order power under equicorrelation. Unequal block sizes can reverse their power ranking as the signal moves between blocks. In the OSULeaf application, CHR and CC frequently detect differences between the two mean outlines even when only a small subset of images is available.

A natural extension is the high-dimensional Behrens--Fisher problem. When the two populations have different factor loadings, separate estimates of projected shape and scale could be used to standardize the difference between the HR centers. The challenge is to account for estimation error in both groups as the projection dimension grows.

Corollary~\ref{co:spike} suggests a second direction. The choice of projection dimension depends on how closely the mean shift aligns with the dominant factor. It would be useful to determine whether combining tests across several dimensions can approach the local power of the best fixed dimension for each direction of the shift.

\section*{Data and code availability}
The \href{https://www.timeseriesclassification.com/description.php?Dataset=OSULeaf}{OSULeaf data} are publicly available from the UCR Time Series Archive. The \texttt{ProjHR} R package and the code for reproducing the simulations and the OSULeaf analysis are available at \url{https://github.com/flnankai/ProjHR}.

\section*{Declaration of generative AI and AI-assisted technologies in the manuscript preparation process}
The author used ChatGPT (OpenAI) for English-language editing, review of the mathematical proofs and formatting in accordance with the journal's requirements.

\pdfbookmark[1]{References}{references}

\clearpage
\pdfbookmark[1]{Appendices}{appendix-guide}
\section*{Appendices}
\appendix
\renewcommand{\thesection}{\Alph{section}}
\renewcommand{\thesubsection}{\thesection.\arabic{subsection}}
\renewcommand{\theequation}{\Alph{section}.\arabic{equation}}
\renewcommand{\theHsection}{app.\Alph{section}}
\renewcommand{\theHequation}{app.\Alph{section}.\arabic{equation}}

\begingroup\setlength{\parskip}{1.75pt}
\smallskip\noindent\textit{Projection statistics}\par
\noindent\hyperref[sec:hdfit]{\makebox[1.7em][l]{\ref*{sec:hdfit}.}The HR fit and its reduction}\nobreak\hfill\pageref*{sec:hdfit}\par
\noindent\hyperref[sec:lin]{\makebox[1.7em][l]{\ref*{sec:lin}.}Linearization and projection dependence}\nobreak\hfill\pageref*{sec:lin}\par
\noindent\hyperref[sec:cauchy]{\makebox[1.7em][l]{\ref*{sec:cauchy}.}Cauchy calibration}\nobreak\hfill\pageref*{sec:cauchy}\par
\noindent\hyperref[sec:altapp]{\makebox[1.7em][l]{\ref*{sec:altapp}.}Distribution under alternatives}\nobreak\hfill\pageref*{sec:altapp}\par
\noindent\hyperref[sec:calibration]{\makebox[1.7em][l]{\ref*{sec:calibration}.}Calibration and strong factors}\nobreak\hfill\pageref*{sec:calibration}\par
\smallskip\noindent\textit{Spatial medians and standard errors}\par
\noindent\hyperref[sec:smapp]{\makebox[1.7em][l]{\ref*{sec:smapp}.}Gaussian approximation for the spatial medians}\nobreak\hfill\pageref*{sec:smapp}\par
\noindent\hyperref[app:scalar]{\makebox[2.25em][l]{\ref*{app:scalar}.}Two standardizations under a common factor}\nobreak\hfill\pageref*{app:scalar}\par

\smallskip\noindent\textit{Bootstrap and combined inference}\par
\noindent\hyperref[app:sb]{\makebox[1.7em][l]{\ref*{app:sb}.}Validity of the sign bootstrap}\nobreak\hfill\pageref*{app:sb}\par
\noindent\hyperref[app:sscompare]{\makebox[1.7em][l]{\ref*{app:sscompare}.}Equivalence and distinct rejection regions}\nobreak\hfill\pageref*{app:sscompare}\par
\noindent\hyperref[app:joint]{\makebox[1.7em][l]{\ref*{app:joint}.}The weighted Cauchy rule}\nobreak\hfill\pageref*{app:joint}\par
\endgroup\medskip

\section{The HR fit and its reduction}\label{sec:hdfit}
Taking traces in \eqref{eq:hr} gives $\sum_{g,i}\|\hh{\uu}_{gib}\|^2=N$, so every sign has unit norm. Thus $\mP_b$ is a rank-$k$ orthogonal projector with diagonal $c$. It annihilates both group indicators, so $\mP_b\preceq\I_N-\mP_X$, where $\mP_X$ projects onto their span. Comparing diagonals gives the necessary condition $c\le 1-1/n_g$ for each $g$, which holds eventually under Assumption~\ref{a:dim}.

In Appendices~\ref{sec:hdfit} and~\ref{sec:lin}, condition on any deterministic sequence of full-row-rank projections. Index the pooled observations by $i$ and suppress $b$ in the whitened errors. Write
\[\begin{gathered}
 \bm Y_i=\boldsymbol\Lambda_b^{-1/2}\mA_b(\bm X_i-\bm\mu_{g(i)})
 =\bm z_i/t_i,\\
 \bm z_i=\mathbf Q_b\bm g_i,\qquad
 t_i=s_i\|\bm g_i\|/\sqrt p,\quad s_i=\sqrt p/R_i .
\end{gathered}\]
Take $\bm V_i=\bm g_i/\|\bm g_i\|$ with independent $N_p(\bm0,\I_p)$ vectors $\bm g_i$ independent of the radii. All projections share these vectors. Since $\mQ_b\mQ_b^\top=\I_k$, the following design $\mG$ has independent standard normal entries.
\[
 \mG_{i\cdot}=\bm z_i^\top,\quad \mathbf Y_{i\cdot}=\bm Y_i^\top,\quad
 X_{ig}=\ind\{g(i)=g\}/\sqrt{n_g},\quad
 v_N=\sqrt{(\ln N)/N}.
\]
Let $\Pi_{\mM}$ project orthogonally onto $\operatorname{col}(\mM)$ and put $\mathcal C\xx=\xx-\bm1\bm1^\top\xx/N$. Vector logarithms act entrywise. All probability bounds have constants independent of the fixed frames.

\begin{lemma}\label{lem:pilot}
Under Assumptions~\ref{a:model} and~\ref{a:dim}, let $\mathbf S_{-i}$ be the pooled within-group scatter omitting $i$, divided by $N$, and $\bar{\bm Y}_{g,-i}$ the corresponding group mean. Put
\[
 r_i^2=(\bm Y_i-\bar{\bm Y}_{g(i),-i})^{\top}
 \mathbf S_{-i}^{-1}(\bm Y_i-\bar{\bm Y}_{g(i),-i}).
\]
All inverses exist and all $r_i>0$ with probability tending to one. Moreover,
$\|\mathcal C(\ln\bm r+\ln\bm t)\|_\infty=O_{\mathrm P}(v_N)$.
\end{lemma}

\begin{proof}[Proof of Lemma~\ref{lem:pilot}]
A chi-square exponential bound and Markov's inequality give
\[\begin{gathered}
 \Pr\{\max_i|t_i/s_i-1|>x\}\le2N e^{-px^2/8}\quad(0<x<1/2),\\
  \Pr(s_{\max}>x)\le CN x^{-4-\eta},\qquad s_{\max}=\max_i s_i.
\end{gathered}\]
Select constants $0<l<u$ and $\epsilon>0$ such that $\Pr(l\le s_i^{-1}\le u)>c_*+3\epsilon$, since $\Pr(s_i^{-1}\notin[l,u])\le C(l^{4+\eta}+u^{-2-\eta})$. The index set $I$ of these observations satisfies
\[
 \Pr\{|I|<(c_*+2\epsilon)N\}\le \exp(-2N\epsilon^2).
\]
For $J=I\setminus\{i\}$, let $\mathbf D_J=\diag(s_j^{-1}:j\in J)$ and restrict rows by a subscript $J$. For each unit $\bm x$,
\[
 \sqrt{N\bm x^{\top}\mathbf S_{-i}\bm x}
 \ge\min_{\bm u}\|\mathbf Y_J\bm x-\mathbf X_J\bm u\|
 \ge l\|(\mathbf I-\Pi_{\mathbf D_J^{-1}\mathbf X_J})\mathbf G_J\bm x\|
 -\|\mathbf Y_J-\mathbf D_J\mathbf G_J\|_{\mathrm{op}} .
\]
Conditional on $\bm s$, rotation removes the projected-out rows, leaving $d\ge |J|-2$ independent standard normal rows. For such a $d\times k$ matrix $\mathbf M$ and large $C$,
\[
 \Pr(\|\mathbf M\|_{\mathrm{op}}>C\sqrt N)
 \le 5^k\Pr(\chi_d^2>C^2 N/4)\le e^{-N}.
\]
Indeed a maximal $r$-separated set of unit vectors covers the sphere and has size at most $(1+2/r)^k$ by disjoint balls. Use $r=1/2$ above and $r=x/C$ below. For $d-k\ge\epsilon N$,
\[\begin{aligned}
 \Pr\{\sigma_{\min}(\mathbf M)<x\sqrt N\}
 &\le e^{-N}+(1+2C/x)^k\Pr(\chi_d^2\le4x^2N)\\
 &\le e^{-N}+(1+2C/x)^k(4e x^2N/d)^{d/2}.
\end{aligned}\]
For small fixed $x$ the last term decays exponentially. Applying these bounds to $\mG$ and taking a union bound over deletions gives
\[\begin{gathered}
 \max_i\|\mathbf Y_J-\mathbf D_J\mathbf G_J\|_{\mathrm{op}}
 \le u\max_j|s_j/t_j-1|\,\|\mathbf G\|_{\mathrm{op}}
 =O_{\mathrm P}(v_N\sqrt N),\\
 \max_i\|\mathbf S_{-i}^{-1}\|_{\mathrm{op}}=O_{\mathrm P}(1).
\end{gathered}\]
Let $\mS_f$ be the full within-group scatter divided by $N$, $\bm b_i=\bar{\bm Y}_{g(i),-i}$ and $\alpha_i=n_{g(i)}/(n_{g(i)}-1)$. Then
\[
 \mS_f=\mS_{-i}+\frac{(\bm Y_i-\bm b_i)(\bm Y_i-\bm b_i)^\top}{N \alpha_i},
 \qquad \E\sum_i\|\bm Y_i\|^2=Nk .
\]
Since $\mS_{-i}^{-1}-\mS_f^{-1}\succeq0$ has rank at most one,
\[
 \max_i|\tr\mathbf S_{-i}^{-1}-\tr\mathbf S_f^{-1}|
 \le\max_i\|\mathbf S_{-i}^{-1}\|_{\mathrm{op}},\qquad
 \frac{1}{\tr\mathbf S_f^{-1}}\le\frac{\tr\mathbf S_f}{k^2}=O_{\mathrm P}(N^{-1}).
\]
Since $\E\|\bar{\bm Y}_g\|^2=k/n_g$,
\[
 \max_i\|\bm b_i\|\le 2\max_g\|\bar{\bm Y}_g\|
 +\frac{(\sum_j\|\bm Y_j\|^2)^{1/2}}{\min_g n_g-1}=O_{\mathrm P}(1).
\]
Conditional on all other rows, $\bm z_i$ is standard normal. For $\mathbf M_i=\mathbf S_{-i}^{-1}$ with $\|\mathbf M_i\|_{\mathrm{op}}\le C$, diagonalization gives for $|u|\le1/(4C)$
\[
 \ln\E\big[\exp\{u(\bm z_i^{\top}\mathbf M_i\bm z_i-\tr\mathbf M_i)\}\mid
 \mathbf M_i,\bm b_i\big]\le 2u^2 k C^2.
\]
Applying this bound and a normal tail bound on $\|\bm b_i\|\le C$, then taking $C$ large, yields
\[
 \max_i|\bm z_i^{\top}\mathbf M_i\bm z_i-\tr\mathbf M_i|=O_{\mathrm P}(Nv_N),
 \qquad
 \max_i|\bm z_i^{\top}\mathbf M_i\bm b_i|=O_{\mathrm P}(\sqrt{\ln N}).
\]
Use $t_i^2r_i^2=(\bm z_i-t_i\bm b_i)^\top\mathbf M_i(\bm z_i-t_i\bm b_i)$ and $s_{\max}=O_{\mathrm P}(N^{1/(4+\eta)})$. Then
\[
 \max_i|t_i^2 r_i^2-\tr\mathbf S_f^{-1}|
 =O_{\mathrm P}(Nv_N+s_{\max}\sqrt{\ln N}+s_{\max}^2)=O_{\mathrm P}(Nv_N).
\]
Thus $\max_i|t_i^2r_i^2/\tr\mS_f^{-1}-1|=O_{\mathrm P}(v_N)$. Taking logarithms and removing the common term gives the claim.
\end{proof}

A common nonsingular transformation $\mathbf C$ sends a solution of \eqref{eq:hr} to one with transformed centers and shape proportional to $\mathbf C\mathbf S\mathbf C^\top$. Indeed
\[
 \mathbf O=(\mathbf C\mathbf S\mathbf C^\top)^{-1/2}\mathbf C\mathbf S^{1/2},\qquad
 \mathbf O\mathbf O^\top=\I_k,\qquad \hh{\uu}_{gi}'=\mathbf O\hh{\uu}_{gi},
\]
which preserves the sign Gram matrix, normalized inverse lengths and \eqref{eq:wald}. Separate translations shift only the fitted centers. We fit the errors and restore the contrast in $T_b$.

For $\bm1^{\top}\bm\gamma=0$, put $w_i=e^{\gamma_i}$, $d_i=w_it_i$, $\mathbf W=\diag(w_i)$, $\mathbf D=\diag(d_i)$ and $\bar d=N^{-1}\sum_i d_i$. Define
\[
 \begin{aligned}
 \mathbf Z&=\mathbf W\mathbf G=\mathbf D\mathbf Y,&
 \mathbf A&=\mathbf X^{\top}\mathbf D\mathbf X,&
 \mathbf L&=\mathbf D\mathbf X\mathbf A^{-1},\\
 \mathbf B&=\mathbf A^{-1}\mathbf X^{\top}\mathbf Z,&
 \mathbf E&=(\mathbf I-\mathbf L\mathbf X^{\top})\mathbf Z,&
 \mathbf P&=\Pi_{\mathbf E}.
 \end{aligned}
\]
For the decomposition of $\mP$, set
\[
 \begin{aligned}
 \mathbf Q_*&=\Pi_{\mathbf G},\quad \mathbf Q=\Pi_{\mathbf Z},&
 \mathbf U&=\mathbf X^{\top}\mathbf Q\mathbf X,\quad
 \mathbf V=\mathbf X^{\top}\mathbf Q\mathbf L,\\
 \mathbf Q_0&=\mathbf Q-\mathbf Q\mathbf X\mathbf U^{-1}\mathbf X^{\top}\mathbf Q,&
 \mathbf H&=\mathbf Q\mathbf X\mathbf U^{-1}(\mathbf I_2-\mathbf V)
             -(\mathbf I-\mathbf Q)\mathbf L .
 \end{aligned}
\]
In particular,
\[
 \mathbf K=\mathbf H^{\top}\mathbf H
 =(\mathbf I_2-\mathbf V)^{\top}\mathbf U^{-1}(\mathbf I_2-\mathbf V)
    +\mathbf L^{\top}(\mathbf I-\mathbf Q)\mathbf L .
\]

\begin{lemma}\label{lem:reduce}
If $\mathbf G$ has rank $k$ and $\mathbf U,\mathbf K$ are invertible, then
\[
 \mathbf P=\mathbf Q_0+\mathbf H\mathbf K^{-1}\mathbf H^{\top},\qquad
 \mathbf B(\mathbf E^{\top}\mathbf E)^{-1}\mathbf B^{\top}
 =\mathbf A^{-1}\mathbf K^{-1}\mathbf A^{-1}.
\]
With nonzero residuals, \eqref{eq:hr} reduces to $\diag(\mP)=c\bm1$. The shape is proportional to $\mE^\top\mE/N$, and row $g$ of $\mB$ is the transposed whitened location error times $\sqrt{n_g}$. Under $H_0$,
\[
 T_b/N=f_k\bar d^{\,2}
 \bm a^{\top}\mathbf A^{-1}\mathbf K^{-1}\mathbf A^{-1}\bm a .
\]
\end{lemma}

\begin{proof}[Proof of Lemma~\ref{lem:reduce}]
Since $\mQ_0=\mQ-\Pi_{\mQ\mX}$, its range is $\operatorname{col}(\mZ)\cap\ker(\mX^\top)$. For $\bm y\in\operatorname{col}(\mZ)$ with $\xx=\mX^\top\bm y$, write
\[
 \bm y=\mQ\mX\mU^{-1}\xx+\bm y_0,\qquad
 \bm y-\mL\xx=(\bm y_0-\mQ_0\mL\xx)+\mH\xx,\qquad
 \mQ_0\mH=\mathbf0 .
\]
As $\bm y_0$ ranges over $\operatorname{col}(\mQ_0)$ for fixed $\xx$, so does the parenthesized term. Thus $\operatorname{col}(\mE)=\operatorname{col}(\mQ_0)\oplus\operatorname{col}(\mH)$ has dimension $(k-2)+2=k$, giving the projector identity. Also,
\[
 \min_{\mathbf X^{\top}\mathbf Z\bm u=\bm x}\|\mathbf E\bm u\|^2
 =\bm x^{\top}\mathbf K\bm x
 =\bm x^{\top}\{\mathbf X^{\top}\mathbf Z(\mathbf E^{\top}\mathbf E)^{-1}
 \mathbf Z^{\top}\mathbf X\}^{-1}\bm x .
\]
The last equality follows by least squares in $(\mE^\top\mE)^{1/2}\uu$. Substituting $\mB=\mA^{-1}\mX^\top\mZ$ gives the quadratic identity. For the HR equations use
\[
 \mathbf S=\mathbf E^{\top}\mathbf E/N,\qquad
 \mathbf E=\mathbf D(\mathbf Y-\mathbf X\mathbf B),\qquad
 \mathbf X^{\top}\mathbf E=\mathbf0,\qquad
 \mathbf E\mathbf S^{-1}\mathbf E^{\top}=N\mathbf P .
\]
If $\diag(\mP)=c\bm1$, the whitened signs $\mE\mS^{-1/2}/\sqrt k$ have unit rows and satisfy \eqref{eq:hr}. Their Gram matrix gives $\mP_b=\mP$ by invariance. Conversely, scale the inverse residual lengths $d_i/\sqrt k$ so $\sum_i\ln(d_i/t_i)=0$. Then \eqref{eq:hr} gives
\[
 \mathbf X^{\top}\mathbf D(\mathbf Y-\mathbf X\mathbf B)=\mathbf0,
 \qquad \mathbf S=\mathbf E^{\top}\mathbf E/N,\qquad
 \diag(\mathbf P)=c\bm1 .
\]
The fitted contrast on the noise scale is $\mB^\top\avec/\sqrt m$ and the mean inverse length is $\bar d/\sqrt k$. This yields the formula for $T_b/N$.
\end{proof}

The distances $r_i$ are invariant under separate group translations and a common nonsingular linear map. With $\alpha_i$ as in the proof of Lemma~\ref{lem:pilot}, the rank-one update there gives
\[
 l_i=\frac{(\bm Y_i-\bar{\bm Y}_{g(i)})^\top\mS_f^{-1}
          (\bm Y_i-\bar{\bm Y}_{g(i)})}{N},\qquad
 r_i^2=\frac{N\alpha_i^2 l_i}{1-\alpha_i l_i}.
\]
We use these observable distances to select the fit. Put
\[
 \bm\gamma_{\rm in}=-\mathcal C(\ln\bm r+\ln\bm t),\quad
 \bm F(\bm\gamma)=\diag(\mathbf P)-c\bm1,\quad
 \bm F_0(\bm\gamma)=\diag(\mathbf Q)-c\bm1.
\]
Select the unique root of $\bm F(\bm\gamma)=\bm0$ on $\bm1^\perp$ satisfying
\[
 \|\bm\gamma-\bm\gamma_{\rm in}\|_\infty
 =\|\mathcal C(\ln\bm d+\ln\bm r)\|_\infty\le 3N^{-1/8}.
\]
For a displacement $\uu\in\bm1^\perp$ from the pilot, take $d_i=e^{u_i}/r_i$ up to scale. The column space of $\mE$ and hence $\bm F$ are observable. Existence of the pilot implies $\operatorname{rank}\{(\I_N-\mX\mX^\top)\mathbf Y\}=k$, so for every $\bm d>\bm0$,
\[
 \mathbf E\bm x=\bm0\quad\Longleftrightarrow\quad
 \mathbf Y\bm x\in\operatorname{col}(\mathbf X)
 \quad\Longleftrightarrow\quad\bm x=\bm0 .
\]
On $\mathcal B=\{\uu\in\bm1^\perp:\|\uu\|_\infty\le3N^{-1/8}\}$, $\bm f(\uu)=\bm F(\bm\gamma_{\rm in}+\uu)$ is continuous. A unique root exists precisely when
\[
 \min_{\uu\in\mathcal B}\|\bm f(\uu)\|=0,\qquad
 \operatorname{diam}\{\uu\in\mathcal B:\|\bm f(\uu)\|<1/j\}\longrightarrow0 .
\]
Both conditions are measurable on a fixed countable dense set. The first point in its enumeration satisfying $\|\bm f(\uu)\|<1/j$ converges to the root.

For an isolated fit or reference draw, failure of its pilot or root selection gives score zero. For the joint procedure any observed failure gives
\[
 T_b=\hh M_b=Z_b=0,\quad \hh S_b=1,\quad \hh{\RR}=\I_B,\quad
 p_b=\widetilde p_b=P_r=1/2\quad (b\le B),
\]
including the table rule. All fitted identities below concern successful fits. The theory uses the selected exact root. The baseline solver starts from equal weights, multiplies $d_i$ by $(P_{ii}/c)^{-0.8}$ and rescales to mean one. Both the baseline and accelerated solvers check the residual and pilot distance.

\begin{lemma}\label{lem:fit}
Under Assumptions~\ref{a:model} and~\ref{a:dim}, with probability tending to one the selected root $\widehat{\bm\gamma}$ exists, and $\bm F_0$ has a unique zero $\bm\gamma_0$ on $\bm1^\perp$ within $\|\bm\gamma\|_\infty\le N^{-1/8}$. Moreover,
\[
\begin{gathered}
 \|\bm\gamma_0\|_\infty+\|\widehat{\bm\gamma}\|_\infty=O_{\mathrm P}(v_N),\qquad
 \|\bm\gamma_0\|=O_{\mathrm P}(1),\\
 \|\widehat{\bm\gamma}-\bm\gamma_0\|_\infty
 =O_{\mathrm P}(v_N^2+s_{\max}^2/N)=o_{\mathrm P}(N^{-1/2}),\\
 \|\widehat{\bm\gamma}-\bm\gamma_0\|=O_{\mathrm P}(N^{-1/2}).
\end{gathered}
\]
At the selected root, $\|(\mathbf E^{\top}\mathbf E/N)^{-1}\|_{\mathrm{op}}=O_{\mathrm P}(1)$.
\end{lemma}

\begin{proof}[Proof of Lemma~\ref{lem:fit}]
Let $\mL_s=\diag(s_i)\mX(\mX^\top\diag(s_i)\mX)^{-1}$. Chebyshev's inequality gives errors $O_{\mathrm P}(N^{-1/2})$ for the first two group moments of $s_i$. Since $\mu\ge(\E s^{-2})^{-1/2}=1$,
\[
 \mathbf L_s^{\top}\mathbf L_s=(1+r)\mathbf I_2+O_{\mathrm P}(N^{-1/2}),\qquad
 \|\mathbf L(\bm0)-\mathbf L_s\|_{\mathrm{op}}=O_{\mathrm P}(v_N).
\]
As $\mathbf G$ is independent of $\bm s$, for each $\bm s$-measurable unit vector $\bm u$ rotational invariance gives
\[
 \mathbf Q_*\bm u=\alpha\bm u+\sqrt{\alpha(1-\alpha)}\,\bm v,\qquad
 \alpha\sim{\rm Beta}(k/2,(N-k)/2),
\]
where $\bm v$ is uniform on the unit sphere in $\bm u^\perp$. Indeed $\alpha=\|\mathbf Q_*\bm u\|^2$ is a ratio $A_1/(A_1+A_2)$ for independent $\chi_k^2,\chi_{N-k}^2$ variables $A_1,A_2$. For $0<x<1/2$,
\[\begin{aligned}
 \Pr\{|\alpha-c|>x\mid\bm s\}
 &\le \Pr\{|A_1/N-c|>x/4\}+\Pr\{|(A_1+A_2)/N-1|>x/4\}\\
 &\le 4e^{-C N x^2}.
\end{aligned}\] The Gaussian representation of the uniform direction gives
\[
 \alpha-c=O_{\mathrm P}(N^{-1/2}),\quad
 \|\bm v\|_\infty=O_{\mathrm P}(v_N),\quad
 \E(\textstyle\sum_i v_i^4\mid\bm s)\le 3/(N-1).
\]
Indeed $\E(v_i^4\mid\bm s)=3(1-u_i^2)^2/\{(N-1)(N+1)\}$. Polarizing with columns of $\mX,\mL_s$ and using the bound on $\mL(\bm0)-\mL_s$ gives at $\bm\gamma=\bm0$
\[
 \mathbf U=c\mathbf I_2+O_{\mathrm P}(v_N),\qquad
 \mathbf V=c\mathbf I_2+O_{\mathrm P}(v_N),\qquad
 \mathbf K=(qD/c)\mathbf I_2+O_{\mathrm P}(v_N).
\]
Set $\delta_N=v_N+s_{\max}/\sqrt N$. Write $\|\mathbf M\|_{2,\infty}=\max_i\|\mathbf M_{i\cdot}\|$. For $\mathbf M$ equal to $\mathbf L,\mathbf Q\mathbf X,\mathbf Q\mathbf L$ or $\mathbf H$ at zero,
\[
 \|\mathbf M\|_{2,\infty}=O_{\mathrm P}(\delta_N),\qquad
 \sum_i\|\mathbf M_{i\cdot}\|^4=O_{\mathrm P}(N^{-1}).
\]
Indeed $\sum_i s_i^4=O_{\mathrm P}(N)$, and changing $\mathbf L_s$ to $\mathbf L(\bm0)$ costs $O_{\mathrm P}(v_N)$ in Frobenius norm, with $v_N^4=o(N^{-1})$. Lemma~\ref{lem:reduce} gives at zero
\[
 \|\mathbf P-\mathbf Q_*\|_{2,\infty}=O_{\mathrm P}(\delta_N),\qquad
 \|\diag(\mathbf P-\mathbf Q_*)\|_\infty=O_{\mathrm P}(\delta_N^2).
\]
The beta representation with $\bm u$ a coordinate vector and a union bound imply
\[
 \|\bm F_0(\bm0)\|_\infty=O_{\mathrm P}(v_N),\qquad
 \E\|\bm F_0(\bm0)\|^2=O(1),\quad
 \|\bm F(\bm0)\|_\infty=O_{\mathrm P}(v_N).
\]
For $\rho=8N^{-1/8}$, uniformly on $\|\bm\gamma\|_\infty\le\rho$, $\|\mathbf W-\mathbf I\|_{\mathrm{op}}\le2\rho$. If $\mathbf O$ is an orthonormal basis matrix for $\operatorname{col}(\mathbf G)$, then
\[
 \mathbf Q=\mathbf W\mathbf O(\mathbf O^{\top}\mathbf W^2\mathbf O)^{-1}
 \mathbf O^{\top}\mathbf W,\qquad
 \|\mathbf Q-\mathbf Q_*\|_{\mathrm{op}}
 +\|\mathbf L-\mathbf L(\bm0)\|_{\mathrm{op}}=O_{\mathrm P}(\rho).
\]
Each nonzero entry of $\mL$ changes by a factor in $[e^{-2\rho},e^{2\rho}]$. The inverse bounds for $\mU,\mK$ persist. Applying Lemma~\ref{lem:reduce} and the row bounds for $\mQ_*\mL(\bm0)$ and $\mP(\bm0)-\mQ_*$ gives
\[
 \|\mathbf P-\mathbf P(\bm0)\|_{\mathrm{op}}=O_{\mathrm P}(\rho),\qquad
 \|(\mathbf I-\mathbf P)\mathbf L\|_{2,\infty}=O_{\mathrm P}(\rho+\delta_N).
\]
For an increment $\bm z$ write $\mathbf Z_1=\diag(\bm z)$. Differentiating the fitted means and the residual projector gives
\[
 \begin{aligned}
 d\mathbf B&=\mathbf A^{-1}\mathbf X^{\top}\mathbf Z_1\mathbf E,
 &d\mathbf E&=(\mathbf I-\mathbf L\mathbf X^{\top})\mathbf Z_1\mathbf E,\\
 d\mathbf P&=(\mathbf I-\mathbf P)d\mathbf E(\mathbf E^{\top}\mathbf E)^{-1}
 \mathbf E^{\top}+\text{transpose}.
 \end{aligned}
\]
Let $\mathbf J(\mathbf M)=2\{\diag(\diag\mathbf M)-\mathbf M\circ\mathbf M\}$ with $\circ$ denoting entrywise multiplication. For $\mathbf C=(\mathbf I-\mathbf P)\mathbf L$,
\[
 D\bm F_0=\mathbf J(\mathbf Q),\qquad
 D\bm F=\mathbf J(\mathbf P)-2\sum_{g=1}^2
 \diag(\mathbf C_{\cdot g})\mathbf P\diag(\mathbf X_{\cdot g}).
\]
The correction has induced $\infty$-norm at most $4\|\mathbf C\|_{2,\infty}$ by rowwise Cauchy--Schwarz, and Euclidean operator norm at most $4\|\mathbf C\|_{2,\infty}/\sqrt{\min_g n_g}$. For two projectors,
\[
 \max_i\sum_j|M_{ij}^2-(M'_{ij})^2|\le 2\|\mathbf M-\mathbf M'\|_{2,\infty}.
\]
Symmetry gives the same operator bound for the squared-entry difference. Thus on the entire ball, with $\|\cdot\|_{\infty\to\infty}$ the maximum absolute row sum,
\[
 \max_{\bm f\in\{\bm F,\bm F_0\}}
 \max_{\nu\in\{\mathrm{op},\infty\to\infty\}}
 \|D\bm f-\mathbf J(\mathbf Q_*)\|_\nu=O_{\mathrm P}(\rho+\delta_N).
\]
The matrix $\mM=\I_N-\mathbf J(\mQ_*)$ is symmetric and stochastic since $\sum_jQ_{*,ij}^2=Q_{*,ii}$. For some $b>0$, every row of $\mQ_*$ has at least $3N/4$ off-diagonal entries of magnitude $\ge b/\sqrt N$ with probability tending to one. Indeed,
\[
 \frac{((Q_*)_{ij})_{j\ne i}}{\sqrt{(Q_*)_{ii}\{1-(Q_*)_{ii}\}}}
 \ \stackrel{d}{=}\ \bm z/\|\bm z\|,\quad \bm z\sim N_{N-1}(\bm0,\mathbf I).
\]
Choose $a>0$ with $\Pr(|z_1|>a)>0.9$. Binomial, chi-square and beta tails bound the failure probability in each row by $C e^{-c_1N}$. Every two rows of $\mM$ then share at least $N/2$ entries bounded below by $2b^2/N$. Thus
\[
 \min_{i,j}\sum_l\min(M_{il},M_{jl})\ge b^2,\qquad
 \operatorname{osc}(\mathbf M\bm x)\le(1-b^2)\operatorname{osc}(\bm x),
\]
where $\operatorname{osc}(\bm x)=\max_i x_i-\min_i x_i$. Subtracting the common row mass gives the oscillation bound. Applying it to eigenvectors on $\bm1^\perp$ gives the same Euclidean contraction by symmetry.
\[
 \|\bm x\|_\infty\le\operatorname{osc}(\bm x)\le2\|\bm x\|_\infty
 \quad(\bm x\in\bm1^\perp),\qquad
 \bm1^{\top}\bm f=0\quad(\bm f=\bm F,\bm F_0).
\]
For $\bm f=\bm F,\bm F_0$, set $\mathcal A_{\bm f}(\bm x)=\bm x-\bm f(\bm x)$. On the convex set $\mathcal D_\rho=\{\bm1^\top\bm x=0,\operatorname{osc}(\bm x)\le\rho\}$, write
\[
 D\mathcal A_{\bm f}=\mathbf M+\boldsymbol\Delta,\qquad
 \sup_{\mathcal D_\rho}(\|\boldsymbol\Delta\|_{\infty\to\infty}+\|\boldsymbol\Delta\|_{\mathrm{op}})=o_{\mathrm P}(1).
\]
Since $\operatorname{osc}(\boldsymbol\Delta\bm z)\le 2\|\boldsymbol\Delta\|_{\infty\to\infty}\operatorname{osc}(\bm z)$ on $\bm1^\perp$, integration along line segments gives, with probability tending to one,
\[
 \|\mathcal A_{\bm f}(\bm x)-\mathcal A_{\bm f}(\bm y)\|_*
 \le(1-b^2/2)\|\bm x-\bm y\|_*,
 \qquad \bm x,\bm y\in\mathcal D_\rho ,
\]
where $\|\cdot\|_*$ is either the oscillation norm on $\bm1^\perp$ or Euclidean length. Both maps preserve $\mathcal D_\rho$ since
\[
 \operatorname{osc}\{\bm f(\bm0)\}=O_{\mathrm P}(v_N)=o_{\mathrm P}(\rho).
\]
Each map has a unique fixed point in $\mathcal D_\rho$. Bounding the distance from zero by $2\|\bm f(\bm0)\|_*/b^2$ and applying Lemma~\ref{lem:pilot} gives
\[
 \max(\|\bm\gamma_0\|_\infty,\|\hh{\bm\gamma}\|_\infty,\|\bm\gamma_{\rm in}\|_\infty)
 =O_{\mathrm P}(v_N),\qquad
 \|\bm\gamma_0\|\le2\|\bm F_0(\bm0)\|/b^2.
\]
Both roots therefore lie in their specified balls with probability tending to one. Both balls lie in $\mathcal D_\rho$ since the larger oscillation is at most $6N^{-1/8}+2\|\bm\gamma_{\rm in}\|_\infty$. For any candidate $\xx$ in the pilot ball,
\[
 \|\bm x-\hh{\bm\gamma}\|_\infty\le 2\operatorname{osc}\{\bm F(\bm x)\}/b^2 .
\]
A relative residual $\max_i|P_{ii}/c-1|\le u$ therefore bounds the centered log-weight error by $4cu/b^2$. From $\bm\gamma_{\rm in}\in\mathcal D_\rho$ the contraction gives the convergent iteration, up to scale,
\[
 d_i^{(0)}=r_i^{-1},\qquad
 d_i^{(l+1)}=d_i^{(l)}\exp\{c-P_{ii}(\bm d^{(l)})\},\qquad l\ge0.
\]

At $\bm\gamma_0$, the row and fourth-power bounds for $\mQ\mX,\mH$ persist since both change by $O_{\mathrm P}(v_N)$ in Frobenius norm. Lemma~\ref{lem:reduce} gives
\[\begin{gathered}
 \bm F(\bm\gamma_0)=
 \diag\{\mathbf H\mathbf K^{-1}\mathbf H^{\top}
 -\mathbf Q\mathbf X\mathbf U^{-1}\mathbf X^{\top}\mathbf Q\},\\
 \|\bm F(\bm\gamma_0)\|_\infty=O_{\mathrm P}(\delta_N^2),\qquad
 \|\bm F(\bm\gamma_0)\|=O_{\mathrm P}(N^{-1/2}).
\end{gathered}\]
For either norm, applying the contraction to $\bm\gamma_0$ and $\hh{\bm\gamma}$ gives
\[
 (b^2/2)\|\hh{\bm\gamma}-\bm\gamma_0\|_*
 \le \|\bm F(\bm\gamma_0)\|_* .
\]
This proves both rates as $\sqrt N\,\delta_N^2=O_{\mathrm P}(\ln N/\sqrt N+N^{-\eta/(2(4+\eta))})=o_{\mathrm P}(1)$. At $\hh{\bm\gamma}$, polarization and the projector perturbation bound imply
\[
 \|(\mathbf L^{\top}\mathbf L)^{-1/2}\mathbf L^{\top}\mathbf Q\mathbf L
   (\mathbf L^{\top}\mathbf L)^{-1/2}\|_{\mathrm{op}}=c+o_{\mathrm P}(1).
\]
This norm equals $\|\Pi_{\mL}\mQ\|_{\op}^2$. Since $(\I_N-\Pi_{\mL})\mE=(\I_N-\Pi_{\mL})\mZ$ and $\mQ\mZ=\mZ$,
\[
 \sigma_{\min}(\mathbf E)\ge
 \sigma_{\min}\{(\mathbf I-\Pi_{\mathbf L})\mathbf Z\}
 \ge\sqrt{q+o_{\mathrm P}(1)}\,\min_i w_i\,\sigma_{\min}(\mathbf G).
\]
The Gaussian singular value bound of Lemma~\ref{lem:pilot} and $\min_i w_i=1+o_{\mathrm P}(1)$ give the claim.
\end{proof}

\section{Linearization and projection dependence}\label{sec:lin}
Use the notation of Appendix~\ref{sec:hdfit}. Write $\bar x_g,\overline{x^2}_g$ for the first two moments of $x_i$ in group $g$ and omit $g$ for pooled moments. With $\mL_s$ from Lemma~\ref{lem:fit}, put
\[
 \mJ_s=\mL_s+(q/c)\mX,\qquad \vv_0=\mJ_s\avec/\|\mJ_s\avec\|,\qquad
 \epsilon_N=v_N+N^{-\eta/(2(4+\eta))}.
\]
Here $\mX^\top\mJ_s=\I_2/c$. Let $T_b^0$ denote the statistic on the same errors with equal locations.

\begin{lemma}\label{lem:lin}
Under Assumptions~\ref{a:model} and~\ref{a:dim}, with $\mQ_{*b}$ the projector onto the Gaussian design in projection $b$,
\begin{align}
 \frac{\hh M_b-NM_0}{\sqrt N}
 &=N^{-1/2}\sum_{i=1}^N\xi_{g(i)}(s_i)+O_{\mathrm P}(N^{-1/2}),\label{eq:radial}\\
 \frac{T_b^0/f_k-\hh M_b}{\sqrt N}
 &= S_0\,\frac{\sqrt N\,\vv_0^{\top}(\mQ_{*b}-c\I_N)\vv_0}{\sqrt{2cq}}+O_{\mathrm P}(\epsilon_N).
 \label{eq:haar}
\end{align}
Moreover $\hh S_b/\sqrt N=S_0+O_{\mathrm P}(N^{-1/2})$.
\end{lemma}
\begin{proof}[Proof of Lemma~\ref{lem:lin}]
Suppress $b$. Write $\ell_i=\ln(\|\bm g_i\|/\sqrt p)$. Lemma~\ref{lem:fit} gives
\[
 \ln(d_i/s_i)=\ell_i^\circ+e_i,\qquad
 \ell_i^\circ=\gamma_{0i}+\ell_i,\quad
 \bm e=\hh{\bm\gamma}-\bm\gamma_0 ,
\]
with $\max_i|\ell_i^\circ|=O_{\mathrm P}(v_N)$ and $\|\bm e\|=O_{\mathrm P}(N^{-1/2})$. Extend $\bm\gamma_0$ by zero on failure of its own root condition. This function of $\mG$ is permutation equivariant and invariant under row sign flips. Exchangeability and $\bm1^\top\bm\gamma_0=0$ give
\[
 \E\{(\textstyle\sum_{i\in g} \gamma_{0i})^2\mid\{\gamma_{0i}\}_{\rm unordered}\}
 =\frac{n_g(N-n_g)}{N(N-1)}\|\bm\gamma_0\|^2=O_{\mathrm P}(1).
\]
On $\max_i|\|\bm g_i\|^2/p-1|<1/2$, Taylor expansion of $\ell_i$ about one and the chi-square variance $2p$ imply
\[\begin{gathered}
 \sum_{i\in g}\ell_i
 =\frac12\sum_{i\in g}(\|\bm g_i\|^2/p-1)+
 O\left(\sum_i(\|\bm g_i\|^2/p-1)^2\right)=O_{\mathrm P}(1),\\
 \sum_i\ell_i^2=O_{\mathrm P}(1).
\end{gathered}\]
Condition on all Gaussian vectors. For $j=1,2$, independence of the $s_i$ and the fourth moment bound give
\[
 \E\!\left[\left(\sum_{i\in g}s_i^j\ell_i^\circ\right)^2+
        \sum_i s_i^j(\ell_i^\circ)^2\,\middle|\,(\bm g_i)_i\right]
 \le C\!\left\{\left(\sum_{i\in g}\ell_i^\circ\right)^2+
             \sum_i(\ell_i^\circ)^2\right\}=O_{\mathrm P}(1).
\]
The terms inside the expectation are $O_{\mathrm P}(1)$ by conditional Markov's inequality. For the dependent errors,
\[
 \sum_i s_i^j|e_i|\le\left(\sum_i s_i^{2j}\right)^{1/2}\|\bm e\|=O_{\mathrm P}(1).
\]
Using $|e^{j(\ell_i^\circ+e_i)}-1-j\ell_i^\circ|\le C((\ell_i^\circ)^2+|e_i|)$ when $\max_i(|\ell_i^\circ|+|e_i|)\le1$ yields
\[
 \overline{d^j}_g-\overline{s^j}_g
 =\frac j{n_g}\sum_{i\in g}s_i^j \ell_i^\circ+O_{\mathrm P}(N^{-1})
 =O_{\mathrm P}(N^{-1}).
\]
In particular $\bar d=\bar s+O_{\mathrm P}(N^{-1})$. In \eqref{eq:cs}, $u_g=\bar d_g/\bar d$ and $v_g=\overline{d^2}_g/\bar d^2$. With $b_g=q\bar s_g^2+c\overline{s^2}_g$, expansion about $(\mu,\nu)$ gives
\[
 \frac{\bar s^2}{b_g}=\frac{1}{D}\left\{1+\frac{2(\bar s-\mu)}{\mu}
 -\frac{2q\mu(\bar s_g-\mu)+c(\overline{s^2}_g-\nu)}{\mu^2D}\right\}+O_{\mathrm P}(N^{-1}).
\]
Since $\mu\ge1$, the denominators stay bounded away from zero in probability. Thus
\[
 \hh M_b/N=\frac cq\sum_g a_g^2\,\frac{\bar s^2}{b_g}+O_{\mathrm P}(N^{-1}),
 \qquad \hh r_b=\overline{d^2}/\bar d^2-1=r+O_{\mathrm P}(N^{-1/2}),
\]
which gives \eqref{eq:radial} and the scale claim by \eqref{eq:cs}.

By Lemma~\ref{lem:fit} and $s_{\max}=O_{\mathrm P}(N^{1/(4+\eta)})$,
\[
 \sqrt N\|\bm e\|_\infty
 =O_{\mathrm P}\left(\frac{\ln N}{\sqrt N}+\frac{s_{\max}^2}{\sqrt N}\right)
 =O_{\mathrm P}\left(\frac{\ln N}{\sqrt N}+N^{-\eta/\{2(4+\eta)\}}\right)
 =O_{\mathrm P}(\epsilon_N),
\]
since $(\ln N)/\sqrt N=o(N^{-\eta/\{2(4+\eta)\}})$ for fixed $\eta>0$. Let $\mQ_\circ=\Pi_{\diag(\exp\bm\gamma_0)\mG}$, $\mL_\circ$ the corresponding $\mL$, $\mB_\circ=(\mX,\mL_\circ)$ and $\mB_s=(\mX,\mL_s)$. The projector formula and Lemma~\ref{lem:fit} give
\begin{align*}
 \|\mQ-\mQ_\circ\|_{\op}+\|\mL-\mL_\circ\|_{\op}&=O_{\mathrm P}(\epsilon_N/\sqrt N),\\
 \|\mQ_\circ-\mQ_*\|_{\op}&=O_{\mathrm P}(v_N),\qquad
 |(\mB_\circ-\mB_s)_{ij}|\le O_{\mathrm P}(v_N)|(\mB_s)_{ij}|
\end{align*}
uniformly in $i,j$. Let $\mD_\varepsilon=\diag(\varepsilon_i)$ with independent Rademacher entries independent of the data. The replacement $\bm g_i\mapsto\varepsilon_i\bm g_i$ preserves the law and acts by
\[
 (\bm\gamma_0,\bm\ell,\mB_\circ,\mB_s)\mapsto
 (\bm\gamma_0,\bm\ell,\mB_\circ,\mB_s),\qquad
 \mQ_j\mapsto\mD_\varepsilon\mQ_j\mD_\varepsilon\quad (j=\circ,*).
\]

For columns $\xx,\bm y$ of $\mB_s$ and their counterparts $\xx_\circ,\bm y_\circ$, define
\[
 a_{ij}=x_{\circ i} y_{\circ j}Q_{\circ,ij}-x_i y_j Q_{*,ij},\qquad
 W_\varepsilon=\sum_{i\ne j}\varepsilon_i\varepsilon_j a_{ij}.
\]
Conditional on all rows and radii, $W_\varepsilon$ has mean zero and variance at most $2\sum_{i\ne j}a_{ij}^2$, since only identical or reversed pairs survive averaging. For any matrix $\mM$,
\[
 \sum_{i,j} x_i^2y_j^2 M_{ij}^2
 \le \tfrac12\Big(\sum_i x_i^4+\sum_j y_j^4\Big)\|\mM\|_{\op}^2 .
\]
The fourth-power sums are $O_{\mathrm P}(N^{-1})$ by the moment bound on $s$. Applying this inequality to $\mQ_\circ-\mQ_*$ and $\mQ_\circ$ gives
\[
 \sum_{i\ne j}a_{ij}^2
 \le O_{\mathrm P}(N^{-1})\{\|\mQ_\circ-\mQ_*\|_{\op}^2+O_{\mathrm P}(v_N^2)\}
 =O_{\mathrm P}(v_N^2/N).
\]
Hence the original off-diagonal difference is $O_{\mathrm P}(v_N/\sqrt N)$ by equality in law. On success $\diag(\mQ_\circ)=c\bm1$. Given $\bm s$, the diagonal entries of $\mQ_*$ are exchangeable with fixed sum, variance $2cq/(N+2)$ and pairwise covariance $-2cq/\{(N+2)(N-1)\}$. Thus
\[
 \E\!\left[\left\{\sum_i x_i y_i(Q_{*,ii}-c)\right\}^2\middle|\bm s\right]
 \le\frac{C}{N}\sum_i x_i^2 y_i^2=O_{\mathrm P}(N^{-2}).
\]
Truncating the conditional Chebyshev bounds at one gives the unconditional rates. For $\mB_d=(\mX,\mL)$,
\[
 \mB_d^{\top}(\mQ-c\I_N)\mB_d
 =\mB_s^{\top}(\mQ_*-c\I_N)\mB_s+O_{\mathrm P}(\epsilon_N/\sqrt N)=O_{\mathrm P}(N^{-1/2}).
\]
The final order follows by polarization of the beta law in Lemma~\ref{lem:fit}. Since $\mX^{\top}\mL=\I_2$, expanding $\mK$ of Lemma~\ref{lem:reduce} at $\mU=\mV=c\I_2$ yields
\begin{align*}
 \mK_d&=q\{(q/c)\I_2+\mL^{\top}\mL\}=(qD/c)\I_2+O_{\mathrm P}(N^{-1/2}),\\
 \mK-\mK_d
 &=-\mL^{\top}(\mQ-c\I_N)\mL-\frac qc(\mV+\mV^{\top}-2c\I_2)
 -\frac{q^2}{c^2}(\mU-c\I_2)+O_{\mathrm P}(N^{-1})\\
 &=-\mJ_s^{\top}(\mQ_*-c\I_N)\mJ_s+O_{\mathrm P}(\epsilon_N/\sqrt N).
\end{align*}
The matrix $\mL^{\top}\mL$ is diagonal with entries $\overline{d^2}_g/\bar d_g^2$. Thus
\[
 \bar d^2\avec^{\top}\mA^{-1}\mK_d^{-1}\mA^{-1}\avec=\hh M_b/N,\qquad
 \bar d\,\mK_d^{-1}\mA^{-1}\avec=\frac c{qD}\avec+O_{\mathrm P}(N^{-1/2}).
\]
For $\mD_K=\mK-\mK_d$, the expansion
\[
 \mK^{-1}=\mK_d^{-1}-\mK_d^{-1}\mD_K\mK_d^{-1}
 +\mK_d^{-1}\mD_K\mK_d^{-1}\mD_K\mK^{-1}
\]
has last term $O_{\mathrm P}(N^{-1})$ in operator norm. Since $\mX^\top\mL_s=\I_2$,
$\|\mJ_s\avec\|^2=1+r+2q/c+q^2/c^2+O_{\mathrm P}(N^{-1/2})=H/c^2+O_{\mathrm P}(N^{-1/2})$. Combining with Lemma~\ref{lem:reduce} yields
\[
 T_b^0/(N f_k)-\hh M_b/N
 =\frac{H}{q^2D^2}\vv_0^{\top}(\mQ_*-c\I_N)\vv_0+O_{\mathrm P}(\epsilon_N/\sqrt N),
\]
which is \eqref{eq:haar}.
\end{proof}

\begin{lemma}\label{lem:overlap}
Under Assumptions~\ref{a:model} and~\ref{a:dim}, $\RR$ in \eqref{eq:overlap} is a correlation matrix with nonnegative entries. For each deterministic sequence of projected frames, with constants independent of the frames,
\[
 \tr(\mQ_{*b}\mQ_{*h})/N=c^2+cqR_{bh}+O_{\mathrm P}(v_N),\qquad
 \|\hh{\RR}-\RR\|_{\op}=O_{\mathrm P}(v_N).
\]
\end{lemma}
\begin{proof}[Proof of Lemma~\ref{lem:overlap}]
The $\omega_{bh}$ form a Gram matrix of $\mQ_b^{\top}\mQ_b/\sqrt k$. Taking tensor powers shows each entrywise integer power is positive semidefinite. Thus
\[
 R_{bh}=q\sum_{j\ge1}c^{j-1}\omega_{bh}^j\ge0,\qquad R_{bb}=1,\qquad \RR\succeq0 .
\]
Rotate the two Gaussian designs on the right by the singular vectors of $\mQ_b\mQ_h^{\top}$. Their columns now form independent pairs $(\xx_j,\bm y_j)$ of standard Gaussian vectors in $\R^N$ with
\[
 \E\xx_j\bm y_j^{\top}=\rho_j\I_N,\quad
 0\le\rho_j\le1,\qquad \sum_j\rho_j^2=k\omega_{bh}.
\]
Write $\mF=\I_N-\mQ_{*b}$ and $\mD=\I_N-\mQ_{*h}$. Subscripts $j$ denote deletion of column $j$ from the corresponding design. For $u=N^{-1}\tr(\mF\mD)$,
\[
 \mF=\mF_j-\frac{\mF_j\xx_j\xx_j^{\top}\mF_j}{\xx_j^{\top}\mF_j\xx_j},\qquad
 \left|N^{-1}\tr(\mD_j\mF_j)-u\right|\le 2/N .
\]
Given the other pairs $\mathcal G_{-j}$, $(\xx_j,\bm y_j)$ is a Gaussian image of operator norm at most $\sqrt2$, even for $\rho_j=1$. Each normalized form $W_{ja}$ below then has symmetric coefficient of norm $\le 2/N$ in standard normal coordinates. The bound in Lemma~\ref{lem:pilot} gives
\[
 \Pr\Big\{\max_{j\le k,\,a\le 5}|W_{ja}-\E(W_{ja}\mid\mathcal G_{-j})|>x\Big\}
 \le 10k e^{-C N x^2}
\]
for small $x>0$. Since $\tr\mD_j=\tr\mF_j=Nq+1$, the following estimates hold uniformly in $j$,
\begin{align*}
 N^{-1}\bm y_j^{\top}\mD_j\bm y_j&=q+O_{\mathrm P}(v_N),&
 N^{-1}\xx_j^{\top}\mF_j\xx_j&=q+O_{\mathrm P}(v_N),\\
 N^{-1}\bm y_j^{\top}\mD_j\mF_j\bm y_j&=u+O_{\mathrm P}(v_N),&
 N^{-1}\bm y_j^{\top}\mD_j\mF_j\xx_j&=\rho_j u+O_{\mathrm P}(v_N),\\
 N^{-1}\xx_j^{\top}\mF_j\bm y_j&=\rho_j q+O_{\mathrm P}(v_N).
\end{align*}
The full $\mF$ depends on $\xx_j$. Substituting the rank-one update above, and using $q$ bounded away from zero, gives uniformly in $j$
\[
 N^{-1}\bm y_j^\top\mD_j\mF\bm y_j
 =u-\frac{(\rho_j u)(\rho_j q)}{q}+O_{\mathrm P}(v_N)
 =u(1-\rho_j^2)+O_{\mathrm P}(v_N).
\]
The vectors $\bm w_j=\mD_j\bm y_j/(\bm y_j^{\top}\mD_j\bm y_j)$ lie in the span of the second design and satisfy $\bm w_j^\top\bm y_i=\ind\{i=j\}$. Thus $\I_N-\mD=\sum_j\bm y_j\bm w_j^\top$. Taking traces against $\mF$ gives
\[
 q-u=\frac1N\sum_j\frac{\bm y_j^{\top}\mD_j\mF\bm y_j}{\bm y_j^{\top}\mD_j\bm y_j}
 =\frac{cu}{q}(1-\omega_{bh})+O_{\mathrm P}(v_N),\qquad
 u=\frac{q^2}{1-c\omega_{bh}}+O_{\mathrm P}(v_N).
\]
Consequently $N^{-1}\tr(\mQ_{*b}\mQ_{*h})=2c-1+u=c^2+cqR_{bh}+O_{\mathrm P}(v_N)$. At each fitted root $\mP_b=\mP$ by Lemma~\ref{lem:reduce}, and Lemma~\ref{lem:fit} yields
\[
 {\rm rank}(\mP-\mQ)\le4,\qquad
 \|\mQ-\mQ_*\|_{\op}=O_{\mathrm P}(v_N).
\]
The difference of two orthogonal projectors has operator norm at most one. Thus each replacement costs at most $4/N+O_{\mathrm P}(v_N)$ in normalized trace. Since $B$ is fixed and $cq$ stays bounded away from zero, this gives the operator norm rate.
\end{proof}

\begin{proof}[Proof of Theorem~\ref{th:null}]
Given $\bm s$, the vector $\vv_0$ is fixed. The $N\times p$ matrix with rows $\bm g_i^\top$ is invariant under left rotations, which conjugate all $\mQ_{*b}$ simultaneously. Thus for an independent $\bm y\sim N_N(\bm0,\I_N)$,
\[
 \big(\vv_0^{\top}\mQ_{*b}\vv_0-c\big)_{b\le B}
 \ \stackrel d=\ 
 \left(\frac{\bm y^{\top}(\mQ_{*b}-c\I_N)\bm y}{\|\bm y\|^2}\right)_{b\le B}.
\]
This law is independent of $\bm s$. For fixed $\bm t\in\R^B$ let $\mM=\sum_b t_b(\mQ_{*b}-c\I_N)$. Then
\[
 \tr\mM=0,\quad\|\mM\|_{\op}\le\sum_b|t_b|,\quad
 \tr(\mM^2)/(Ncq)=\bm t^{\top}\RR\bm t+O_{\mathrm P}(v_N).
\]
Conditional on the projectors, let $\lambda_j$ be the eigenvalues of $\mM$. Gaussian integration gives
\begin{align*}
 &\E\{\exp(\mathrm i\bm y^{\top}\mM\bm y/\sqrt{2Ncq})\mid(\mQ_{*b})_b\}\\
 &\quad=\exp\left\{-\tfrac12\sum_j\ln(1-2\mathrm i\lambda_j/\sqrt{2Ncq})\right\}
 =\exp\left\{-\frac{\tr(\mM^2)}{2Ncq}+O_{\bm t}(N^{-1/2})\right\}.
\end{align*}
Here $\sum_j|\lambda_j|^3\le\|\mM\|_{\op}\tr(\mM^2)=O_{\bm t}(N)$. If $\RR\to\RR_0$, the bounded transform converges in mean to $\exp(-\bm t^\top\RR_0\bm t/2)$.

Since $\|\bm y\|^2/N=1+O_{\mathrm P}(N^{-1/2})$ and $S_0$ is bounded away from zero, \eqref{eq:haar} and Lemma~\ref{lem:overlap} now give
\[
 \bm Z\td N_B(\bm0,\RR_0),\qquad
 \hh{\RR}\tp\RR_0.
\]
Both $\bm Z$ and $N_B(\bm0,\RR)$ therefore converge in law to the same limit, with continuous margins even for singular $\RR_0$. Let $F_N,G_N$ denote their cdfs. Use a finite grid in $[-\infty,\infty]^B$ with standard normal mass $\le\epsilon$ per marginal interval. Monotonicity gives
\[
 \sup_{\xx}|F_N(\xx)-G_N(\xx)|
 \le \max_{\xx\ {\rm on\ grid}}|F_N(\xx)-G_N(\xx)|+B\epsilon
 = B\epsilon+o(1).
\]
Let $\epsilon\downarrow0$. Compactness gives the claim for every frame sequence, hence conditionally for random frames. The centered summands in \eqref{eq:radial} are independent with bounded second moments. Thus
\[
 \hh M_b/N=M_0+O_{\mathrm P}(N^{-1/2}),\qquad
 T_b/(kf_k)=M_0/c+O_{\mathrm P}(N^{-1/2})
\]
by \eqref{eq:haar} and the beta bound for the leading quadratic form.
\end{proof}

\section{Cauchy calibration}\label{sec:cauchy}

\begin{lemma}\label{lem:hd-tail}
For fixed $B$, let $\mathcal R_+$ consist of all $B\times B$ correlation matrices with nonnegative entries, including singular matrices. Then
\[
 \sup_{\RR\in\mathcal R_+}|\pi t\Pr_{\RR}\{\calT(\Ga)>t\}-1|\to0\qquad(t\to\infty).
\]
\end{lemma}

\begin{proof}[Proof of Lemma~\ref{lem:hd-tail}]
Put $h(y)=[\cot\{\pi\bar\Phi(y)\}]_+$, $H_j=h(G_j)$, $L_j=h(-G_j)$
and $S=\sum_j H_j$. For $0<\delta<1/B$ and $s>0$ let
\[
 A_i=\{H_i>\delta s\},\qquad
 D_s^+=\sum_i\E\left[\frac{H_i}{S}\mathbf 1_{A_i\cap\{S>s\}}\right].
\]
Take the fractions as zero when $S=0$. On $\{S>s\}$ each omitted fraction is at most $\delta$. By uniformity of $\bar\Phi(G_i)$, for $v>0$,
\[
 (1-B\delta)\Pr(S>s)\le D_s^+\le\Pr(S>s),\quad
 \Pr(H_i>v)=\pi^{-1}\arctan(1/v).
\]
Write $\Pr_i$ and $\E_i$ for probability and expectation given $A_i$.
Choose $x_0>0$ with $h(\sqrt{x_0})=\delta s$. For $\rho_j=R_{ji}$ and
$\sigma_j=\sqrt{1-\rho_j^2}$, Gaussian regression gives
\[
 G_i=\sqrt x>\sqrt{x_0},\qquad G_j=y_j(x),\qquad
 y_j(z)=\rho_j\sqrt z+\sigma_j Z_j.
\]
The vector $(Z_j)_j$ is independent of $x$ and each $Z_j$ is standard normal
when $\sigma_j>0$ and zero otherwise. Translating the normal tail integral gives
\[
 \Pr_i(x-x_0>M)=\bar\Phi(\sqrt{x_0+M})/\bar\Phi(\sqrt{x_0})
 \le e^{-M/2}\qquad(M>0).
\]
Put $g(z)=h(\sqrt z)$ and let $\phi=\Phi'$. By l'H\^opital's rule,
\[
 (\ln g)'(z)=\frac{\pi\phi(\sqrt z)}{\sqrt z\sin\{2\pi\bar\Phi(\sqrt z)\}}
 \longrightarrow\frac12.
\]
The identity $\rho_j^2+\sigma_j^2=1$ gives
\[
 d_j(z)=y_j(z)^2-z= Z_j^2-(\sigma_j\sqrt z-\rho_j Z_j)^2.
\]
For large $s$, $1/4\le(\ln g)'(z)\le1$ on $[x_0/2,\infty)$. Thus for $z\ge x_0$,
\[
 r_j(z)=h(y_j(z))/g(z)\le g(z+Z_j^2)/g(z)\le e^{Z_j^2},\qquad r_i(z)=1.
\]
In particular,
\[
 W=\sum_j r_j(x_0),\qquad R=\sum_j r_j(x)=S/H_i,\qquad
 1\le W,R\le\sum_j e^{Z_j^2}.
\]
Consider $\{x-x_0\le M,\ \max_j|Z_j|\le M\}$ for fixed $M$. If $\sigma_j>x_0^{-1/4}$, then for $z\in[x_0,x]$ and $x_0$ large enough,
\[
 d_j(z)\le M^2-(x_0^{1/4}-M)^2\le-\sqrt{x_0}/2,
 \qquad
 r_j(z)\le\frac{g(z-\sqrt{x_0}/2)}{g(z)}\le e^{-\sqrt{x_0}/8}.
\]
If $\sigma_j\le x_0^{-1/4}$, nonnegativity of $\rho_j$ gives
$y_j(z)/\sqrt z\to1$ uniformly on this interval. Hence
\begin{align*}
 (\ln r_j)'(z)
 &= (\ln g)'(y_j(z)^2)\,\rho_j y_j(z)/\sqrt z-(\ln g)'(z)=o(1),\\
 |r_j(x)-r_j(x_0)|&\le M e^{M^2}\sup_{x_0\le z\le x}|(\ln r_j)'(z)|=o(1).
\end{align*}
Both estimates hold uniformly over the correlations. Thus for every $\eta>0$,
\[
 \limsup_{s\to\infty}\sup_{\mathbf R\in\mathcal R_+}\Pr_i(|R-W|>\eta)
 \le e^{-M/2}+2B\bar\Phi(M)\longrightarrow0\quad(M\to\infty).
\]
Under $\Pr_i$, $Y=H_i/s$ is independent of $W$ and has density
\[
 f_Y(y)=\frac{s\mathbf 1_{\{y>\delta\}}}
 {(1+s^2 y^2)\arctan\{1/(s\delta)\}}\le 2/\delta\qquad(s\delta\ge1).
\]
For $a\ge1$, put $f(a)=a^{-1}\mathbf 1_{\{Y>1/a\}}$. Since $|R^{-1}-W^{-1}|\le|R-W|$,
\begin{align*}
 \E_i|f(R)-f(W)|&\le\eta+\Pr_i(|Y-1/W|\le\eta)+\Pr_i(|R-W|>\eta)\\
 &\le\eta+4\eta/\delta+\Pr_i(|R-W|>\eta).
\end{align*}
Letting $s\to\infty$ and then $\eta\downarrow0$ gives, uniformly in $\mathbf R$,
\begin{align*}
 \pi s\Pr(A_i)\E_i f(R)
 &=\E_i\left[\frac{s}{W}\arctan\left\{\frac{\min(W,1/\delta)}{s}\right\}\right]+o(1)\\
 &=\E_i\min\{1,(\delta W)^{-1}\}+o(1).
\end{align*}
The union bound and $\E_i Z_j^2\le1$ give
\[
 \Pr_i(W>1/\delta)\le \Pr_i\left(\max_j Z_j^2>\ln\{1/(B\delta)\}\right)
 \le B/\ln\{1/(B\delta)\}.
\]
Sum over $i$, use the bounds on $D_s^+$ and let $\delta\downarrow0$ to obtain
\[
 \lim_{s\to\infty}\sup_{\mathbf R\in\mathcal R_+}|\pi s\Pr(S>s)-B|=0.
\]
Finally $\rho_j\sqrt x\ge0$ and $\sigma_j\le1$ give, for fixed $\epsilon>0$,
\begin{align*}
 \Pr_i(L_j>\epsilon s)&\le\pi^{-1}\arctan\{1/(\epsilon s)\},\\
 \Pr(S>s,\max_j L_j>\epsilon s)&\le\sum_{i,j}\Pr(A_i,L_j>\epsilon s)=O(s^{-2}).
\end{align*}
Since $B\calT(\bm G)=S-\sum_j L_j$,
\[
 \Pr\{S>(1+B\epsilon)s\}-O(s^{-2})\le\Pr\{B\calT(\bm G)>s\}\le\Pr(S>s).
\]
Take $s=Bt$ and let $\epsilon\downarrow0$.
\end{proof}

\begin{lemma}\label{lem:cont}
Let $\mathcal F_{\mC}$ be the cdf of $\calT(\Ga)$ for $\Ga\sim N_B(\bm0,\mC)$. For $\RR\in\mathcal R_+$ and any $\bb\in\R^B$, $\calT(\RR^{1/2}\bm y+\bb)$, $\bm y\sim N_B(\bm0,\I_B)$, has a continuous, strictly increasing cdf. Its quantiles are continuous in $(\RR,\bb)$, including limits approached through arbitrary correlation matrices. The fitted cdf $\mathcal F_{\hh{\RR}}$ is also continuous and strictly increasing. For fixed $0<a<1$, under Assumptions~\ref{a:model} and~\ref{a:dim} and any shifts,
\begin{equation}\label{eq:fitcdf}
 \sup_x|\mathcal F_{\hh{\RR}}(x)-\mathcal F_{\RR}(x)|
 +|Q_a(\hh{\RR})-Q_a(\RR)|\tp0.
\end{equation}
\end{lemma}
\begin{proof}[Proof of Lemma~\ref{lem:cont}]
For $\Ga\sim N_B(\bm0,\RR)$, decompose along the sum of the coordinates,
\[
 U=\bm1^{\top}\Ga/\sqrt{\bm1^{\top}\RR\bm1},\qquad
 \Ga=\frac{\RR\bm1}{\sqrt{\bm1^{\top}\RR\bm1}}U+\bm e,\qquad U\perp\!\!\!\perp\bm e.
\]
Every coefficient of $U$ is positive. Conditional on $\bm e$, the map of $U$ is continuous and strictly increasing onto $\R$. For $\RR_j\to\RR$ and $\bb_j\to\bb$, use one standard normal vector $\bm y$ to get
\[
 \calT(\RR_j^{1/2}\bm y+\bb_j)\longrightarrow \calT(\RR^{1/2}\bm y+\bb)\quad\text{almost surely}.
\]
Continuity gives uniform cdf convergence and strict increase gives quantile convergence. Compactness yields $\sup_{\RR\in\mathcal R_+}|Q_a(\RR)|<\infty$. Let $\mP_X=\mX\mX^\top$ project onto the span of the two group indicators. On successful fits, \eqref{eq:hr} implies
\[\begin{gathered}
 \mP_b\mP_X=\bm0,\qquad \mD_b=(\mP_b-c\I_N)/\sqrt{Ncq},\\
 \langle\mathbf D_b,-\mP_X/\sqrt2\rangle_{\rm F}
 =\sqrt2\,c/\sqrt{Ncq}>0 .
\end{gathered}\]
For \eqref{eq:rest}, take an independent standard Gaussian matrix $\mW$. Given the fits, write $\mW=U_0\mD_0+\mW_0$ for its orthogonal decomposition along $\mD_0=-\mP_X/\sqrt2$. Then
\[
 (\langle\mD_b,\mW\rangle_{\rm F})_{b\le B}\sim N_B(\bm0,\hh{\RR}),\qquad
 U_0\sim N(0,1),\qquad U_0\perp\!\!\!\perp\mW_0.
\]
The positive coefficients give strict increase and continuity for the fitted law. On failure $\hh{\RR}=\I_B$. By compactness the cdf and quantile convergence is uniform as $\|\mC-\RR\|_{\op}\to0$ with $\RR\in\mathcal R_+$. Translation invariance and Lemma~\ref{lem:overlap} give \eqref{eq:fitcdf}.
\end{proof}

\begin{proof}[Proof of Theorem~\ref{th:size}]
Take any sequence of frames with $\RR\to\RR_0$. Theorem~\ref{th:null} and Lemma~\ref{lem:cont} yield
\[
 (C,Q_\alpha(\hh{\RR}))\td(\calT(\Ga),Q_\alpha(\RR_0)),\qquad
 \Ga\sim N_B(\bm0,\RR_0).
\]
The limiting statistic has no atom at the limiting cutoff. Hence
\[
 \Pr(P_r\le\alpha\mid\PP)
 =\Pr\{C\ge Q_\alpha(\hh{\RR})\mid\PP\}
 =\alpha+o(1).
\]
Every sequence of frames has a subsequence with converging correlations. Hence the fitted approximation holds uniformly over frames, as does the approximation at fixed $x$
\[
 \Pr(C\ge x\mid\PP)=\Pr_{\RR}\{\calT(\Ga)>x\}+o(1).
\]
Integrating and using Lemma~\ref{lem:hd-tail} with $\pi\alpha t_\alpha\to1$ gives
\[
 \limsup_N|\Pr(C\ge t_\alpha)/\alpha-1|
 \le\sup_{\RR\in\mathcal R_+}|\Pr_{\RR}\{\calT(\Ga)>t_\alpha\}/\alpha-1|\to0
 \quad(\alpha\downarrow0).
\]
Vanishing off-diagonal overlaps imply $\RR\tp\I_B$. For independent standard normal coordinates the characteristic function of the Cauchy average is $\{\exp(-|t|/B)\}^B=\exp(-|t|)$.
\end{proof}

\section{Distribution under alternatives}\label{sec:altapp}

We condition on deterministic full-rank projections, as in Appendix~\ref{sec:lin}. Each whitened Gaussian design has independent standard normal entries. For fixed $B$ the bounds are uniform over full-rank frames.

For one projection, use the polar decomposition
\[
 \mM=\mG^\top\mG/N,\qquad
 \mO=\mG(\mG^\top\mG)^{-1/2},\qquad
 \mG=\sqrt N\,\mO\mM^{1/2}.
\]
Given $\mM$, left orthogonal invariance makes $\mO$ uniform on the orthonormal frames. Hence $\mM,\mO,\bm s$ are independent and $\mQ_*=\mO\mO^\top$. These laws condition only on the projections.

Set $\mS=\mE^\top\mE/N$ and ${\bb_{\rm H}}=\mB^\top\avec$ for this isolated fit. On failure set $(\mS,{\bb_{\rm H}},\bar d)=(\I_k,\bm0,0)$. Write $\mathcal G=\sigma(\bm g_i,s_i:i\le N)$ for the noise variables.

\begin{lemma}\label{lem:signal}
Under Assumptions~\ref{a:model} and~\ref{a:dim}, let $\uu$ be uniform on the unit sphere in $\R^k$ and independent of $\mathcal G$. Put
\[
 L={\bb_{\rm H}}^\top\mS^{-1}\uu,\qquad
 W=\sqrt N(\uu^\top\mS^{-1}\uu-q^{-1}).
\]
There exist independent variables $Y_k$ and $J$, jointly independent of $(\mO,\bm s)$, such that $Y_k$ has the law of $\sqrt k$ times a coordinate of $\uu$, $J\sim\chi^2_{N-k+1}$ and
\begin{align*}
 L&=\frac{\sqrt H}{\mu q^{3/2}D}Y_k+O_{\mathrm P}(v_N),\\
 W&=\sqrt N\,(N/J-q^{-1})+O_{\mathrm P}(N^{-1/2}).
\end{align*}
\end{lemma}
\begin{proof}[Proof of Lemma~\ref{lem:signal}]
Write $\mM_w=\mZ^\top\mZ/N$ and $\mD_1=\mM_w-\mM$. Lemmas~\ref{lem:pilot} and~\ref{lem:fit} give
\[\begin{gathered}
 \|\hh{\bm\gamma}\|=O_{\mathrm P}(1),\quad
 \|\mW-\I_N\|_{\op}=O_{\mathrm P}(v_N),\quad
 \|\mW^2-\I_N\|_{\rm F}=O_{\mathrm P}(1),\\
 \|\mM\|_{\op}+\|\mM^{-1}\|_{\op}
 +\|\mM_w^{-1}\|_{\op}+\|\mS^{-1}\|_{\op}=O_{\mathrm P}(1),\\
 \|\mD_1\|_{\rm F}\le\|\mM\|_{\op}\|\mW^2-\I_N\|_{\rm F}=O_{\mathrm P}(1).
\end{gathered}\]
Since $\mE-\mZ=-\mL\mX^\top\mZ$ has rank at most two, $\mS^{-1}-\mM_w^{-1}$ has rank at most four. The inverse difference identity for $\mM_w$ and $\mM$ therefore gives
\[
 \mD_2=\mS^{-1}-\mM^{-1},\qquad
 \|\mD_2\|_{\rm F}=O_{\mathrm P}(1),\qquad
 \tr\mD_2=-\tr(\mM^{-2}\mD_1)+O_{\mathrm P}(1).
\]
Indeed, the trace remainder from expanding $\mM_w^{-1}$ is bounded by
\[
 \|\mM^{-1}\|_{\op}^2\|\mM_w^{-1}\|_{\op}\|\mD_1\|_{\rm F}^2.
\]
To bound the linear term, recall that for a uniform unit vector $\xx\in\R^d$ and a symmetric $\mC$,
\begin{equation}\label{eq:cesphere}
 \E(\xx^\top\mC\xx)=\frac{\tr\mC}{d},\qquad
 \Var(\xx^\top\mC\xx)=\frac{2\{\tr(\mC^2)-(\tr\mC)^2/d\}}{d(d+2)} .
\end{equation}
Use diagonalization and $\E x_1^4=3\E x_1^2x_2^2=3/\{d(d+2)\}$. Let $D_i=(\mO\mM^{-1}\mO^\top)_{ii}$ and $\bar D=N^{-1}\tr\mM^{-1}$. Given $\mM$, apply \eqref{eq:cesphere} with $d=N$, $\mC=\diag(\mM^{-1},\mathbf0)$, to obtain
\[
 \E\!\left[\sum_i(D_i-\bar D)^2\,\middle|\,\mM\right]
 \le 2\tr(\mM^{-2})/(N+2)=O_{\mathrm P}(1).
\]
Since $\bm1^\top\hh{\bm\gamma}=0$ and $\max_i|D_i|\le\|\mM^{-1}\|_{\op}$, Taylor expansion and Cauchy--Schwarz give
\[
 \tr(\mM^{-2}\mD_1)
 =\sum_i(w_i^2-1)D_i
 =2\sum_i\hh\gamma_i(D_i-\bar D)+O_{\mathrm P}(1)=O_{\mathrm P}(1).
\]
This bound permits the weights to depend on the Gaussian design. Thus $\tr\mD_2=O_{\mathrm P}(1)$. By \eqref{eq:cesphere},
\[
 \E\{(\uu^\top\mD_2\uu)^2\mid\mathcal G\}
 =\frac{(\tr\mD_2)^2+2\|\mD_2\|_{\rm F}^2}{k(k+2)}=O_{\mathrm P}(N^{-2}),
 \quad \uu^\top\mD_2\uu=O_{\mathrm P}(N^{-1}).
\]

For the linear term, the constrained minimizer in Lemma~\ref{lem:reduce} gives
\[
 \mZ(\mE^\top\mE)^{-1}\mZ^\top\mX\mK
 =\mQ\mL+\mQ\mX\mU^{-1}(\I_2-\mV).
\]
Indeed, when $\mX^\top\mZ\bm x=\bm y$, multiplication of the left side by $\bm y$ gives $\mZ\bm x$ at the minimum. There $\mQ_0(\mZ\bm x-\mL\bm y)=\bm0$, so $\mZ\bm x=(\mH+\mL)\bm y$, giving the right side.

By Lemmas~\ref{lem:fit} and~\ref{lem:lin}, in operator norm,
\begin{align*}
 \|\mL-\mL_s\|_{\op}+\|\mQ-\mQ_*\|_{\op}&=O_{\mathrm P}(v_N),\\
 \|\mU-c\I_2\|_{\op}+\|\mV-c\I_2\|_{\op}&=O_{\mathrm P}(N^{-1/2}),\\
 \mK&=(qD/c)\I_2+O_{\mathrm P}(N^{-1/2}),\\
 \mA&=\mu\I_2+O_{\mathrm P}(N^{-1/2}).
\end{align*}
Multiply the minimizer identity on the right by $\mK^{-1}\mA^{-1}\avec$. Using ${\bb_{\rm H}}=\mZ^\top\mX\mA^{-1}\avec$ gives
\begin{align*}
 N^{-1/2}\mW\mO\mM^{1/2}\mS^{-1}{\bb_{\rm H}}
 &=\frac{c}{\mu qD}\mQ_*\mJ_s\avec+O_{\mathrm P}(v_N),\\
 N^{-1/2}\mS^{-1}{\bb_{\rm H}}
 &=\mM^{-1/2}\bm z+O_{\mathrm P}(v_N),\qquad
 \bm z=\frac{c}{\mu qD}\mO^\top\mJ_s\avec .
\end{align*}
Here we premultiply by $\mM^{-1/2}\mO^\top\mW^{-1}$ and use $\|\mW^{-1}-\I_N\|_{\op}=O_{\mathrm P}(v_N)$. Since $\mJ_s$ depends only on $\bm s$, the beta bound of Lemma~\ref{lem:fit} yields
\[
 \|\bm z\|^2
 =\frac{c^2}{\mu^2 q^2D^2}\{c\|\mJ_s\avec\|^2+O_{\mathrm P}(N^{-1/2})\}
 =\frac{cH}{\mu^2 q^2D^2}+O_{\mathrm P}(N^{-1/2}).
\]
For $\bm e=N^{-1/2}\mS^{-1}{\bb_{\rm H}}-\mM^{-1/2}\bm z$, conditioning on the noise gives
\[
 \E\{N(\bm e^\top\uu)^2\mid\mathcal G\}=N\|\bm e\|^2/k=O_{\mathrm P}(v_N^2).
\]
Thus with $\bm x=\mM^{-1/2}\uu$,
\[
 L=\sqrt N\,\bm z^\top\bm x+O_{\mathrm P}(v_N),\qquad
 W=\sqrt N(\|\bm x\|^2-q^{-1})+O_{\mathrm P}(N^{-1/2}).
\]

The vector $\bm x$ is independent of $(\mO,\bm s)$ and rotationally invariant, so its direction is uniform and independent of its length. Conditional on $\uu$, rotate $\uu$ to the first axis. The Schur complement gives
\[
 J=\frac{N}{\|\bm x\|^2}
 \ \stackrel d=\ (\bm g^{(1)})^\top(\I_N-\Pi_{\mG_{-1}})\bm g^{(1)}
 \sim\chi^2_{N-k+1},
\]
where $\bm g^{(1)}$ is the first column of the rotated design and $\mG_{-1}$ contains the other columns. Thus $\|\bm x\|=q^{-1/2}+O_{\mathrm P}(N^{-1/2})$.
The conditional law of
\[
 Y_k=\sqrt k\,\frac{\bm z^\top\bm x}{\|\bm z\|\|\bm x\|}
 \quad\text{given }(\mO,\bm s,J)
\]
is the same for every unit direction $\bm z/\|\bm z\|$, with a fixed unit vector used if $\bm z=\bm0$. Substitution in $L=\sqrt{N/k}\,\|\bm z\|\|\bm x\|Y_k+O_{\mathrm P}(v_N)$ proves the lemma.
\end{proof}

\begin{proof}[Proof of Theorem~\ref{th:raw}]
Write $T_b^{\rm iso},T_b^{0,\rm iso}$ for the isolated statistics under the actual and zero shifts. Separate translations preserve the pilot distances, weights and fitted residuals. Lemma~\ref{lem:reduce} and the zero convention give
\[
 T_b^{\rm iso}/f_k=\bar d^{\,2}({\bb_{\rm H}}+\sqrt m\,\bm d_b)^\top
 \mS^{-1}({\bb_{\rm H}}+\sqrt m\,\bm d_b),\qquad
 T_b^{0,\rm iso}/f_k=\bar d^{\,2}{\bb_{\rm H}}^\top\mS^{-1}{\bb_{\rm H}} .
\]
For an orthogonal $k\times k$ matrix $\mU$, rotate all $\bm g_i$ by
\[
 \mU_p=\mQ_b^\top\mU\mQ_b+\I_p-\mQ_b^\top\mQ_b,\qquad
 \mU_p^\top\mU_p=\I_p,\qquad \mQ_b\mU_p=\mU\mQ_b .
\]
This preserves $\bm s,\bm t$ and the isolated selection event, sends $\mG$ to $\mG\mU^\top$ and leaves $\mQ_*$ unchanged. The isolated fit transforms as
\[
 (\bar d,{\bb_{\rm H}},\mS)\mapsto(\bar d,\mU{\bb_{\rm H}},\mU\mS\mU^\top).
\]
Average over a Haar rotation independent of $\mathcal G$. If $\Delta_b>0$, then $\uu=\mU^\top\bm d_b/\Delta_b$ has the law in Lemma~\ref{lem:signal}. For $\Delta_b=0$ take a fresh independent direction. With $\lambda=\lambda_b$,
\begin{equation}\label{eq:alt}
 T_b^{\rm iso}/f_k\ \stackrel d=\ T_b^{0,\rm iso}/f_k+
 2\sqrt{N\lambda}\,\bar d^2{\bb_{\rm H}}^{\top}\mS^{-1}\uu+
 N\lambda\bar d^2\uu^{\top}\mS^{-1}\uu .
\end{equation}
This equality holds jointly with the invariants of this projection. By Lemma~\ref{lem:fit}, uniformly in the shifts,
\[
 \Pr\{(T_b,T_b^0)\ne(T_b^{\rm iso},T_b^{0,\rm iso})\mid\PP\}
 \le\sum_{j=1}^B\Pr(\text{fit }j\text{ fails}\mid\PP)=o(1).
\]
Lemma~\ref{lem:lin} gives $\bar d^2=\mu^2+2\mu(\bar s-\mu)+O_{\mathrm P}(N^{-1})$. Put
\[
 \xi_{g,\lambda}(s)=\xi_g(s)+2\lambda\mu(s-\mu)/q,\qquad
 W_N=\sqrt N(N/J-q^{-1}).
\]
Substituting \eqref{eq:radial}, \eqref{eq:haar} and Lemma~\ref{lem:signal} into \eqref{eq:alt} yields
\begin{align*}
 \frac{T_b^{\rm iso}/f_k-NM_0-N\lambda\mu^2/q}{\sqrt N}
 &\stackrel d=S_0\frac{\sqrt N\,\vv_0^\top(\mQ_*-c\I_N)\vv_0}{\sqrt{2cq}}
 +N^{-1/2}\sum_i\xi_{g(i),\lambda}(s_i)\\
 &\; +\frac{2\mu\sqrt{\lambda H}}{q^{3/2}D}\,Y_k
 +\lambda\mu^2 W_N+O_{\mathrm P}\big(\epsilon_N+(1+\lambda)v_N\big).
\end{align*}
Given $\bm s$, $\vv_0^\top\mQ_*\vv_0$ has the $\mathrm{Beta}(k/2,(N-k)/2)$ law by the proof of Lemma~\ref{lem:fit}. This law is the same for every $\bm s$, so the first two terms are independent. For independent $A_1\sim\chi_k^2$ and $A_2\sim\chi_{N-k}^2$,
\begin{align*}
 \frac{\sqrt N\,\vv_0^\top(\mQ_*-c\I_N)\vv_0}{\sqrt{2cq}}
 &\ \stackrel d=\ \frac{\sqrt N}{\sqrt{2cq}}\left(\frac{A_1}{A_1+A_2}-c\right)\\
 &=\frac{N}{A_1+A_2}\left\{\sqrt q\,\frac{A_1-k}{\sqrt{2k}}
 -\sqrt c\,\frac{A_2-(N-k)}{\sqrt{2(N-k)}}\right\}\\ &\td N(0,1).
\end{align*}
The scaled beta variable has variance $N/(N+2)$. The limit follows since $(A_1+A_2)/N\tp1$ and the two standardized chi-squares converge to independent standard normals. The first two terms depend only on $(\mO,\bm s)$, so Lemma~\ref{lem:signal} gives independence of all four terms. Moreover,
\[\begin{gathered}
 Y_k\td N(0,1),\qquad
 W_N=-\frac{J-(N-k+1)}{q^2\sqrt N}+O_{\mathrm P}(N^{-1/2}),\\
 \sqrt{q^3/2}\,W_N\td N(0,1).
\end{gathered}\]

Let $\delta=\min(\eta/2,1)$. For the centered radial summands, Assumption~\ref{a:model} gives
\[
 \sup_{g\in\{1,2\},\,\lambda\ge0}\E|\xi_{g,\lambda}(s)/(1+\lambda)|^{2+\delta}
 \le C\E(1+s^{4+2\delta})<\infty .
\]
For $X_i=\xi_{g(i),\lambda}(s_i)/\{(1+\lambda)\sqrt N\}$ and bounded real $t$,
\[
 \sum_i\big|\E e^{\mathrm itX_i}-1+t^2\E X_i^2/2\big|
 \le C|t|^{2+\delta}\sum_i\E|X_i|^{2+\delta}=O(N^{-\delta/2}).
\]
Independence and $\max_i\E X_i^2=O(N^{-1})$ give the Gaussian characteristic function with variance $\sum_i\E X_i^2$ up to $O(N^{-\delta/2})$. The four Gaussian variance contributions on the original $\sqrt N$ scale sum to
\[
 \sum_g\tau_g\E\xi_{g,\lambda}(s)^2+S_0^2+
 \frac{4\lambda\mu^2 H}{q^3D^2}+\frac{2\lambda^2\mu^4}{q^3}=V(\lambda).
\]
Since $\mu\ge1$, $\nu$ is bounded and $c,q$ are bounded away from zero, there exist constants $0<C_1<C_2$ with
\[
 C_1(1+\lambda)^2\le V(\lambda)\le C_2(1+\lambda)^2 .
\]
Write $A_N$ for the sum of the leading terms and $V_j$ for their contributions to $V(\lambda)$. The normalized coefficients are bounded. By independence and uniform convergence of the characteristic functions on compact sets,
\[
 \E\exp\{\mathrm it A_N/\sqrt{V(\lambda)}\}
 =\prod_{j=1}^4\exp\{-t^2V_j/(2V(\lambda))\}+o(1)=e^{-t^2/2}+o(1).
\]
The remainder divided by $\sqrt{V(\lambda)}$ is $O_{\mathrm P}(\epsilon_N+v_N)$ for every frame and shift sequence. The failure bound and continuity of $\Phi$ transfer the uniform cdf limit to $T_b$ conditionally on the projections.
\end{proof}

\begin{proof}[Proof of Theorem~\ref{th:power}]
Keep the actual shift directions in every projection. For $\Delta_b>0$, apply the rotation argument of \eqref{eq:alt} separately to $\bm d_b/\Delta_b$. The bounds for $L$ and $W$ give
\[
 \frac{{\bb_{\rm H}}^{\top}\mS^{-1}\bm d_b}{\Delta_b}=O_{\mathrm P}(1),\qquad
 \frac{\bm d_b^{\top}\mS^{-1}\bm d_b}{\Delta_b^2}=q^{-1}+O_{\mathrm P}(N^{-1/2}).
\]
These are marginal bounds. A union bound makes them simultaneous for fixed $B$, and both shift terms vanish when $\Delta_b=0$. The fitted centering, scale and $\hh{\RR}$ are unchanged by translation.

Write $Z_b^0=(T_b^0/f_k-\hh M_b)/\hh S_b$. Using $\bar d=\mu+O_{\mathrm P}(N^{-1/2})$ and $\hh S_b/\sqrt N=S_0+O_{\mathrm P}(N^{-1/2})$ gives
\begin{align*}
 Z_b-Z_b^0
 &=\frac{2\sqrt m\,\bar d^2}{\hh S_b}{\bb_{\rm H}}^\top\mS^{-1}\bm d_b
 +\frac{m\bar d^2}{\hh S_b}\bm d_b^\top\mS^{-1}\bm d_b\\
 &=O_{\mathrm P}(\sqrt{\lambda_b})+
 \frac{\sqrt N\lambda_b\mu^2}{qS_0}\{1+O_{\mathrm P}(N^{-1/2})\}.
\end{align*}
For each sequence of deterministic frames and shifts, there is a common $K_N=O_{\mathrm P}(1)$ for $b\le B$ such that, on successful fits,
\begin{equation}\label{eq:powerexp}
 |Z_b-Z_b^0-h_b|\le K_N\big(N^{-1/4}\sqrt{h_b}+N^{-1/2}h_b\big),\qquad
 h_b=\frac{\sqrt N\lambda_b\mu^2}{qS_0}.
\end{equation}
For $\max_b h_b\le M$, the error is $O_{\mathrm P}(N^{-1/4})$. For $\epsilon>0$ the cdf error for $\bm Z-\bm h$ is bounded by the cdf error for $\bm Z^0$ in Theorem~\ref{th:null} plus
\[
 \Pr(\|\bm Z-\bm h-\bm Z^0\|_\infty>\epsilon\mid\PP)+2B\epsilon/\sqrt{2\pi}.
\]
The marginal density bound permits singular correlations. Let $N\to\infty$ and then $\epsilon\downarrow0$ for the joint and marginal laws. Along any sequence with $(\RR,\bm h)\to(\RR_0,\bm h_*)$, Theorem~\ref{th:null} and Lemma~\ref{lem:cont} give
\[
 (\bm Z,\hh a)\td(\Ga+\bm h_*,a_0),\qquad
 \Ga\sim N_B(\bm0,\RR_0),\qquad
 a_0=t_\alpha\ \text{or}\ Q_\alpha(\RR_0).
\]
Continuity at $a_0$ gives
\[
 \Pr(C\ge\hh a\mid\PP)\to\Pr_{\RR_0}\{\calT(\Ga+\bm h_*)>a_0\}
 \leftarrow\Pr_{\RR}\{\calT(\Ga+\bm h)>a\}.
\]
Compactness gives uniformity on $\max_b h_b\le M$. Tightness allows $M\to\infty$ for random frames.

For all shifts, on $K_N\le\sqrt N/2$, completing the square in \eqref{eq:powerexp} gives
\[
 \min_b Z_b\ge \min_b Z_b^0+
 \inf_{h\ge0}\{h/2-K_NN^{-1/4}\sqrt h\}
 =\min_b Z_b^0-K_N^2/(2\sqrt N).
\]
Thus $\min_b Z_b$ is bounded below in probability. If $H_*=\max_b h_b\tp\infty$, take a maximizing index $b_*$. By \eqref{eq:powerexp}, $Z_{b_*}/H_*\tp1$ since $\max_b|Z_b^0|=O_{\mathrm P}(1)$. Hence, for $\psi(z)=\cot\{\pi\Fbar(z)\}$,
\[
 C\ge B^{-1}\psi(Z_{b_*})+(1-B^{-1})\psi(\min_b Z_b)\tp\infty .
\]
The critical values are tight by Lemmas~\ref{lem:overlap} and~\ref{lem:cont}.
\end{proof}

Let $\Delta_{\rm fit}$ denote the change from the root to an iterate in the pilot ball with relative diagonal residual $\le u_N\to0$. Under the same log normalization, Lemma~\ref{lem:fit} gives
\[
 \max_i|(\Delta_{\rm fit}d_i)/d_i|+\|\Delta_{\rm fit}\mW\|_{\op}=O_{\mathrm P}(u_N).
\]
Uniformly over these iterates, $\|\mG\|_{\op}=O_{\mathrm P}(\sqrt N)$ and $\|\mD\mX\|_{\op}+\|\mA^{-1}\|_{\op}=O_{\mathrm P}(1)$. Thus the identities in Appendix~\ref{sec:hdfit} give
\begin{align*}
 \|\Delta_{\rm fit}\mA\|_{\op}+\|\Delta_{\rm fit}\mL\|_{\op}
 +N^{-1/2}(\|\Delta_{\rm fit}\mE\|_{\op}+\|\Delta_{\rm fit}{\bb_{\rm H}}\|)&=O_{\mathrm P}(u_N),\\
 \|\Delta_{\rm fit}(\mS^{-1})\|_{\op}+\|\Delta_{\rm fit}\mP\|_{\op}&=O_{\mathrm P}(u_N).
\end{align*}
Use $\mP=\mE\mS^{-1}\mE^\top/N$ and the inverse difference identity in the last bound. Evaluate $T_b$ by the quadratic form in the proof of Theorem~\ref{th:raw}, using $d_i/\bar d$ in \eqref{eq:cs} and the residual projectors in \eqref{eq:rest}.

The first two group moments of $d_i$ change by $O_{\mathrm P}(u_N)$ and $\|{\bb_{\rm H}}+\sqrt m\,\bm d_b\|=O_{\mathrm P}(\sqrt{N(1+\lambda_b)})$. Hence
\[
 \frac{|\Delta_{\rm fit}T_b|}{N(1+\lambda_b)}
 +\frac{|\Delta_{\rm fit}\hh M_b|}{N}
 +\frac{|\Delta_{\rm fit}\hh S_b|}{\sqrt N}
 +\|\Delta_{\rm fit}\hh{\RR}\|_{\op}=O_{\mathrm P}(u_N).
\]
For iterates passing both checks with probability tending to one, we obtain
\[
 \Delta_{\rm fit}Z_b=O_{\mathrm P}(\sqrt N(1+\lambda_b)u_N)
 =o_{\mathrm P}(1)\quad\text{if }u_N=o(N^{-1/2})\text{ and }h_b=O_{\mathrm P}(1).
\]

The simulations use a tolerance of $10^{-8}$ and a cap of 400 iterations. Reaching this cap leaves root existence undecided. The exponential update in Lemma~\ref{lem:fit} converges on its contraction event.

For the comparison in Section~\ref{sec:power}, consider normal sampling. Rotate the rows within each group so that the first row is the scaled group mean. The independent Gaussian rows that remain give the pooled residual cross-product. Thus the projected Hotelling statistic has law
\[
 n\bm x^\top(\mZ^\top\mZ)^{-1}\bm x\ \stackrel d=\ nU/V,\qquad
 U\sim\chi^2_k(m\Delta_b^2),\quad V\sim\chi^2_{n-k+1},\quad U\perp\!\!\!\perp V ,
\]
where $\bm x\sim N_k(\sqrt m\,\bm d_b,\I_k)$ is independent of the $n\times k$ standard Gaussian matrix $\mZ$. Given $\bm x$, rotate the first coordinate axis onto $\bm x$. Its squared length gives $U=\|\bm x\|^2$ and the Schur complement as in Lemma~\ref{lem:signal} gives $V$.

When $m\Delta_b^2=O(\sqrt k)$, $U-k=O_{\mathrm P}(\sqrt N)$ and $V-Nq=O_{\mathrm P}(\sqrt N)$. Expanding $1/V$ about $1/(Nq)$ with remainder $O_{\mathrm P}(N^{-2})$ and using $n=N-2$ yields
\[\begin{aligned}
 \frac{nU/V-k/q}{\sqrt{2k/q^3}}
 &=\sqrt q\,\frac{U-k-m\Delta_b^2}{\sqrt{2k}}
 -\sqrt c\,\frac{V-(n-k+1)}{\sqrt{2(n-k+1)}}\\
 &\quad +\frac{m\Delta_b^2\sqrt q}{\sqrt{2k}}+O_{\mathrm P}(N^{-1/2}).
\end{aligned}\]
The noncentral cross term divided by $\sqrt{k}$ has variance $4m\Delta_b^2/k=o(1)$. The two centered ratios converge to independent standard normals. For standardized $t_{\nu_0}$, $s=\sqrt p\,\chi_{\nu_0}/(\sqrt{\nu_0-2}\chi_p)$ with independent chi variables. Hence
\[\begin{gathered}
 \E\chi_{\nu_0}=\sqrt2\,\Gamma((\nu_0+1)/2)/\Gamma(\nu_0/2),\\
 \sqrt p\,\E\chi_p^{-1}=1+O(p^{-1}),\qquad
 p\,\E\chi_p^{-2}=p/(p-2)
\end{gathered}\]
by gamma integration and Stirling's formula. For normal errors $s=\sqrt p/\chi_p$ and, for $1\le j\le4$,
\[
 \E s^j=(p/2)^{j/2}\Gamma((p-j)/2)/\Gamma(p/2)=1+O(p^{-1}).
\]
Hence $\Var(s)+\Var(s^2)=O(p^{-1})$ and $\sum_g\tau_g\E\xi_g(s)^2=O(p^{-1})$. For constant radius $s=1$ this sum is zero. In either case \eqref{eq:radial} gives $\hh M_b-NM_0=O_{\mathrm P}(1)$ since $N/p\le1/c$.

\section{Calibration and strong factors}\label{sec:calibration}
\begin{proposition}\label{prop:table}
Under Assumptions~\ref{a:model} and~\ref{a:dim}, let all $L(n_1+n_2)$ reference observations in \eqref{eq:ref} be i.i.d.\ $N_k(\bm0,\I_k)$ and independent of the data and projections. As $L\to\infty$, $\max_b|\widetilde p_b-p_b|\tp0$ for arbitrary shifts. If $\max_b h_b=O_{\mathrm P}(1)$, the statistic computed from \eqref{eq:ref} differs from $C$ by $o_{\mathrm P}(1)$. The rejection conclusions of Theorems~\ref{th:size} and~\ref{th:power} extend to the table rule under their respective conditions.
\end{proposition}
\begin{proof}[Proof of Proposition~\ref{prop:table}]
Let $F_N$ be the cdf of a single Gaussian reference score, with zero assigned on failure. Apply Theorem~\ref{th:null} with $p=k$, $B=1$, $\Sig=\I_k$ and a square Gaussian projection. Affine invariance and the chi moments in Appendix~\ref{sec:altapp} give
\[
 \epsilon_{N,\mathrm{ref}}=\sup_x|F_N(x)-\Phi(x)|\to0,\qquad
 \sup_x|1-F_N(x-)-\Fbar(x)|\le\epsilon_{N,\mathrm{ref}} .
\]
On successful fits, conditional on the data and projections, the $L$ independent indicators for $b$ sum to a $\mathrm{Bin}(L,1-F_N(Z_b-))$ variable. The midpoint adjustment changes the empirical fraction by at most $1/\{2(L+1)\}$. On failure both margins equal $1/2$. Thus for $u>0$,
\[
 \Pr\!\left\{\max_b|\widetilde p_b-p_b|>\epsilon_{N,\mathrm{ref}}+u+\frac1{2(L+1)}\,\middle|\,\PP\right\}
 \le\frac{B}{4Lu^2}.
\]
For $H_*=\max_b h_b=O_{\mathrm P}(1)$, this bound and continuity of the normal cdf extend the marginal power formula in Theorem~\ref{th:power} to the shared table. By \eqref{eq:powerexp}, $\max_b|Z_b|=O_{\mathrm P}(1)$. For any $\epsilon>0$, all margins lie in $[e,1-e]$ with probability at least $1-\epsilon$ for small $e>0$ and large $N,L$. On this event,
\[
 |\widetilde C-C|\le \pi\max_b|\widetilde p_b-p_b|/\sin^2(\pi e)=o_{\mathrm P}(1).
\]
Letting $\epsilon\downarrow0$ gives $\widetilde C-C\tp0$. For either cutoff $\hh a$ in Theorem~\ref{th:power}, the conditional rejection probabilities differ by at most
\[
 \Pr(|\widetilde C-C|>u\mid\PP)+\Pr(|C-\hh a|\le u\mid\PP),\qquad u>0 .
\]
The first term vanishes in probability by Markov's inequality. For $H_*\le K$, each converging subsequence of $(\RR,\bm h)$ gives an atomless limit for $C-\hh a$ by Theorem~\ref{th:power} and Lemma~\ref{lem:cont}. By compactness,
\[
 \lim_{u\downarrow0}\limsup_N\sup_{\PP:\, H_*\le K}\Pr(|C-\hh a|\le u\mid\PP)=0.
\]
Use tightness to let $K\to\infty$, then take $\alpha\downarrow0$ for the tail result. If $H_*\tp\infty$, the margin bound and \eqref{eq:powerexp} give $\min_b\widetilde p_b\tp0$. For every shift $\min_b Z_b$ is bounded below in probability, so
\[
 \lim_{e\downarrow0}\limsup_{N,L\to\infty}\Pr(\max_b\widetilde p_b>1-e)=0 .
\]
The negative terms are tight, proving consistency.
\end{proof}

\begin{proof}[Proof of Corollary~\ref{co:spike}]
Let $\mP_b^\circ$ project onto the row space of $\mA_b$. On the intersection of this space with $\vv^\perp$, of dimension at least $k-1$, $\Sig^{1/2}$ acts as a scalar. The difference of the corresponding projectors has operator norm at most one. Consequently
\[
 {\rm rank}(\mQ_b^{\top}\mQ_b-\mP_b^\circ)\le2,\qquad
 \left|\omega_{bh}-k^{-1}\tr(\mP_b^\circ\mP_h^\circ)\right|\le4/k .
\]
For $b\ne h$, condition on $\mP_b^\circ$ and rotate it onto the first $k$ axes. Each diagonal entry of $\mP_h^\circ$ has mean $k/p$ and variance $2k(p-k)/\{p^2(p+2)\}$ by the beta representation, with degeneracy at $k=p$. Cauchy--Schwarz gives
\[
 \E\{k^{-1}\tr(\mP_b^\circ\mP_h^\circ)-k/p\}^2\le 2k(p-k)/\{p^2(p+2)\}.
\]
Write $\uu=\D/\|\D\|$ and $w=\vv^{\top}\mP_b^\circ\vv$. The rank-one inverse identity and $\Var(w)/\lambda_*^2=2(p-k)/\{k(p+2)\}\le2/k$ give
\[
 \frac{\sigma^2\Delta_b^2}{\|\D\|^2}=\uu^{\top}\mP_b^\circ\uu-
 \frac{\theta(\uu^{\top}\mP_b^\circ\vv)^2}{1+\theta w},\qquad
 w=\lambda_*\{1+O_{\mathrm P}(k^{-1/2})\}.
\]
For $\uu=\pm\vv$, the relative error is bounded uniformly since
\[
 \left|\frac{w/(1+\theta w)}{\lambda_* /(1+\theta\lambda_*)}-1\right|
 =\frac{|w/\lambda_*-1|}{1+\theta w}\le |w/\lambda_*-1|.
\]
For $\uu\perp\vv$, the component $\mP_b^\circ\vv-w\vv$ has squared length $w(1-w)$. By invariance under rotations fixing $\vv$,
\[
 \E\left\{\frac{(\uu^{\top}\mP_b^\circ\vv)^2}{w}\,\middle|\,w\right\}
 =\frac{1-w}{p-1}.
\]
The subtracted term is at most $(\uu^\top\mP_b^\circ\vv)^2/w$ for every $\theta\ge0$. Its order is $O_{\mathrm P}(1/p)=\lambda_*O_{\mathrm P}(1/k)$ by Markov's inequality, while $\uu^{\top}\mP_b^\circ\uu$ has the same law as $w$.
\end{proof}

\begin{proof}[Proof of Corollary~\ref{co:oracle}]
By Corollary~\ref{co:spike}, $\min_b h_b\tp\infty$ since $\kappa$ is bounded away from zero. Apply Theorem~\ref{th:power}. For Gaussian errors set $u=m\|\D\|^2/\sigma^2$ and $Y=m\|\bar{\bm X}_1-\bar{\bm X}_2\|^2$. Since $\vv^\top\D=0$, projection onto $\vv$ and its orthogonal complement gives independent Gaussian vectors. Therefore
\[
 \frac{Y/\sigma^2-(p-1)}{1+\theta}
 \ \stackrel d=\ \chi_1^2+
 \frac{\chi^2_{p-1}(u)-(p-1)}{1+\theta}.
\]
The second term has mean $u/(1+\theta)$ and variance $2(p-1+2u)/(1+\theta)^2$, both tending to zero for the null and the stated alternative. If $y_\alpha$ denotes the exact upper $\alpha$-quantile of $Y$ under $H_0$, continuity and strict increase of the $\chi_1^2$ cdf on $(0,\infty)$ imply
\[
 \frac{y_\alpha/\sigma^2-(p-1)}{1+\theta}\to\chi^2_{1,1-\alpha},
 \qquad \Pr_{\D}(Y>y_\alpha)\to\Pr(\chi^2_1>\chi^2_{1,1-\alpha})=\alpha .
\]
Here $\chi^2_{1,1-\alpha}$ is the $(1-\alpha)$-quantile of $\chi_1^2$.
\end{proof}

\section{Gaussian approximation for the spatial medians}\label{sec:smapp}
Let $l_0=\sqrt{\tr\Sig}$, $a_j=\sqrt{\sigma_{jj}}/l_0$ and $|\xx|_a=\max_j|x_j|/a_j$. We use $\|\xx\|\le|\xx|_a$ since $\sum_j a_j^2=1$. Take a common $\eta>0$ for Assumptions~\ref{a:model} and~\ref{a:sm}, reducing it if necessary. Define
\[
 \ww=\sqrt p\,\Sig^{1/2}\bm V/l_0,\quad
 D_s=\|\ww\|,\quad \bm u_s=\ww/D_s,\quad
 z=s/D_s,\quad \bm e/l_0=\bm u_s/z .
\]
Put $a=\E z$, $\mH_s=\E(z\bm u_s\bm u_s^{\top})$, $\mJ=a\I_p-\mH_s=l_0\mA_s$,
$\bm\psi=\mJ^{-1}\bm u_s$ and $\mV_s=\E\bm\psi\bm\psi^{\top}=\Om/l_0^2$. Write $|\mB|_{a,2}=\max_j\|\mB_{j\cdot}\|/a_j$. In the proofs, extend auxiliary fitted quantities by zero whenever a required inverse or ratio is undefined. The bounds below imply regularity with probability tending to one.

\begin{lemma}\label{lem:smbounds}
Under Assumptions~\ref{a:model} and~\ref{a:sm}, $\|\mJ^{-1}\|_{\op}=O(1)$, $|\mH_s|_{a,2}=O(1)$, and uniformly in $j$,
\[
 (\mV_s)_{jj}\asymp a_j^2,\quad
 \E|\psi_j/a_j|^4\le C,\quad
 \E(|\bm u_s|_a^4+|\bm\psi|_a^4)\le C\ell^2,\qquad
 \E z^2|\bm u_s|_a^2\le C\ell .
\]
\end{lemma}
\begin{proof}[Proof of Lemma~\ref{lem:smbounds}]
For any unit $\xx$, $\xx^{\top}\ww$ has the law of $(\xx^{\top}\Sig\xx)^{1/2}\sqrt p\,V_1/l_0$. The beta moments and the eigenbasis expansion of $D_s^2$ give
\[\begin{gathered}
 \E(\sqrt p V_1)^{2h}=\prod_{l=0}^{h-1}\frac{p(2l+1)}{p+2l}\le(2h-1)!!,\\
 \E D_s^2=1,\quad \E D_s^4\le3,\quad
 \E|\ww|_a^v\le C_v\ell^{v/2}\quad(v>0).
\end{gathered}\]
Indeed, $D_s^2$ is a convex combination of variables with the law of $pV_1^2$, so Jensen's inequality gives the fourth moment bound. By symmetry and the even moment bound,
\[
 \E\exp(tw_j/a_j)\le\sum_{h\ge0}\frac{(t^2/2)^h}{h!}=e^{t^2/2},
 \qquad \Pr(|\ww|_a>x)\le 2p e^{-x^2/2}.
\]
Integration above $\sqrt{2\ln(2p)}$ gives the stated maximum moment. Independence and H\"older's inequality give, for $d=0,2$,
\[
 \E z^d|\bm u_s|_a^{4-d}
 =\E s^d\,\E(D_s^{-4}|\ww|_a^{4-d})
 \le C\{\E|\ww|_a^{(4-d)(4+\eta)/\eta}\}^{\eta/(4+\eta)}
 \le C\ell^{(4-d)/2}.
\]
The same bound for a single coordinate has a constant right side. Also
\[
 \E z^{4+\eta}=\E s^{4+\eta}\,\E D_s^{-4-\eta}\le C,\qquad
 a=\E s\,\E D_s^{-1}\ge1
\]
by Jensen's inequality and $\E s^{-2}=\E D_s^2=1$.
If the trace share of the largest eigenvalue tends to one along a subsequence, then in the eigenbasis
\[
 D_s^2=\frac{\lambda_{\max}(\Sig)}{\tr\Sig}\,pV_1^2+o_{\mathrm P}(1)\td\chi_1^2 .
\]
The remaining nonnegative sum tends to zero in mean. For any fixed $H>0$,
\[
 \sup_p\E D_s^{-2}
 \ \ge\ \lim_{p\to\infty}\E\min(D_s^{-2},H)
 =\E\min(1/\chi_1^2,H)
\]
along this subsequence. The right side diverges as $H\to\infty$, a contradiction. Thus $\lambda_{\max}(\Sig)/\tr\Sig\le1-\epsilon$ eventually for some fixed $\epsilon>0$.
With $Q_{\xx}=D_s^2-(\xx^\top\ww)^2\ge0$, every unit $\xx$ satisfies
\[
 \E Q_{\xx}=1-\xx^\top\Sig\xx/\tr\Sig\ge\epsilon,\qquad
 \E[Q_{\xx}\ind\{D_s>K\}]\le\frac{\E D_s^4}{K^2}.
\]
Choose $K^2\ge6/\epsilon$. Restricting the expectation to $D_s\le K$ gives
\[
 \xx^\top\mJ\xx=\E s\,\E(Q_{\xx}/D_s^3)\ge \epsilon/(2K^3).
\]
Cauchy--Schwarz gives $\|(\mH_s)_{j\cdot}\|\le\E z|u_{sj}|\le C a_j$. Thus
\[
 \mJ^{-1}=a^{-1}(\I_p+\mH_s\mJ^{-1}),\qquad
 |\mJ^{-1}\xx|_a\le C(|\xx|_a+\|\xx\|)\le 2C|\xx|_a .
\]
The same identity gives $|\psi_j|\le C(|u_{sj}|+a_j)$. By coordinate reflections in the eigenbasis, $\mJ$ and $\E\bm u_s\bm u_s^{\top}$ are simultaneously diagonal. Consequently
\[
 (\mV_s)_{jj}\ge a^{-2}\E u_{sj}^2\ge a^{-2}(\E|w_j|)^2\ge C^{-1}a_j^2 .
\]
The second inequality uses $\E|w_j|=\E(D_s|u_{sj}|)\le(\E u_{sj}^2)^{1/2}$. The last uses $\E|w_j|\ge(\E w_j^2)^{3/2}/(\E w_j^4)^{1/2}$, by H\"older's inequality.
\end{proof}

\begin{lemma}\label{lem:smfit}
Under Assumptions~\ref{a:model} and~\ref{a:sm} with $\tau_1\to\tau\in(0,1)$, the regular fits in \eqref{eq:smcov} exist with probability tending to one and
\begin{align*}
 \max_g\left|\frac{\hh{\bm\eta}_g-\bm\mu_g}{l_0}-n_g^{-1}\sum_i\bm\psi_{gi}\right|_a
 &=O_{\mathrm P}(\ell/N),\\
 \max_{j,h}\frac{|\hh\Omega_{jh}-\Omega_{jh}|}{l_0^2 a_j a_h}
 &=O_{\mathrm P}(\ell^{3/2}/\sqrt N).
\end{align*}
\end{lemma}
\begin{proof}[Proof of Lemma~\ref{lem:smfit}]
We give the perturbation bounds for both the observed and the signed samples. Denote group and pooled averages by $\overline{\cdot}_g$ and $\langle\cdot\rangle$. For normalized observations $\vv/z_0$ with $\|\vv\|=1$ and $z_0>0$, write
\[
 \mH_g=\overline{z_0\vv\vv^\top}_g,\qquad
 \mJ_g=\overline{z_0}_g\I_p-\mH_g,\qquad
 \mJ_0=a_0\I_p-\mH_0,\qquad \bm\xi=\mJ_0^{-1}\vv.
\]
The common reference $\mJ_0$ is $\mJ$ for the data and $l_0\hh{\mA}_s$ for the bootstrap. We will verify in each case that $\mH_0\succeq0$, $|\mH_0|_{a,2}=O_{\mathrm P}(1)$ and $\Pr\{\lambda_{\min}(\mJ_0)\ge c_0\}\to1$ for some $c_0>0$.

Let $w_N=\ell/\sqrt N$ and $N^{-1/2}\le r_N\le\sqrt{\ell/N}$. We first work under the following bounds, uniformly in $g$.
\begin{equation}\label{eq:smfitinput}
\begin{aligned}
 \|\bar{\vv}_g\|+|\overline{z_0}_g-a_0|+\|\mH_g-\mH_0\|_{\op}
   &=O_{\mathrm P}(r_N),\\
 |\bar{\vv}_g|_a+|\mH_g-\mH_0|_{a,2}&=O_{\mathrm P}(w_N),\\
 \overline{z_0^4}_g+\ell^{-2}\overline{|\vv|_a^4}_g&=O_{\mathrm P}(1),\qquad
 r_N\max_{g,i}z_{0,gi}=o_{\mathrm P}(1).
\end{aligned}
\end{equation}
All arguments below are deterministic on the events where the bounds hold. They apply uniformly to a family of sign vectors whenever the input bounds do.

For $\max_i z_{0,gi}\|\bm t\|\le1/2$, put $\vv_{\bm t}=\U(\vv-z_0\bm t)$ and $z_{\bm t}=z_0/\|\vv-z_0\bm t\|$. Taylor's formula gives $|\|\vv-z_0\bm t\|^{-1}-1-z_0\vv^\top\bm t|\le Cz_0^2\|\bm t\|^2$. Thus
\begin{align*}
 |z_{\bm t}-z_0|&\le2z_0^2\|\bm t\|,\qquad \|\vv_{\bm t}-\vv\|\le4z_0\|\bm t\|,\\
 |\vv_{\bm t}-\vv|_a&\le2z_0(|\bm t|_a+\|\bm t\|\,|\vv|_a),\\
 \overline{\vv_{\bm t}}_g&=\bar{\vv}_g-\mJ_g\bm t+\bm R_g(\bm t),\\
 \|\bm R_g(\bm t)\|&\le C\overline{z_0^2}_g\|\bm t\|^2,\\
 |\bm R_g(\bm t)|_a&\le C\{\overline{z_0^2|\vv|_a}_g\|\bm t\|^2+
 \overline{z_0^2}_g|\bm t|_a\|\bm t\|\}.
\end{align*}
Here $\overline{z_0^2|\vv|_a}_g=O_{\mathrm P}(\sqrt\ell)$ by Cauchy--Schwarz. The Hessian of the average distance is
\[
 \mJ_g(\bm t)=\overline{z_{\bm t}(\I_p-\vv_{\bm t}\vv_{\bm t}^\top)}_g,\qquad
 \|\mJ_g(\bm t)-\mJ_g\|_{\op}\le C\overline{z_0^2}_g\|\bm t\|.
\]
Take $R_N=r_N+4\max_g\|\bar{\vv}_g\|/c_0=O_{\mathrm P}(r_N)$. With probability tending to one, $R_N\max_{g,i}z_{0,gi}<1/2$ and the Hessians have minimum eigenvalue at least $c_0/2$ throughout this ball. On its boundary the outward derivative is at least
\[
 -\|\bar{\vv}_g\|+(c_0/2)R_N>0 .
\]
Strict convexity on the ball and global convexity give unique interior medians $\bm t_g$, with no zero residuals. At the roots, $\overline{\vv_{\bm t_g}}_g=\bm0$ and $\|\bm t_g\|=O_{\mathrm P}(r_N)$. Since $\sqrt\ell\,r_N\le w_N$,
\begin{align*}
 |\bm R_g(\bm t_g)|_a
 &\le O_{\mathrm P}(r_Nw_N)+O_{\mathrm P}(r_N)|\bm t_g|_a,\\
 \overline{z_0}_g|\bm t_g|_a
 &\le|\bar{\vv}_g|_a+|\mH_g|_{a,2}\|\bm t_g\|+|\bm R_g(\bm t_g)|_a .
\end{align*}
As $\overline{z_0}_g\ge c_0/2$ with probability tending to one, absorption gives $|\bm t_g|_a=O_{\mathrm P}(w_N)$. The inverse identity in Lemma~\ref{lem:smbounds} gives $|\mJ_0^{-1}\xx|_a\le O_{\mathrm P}(1)|\xx|_a$ uniformly in $\xx$. Therefore
\begin{equation}\label{eq:smfitlinear}
\begin{aligned}
 |\bm t_g-\bar{\bm\xi}_g|_a
 &\le O_{\mathrm P}(1)\{|\bm R_g(\bm t_g)|_a+|\overline{z_0}_g-a_0|\,|\bm t_g|_a
 +|\mH_g-\mH_0|_{a,2}\|\bm t_g\|\}\\
 &=O_{\mathrm P}(r_Nw_N).
\end{aligned}
\end{equation}

Write $\vv'=\vv_{\bm t_g}$, $z'_0=z_{\bm t_g}$,
$\mH'_g=\overline{z'_0\vv'(\vv')^\top}_g$ and $\mJ'=\sum_g\tau_g\mJ_g(\bm t_g)$. The bounds on directions and lengths, with $z'_0\le2z_0$, give
\begin{align*}
 |\overline{z'_0}_g-a_0|+\|\mH'_g-\mH_0\|_{\op}
 &\le O_{\mathrm P}(r_N)+C\overline{z_0^2}_g\|\bm t_g\|=O_{\mathrm P}(r_N),\\
 |\mH'_g-\mH_0|_{a,2}
 &\le O_{\mathrm P}(w_N)+C\{\overline{z_0^2}_g|\bm t_g|_a+
  \overline{z_0^2|\vv|_a}_g\|\bm t_g\|\}=O_{\mathrm P}(w_N).
\end{align*}
For the row bound expand $\vv'(\vv')^\top-\vv\vv^\top=(\vv'-\vv)(\vv')^\top+\vv(\vv'-\vv)^\top$. Thus $\mJ'$ has the same uniform inverse bounds as $\mJ_0$. For $\bm\xi'=(\mJ')^{-1}\vv'$, use $\|\bm\xi\|\le O_{\mathrm P}(1)$ uniformly and $\overline{|\bm\xi|_a^2}_g+\overline{z_0^2|\vv|_a^2}_g=O_{\mathrm P}(\ell)$ to get
\begin{align*}
 R_{\xi,g}^2=\overline{|\bm\xi'-\bm\xi|_a^2}_g
 &\le O_{\mathrm P}(1)\,\overline{|\vv'-\vv|_a^2+|(\mJ'-\mJ_0)\bm\xi|_a^2}_g\\
 &\le O_{\mathrm P}(1)(w_N^2+\ell r_N^2)=O_{\mathrm P}(w_N^2).
\end{align*}
By Cauchy--Schwarz,
\begin{equation}\label{eq:smfitcov}
 \max_{j,h}\frac{|\overline{\xi'_j\xi'_h-\xi_j\xi_h}_g|}{a_ja_h}
 \le 2R_{\xi,g}\{\overline{|\bm\xi|_a^2}_g\}^{1/2}+R_{\xi,g}^2
 =O_{\mathrm P}(\ell^{3/2}/\sqrt N).
\end{equation}

For the data use $\vv=\bm u_s$, $z_0=z$, $a_0=a$, $\mH_0=\mH_s$ and $r_N=N^{-1/2}$. Lemma~\ref{lem:smbounds} gives the reference and fourth moment bounds. Since $\E z^{4+\eta}\le C$ and $\|z\bm u_s\bm u_s^\top\|_{\rm F}=z$, the union bound and second moments give
\[
 \max_{g,i}z_{gi}=O_{\mathrm P}(N^{1/(4+\eta)}),\qquad
 \|\bar{\bm u}_{s,g}\|+|\bar z_g-a|+\|\mH_g-\mH_s\|_{\rm F}
 =O_{\mathrm P}(N^{-1/2}).
\]
For independent rows of square-integrable vectors $(\bm y_{ij})_{j\le p^2}$, symmetrization with independent copies and fair signs $\varepsilon_i$ gives
\[\begin{aligned}
 \E\max_j\Big\|\sum_i(\bm y_{ij}-\E\bm y_{ij})\Big\|
 &\le2\E\max_j\Big\|\sum_i\varepsilon_i\bm y_{ij}\Big\|\\
 &\le C\sqrt\ell\,\Big(\sum_i\E\max_j\|\bm y_{ij}\|^2\Big)^{1/2}.
\end{aligned}\]
Condition on the rows and put $V^2=\sum_i\max_j\|\bm y_{ij}\|^2$. Each signed norm has mean at most $V$. Revealing sign $i$ gives a centered martingale increment with opposite values of magnitude at most $\|\bm y_{ij}\|$. Since $\cosh(x)\le e^{x^2/2}$, for $t>0$,
\[
 \E_\varepsilon\max_j\Big\|\sum_i\varepsilon_i\bm y_{ij}\Big\|
 \le V+2t^{-1}\ln p+tV^2/2 .
\]
Optimizing in $t$ and taking expectations gives the bound.

Apply this inequality to $u_{sj}/a_j$, $zu_{sj}\bm u_s/a_j$ and $\psi_j\psi_h/(a_ja_h)$. Lemma~\ref{lem:smbounds} yields
\begin{align*}
 |\bar{\bm u}_{s,g}|_a+|\mH_g-\mH_s|_{a,2}&=O_{\mathrm P}(\ell/\sqrt N),\\
 \max_{j,h}\frac{|\overline{\psi_j\psi_h}_g-(\mV_s)_{jh}|}{a_j a_h}
 &=O_{\mathrm P}(\ell^{3/2}/\sqrt N).
\end{align*}
Now \eqref{eq:smfitinput} holds with $\bm\xi=\bm\psi$, $\bm\xi'=\hh{\bm\psi}/l_0$ and $\bm t_g=(\hh{\bm\eta}_g-\bm\mu_g)/l_0$. Equations~\eqref{eq:smfitlinear} and~\eqref{eq:smfitcov} give the expansion and the groupwise covariance bounds. Positivity follows from $(\mV_s)_{jj}\asymp a_j^2$.
\end{proof}

\begin{proof}[Proof of Theorem~\ref{th:sm}]
Set $d_j^2=(\mV_s)_{jj}$, $\mD_s=\diag(d_j)$ and
\[
 \bm Y_{gi}=(-1)^{g+1}\sqrt{Nm}\,\mD_s^{-1}\bm\psi_{gi}/n_g.
\] These independent centered vectors satisfy, by Lemma~\ref{lem:smbounds},
\[
\begin{gathered}
 N^{-1}\sum_{g,i}\E\bm Y_{gi}\bm Y_{gi}^{\top}=\boldsymbol{\Gamma},\\
 \max_{g,i,j}\E|Y_{gij}|^4\le C,\qquad \max_{g,i}\E\|\bm Y_{gi}\|_\infty^4\le C\ell^2 .
\end{gathered}
\]
Indeed $m(1/n_1+1/n_2)=1$ and $\sqrt{Nm}/n_g=O(1)$. Take $B_N=C\sqrt\ell$ for sufficiently large $C$. For $k'=1,2$,
\[
 \max_j N^{-1}\sum_{g,i}\E|Y_{gij}|^{2+k'}\le B_N^{k'},\qquad
 \max_{g,i}\E(\|\bm Y_{gi}\|_\infty/B_N)^4\le2.
\]
Thus (M.1), (M.2) and (E.2) in \citet[Proposition~2.1]{cck} hold with unit average marginal variances and exponent four. For $\bm Y=N^{-1/2}\sum_{g,i}\bm Y_{gi}$ and coordinate rectangles $A$, the proposition gives
\[
 \sup_A|\Pr(\bm Y\in A)-\Pr(\Ga_s\in A)|
 \le C\{(\ell^8/N)^{1/6}+(\ell^4/\sqrt N)^{1/3}\}.
\]
Thus $\|\bm Y\|_\infty=O_{\mathrm P}(\sqrt\ell)$ by a Gaussian union bound. For $\|\bb\|_\infty=O(\sqrt\ell)$, Lemma~\ref{lem:smfit} and $d_j\asymp a_j$ give
\begin{align*}
 \max_j|\hh\Omega_{jj}/\Omega_{jj}-1|&=O_{\mathrm P}(\ell^{3/2}/\sqrt N),\\
 |M-\|\bm Y+\bb\|_\infty|&\le O_{\mathrm P}(\ell/\sqrt N)+
 O_{\mathrm P}(\ell^{3/2}/\sqrt N)\|\bm Y+\bb\|_\infty=O_{\mathrm P}(\ell^2/\sqrt N).
\end{align*}
Let $\bm G_\pm=(\Ga_s^\top,-\Ga_s^\top)^\top$. All marginal variances equal one. For $v>0$, Nazarov's inequality \citep[Lemma~A.1]{cck} gives
\begin{equation}\label{eq:ssanti}
 \sup_{\bm t\in\R^{2p}}\{\Pr(\bm G_\pm\le\bm t+v\bm1_{2p})-\Pr(\bm G_\pm\le\bm t)\}
 \le Cv\sqrt{L_p}.
\end{equation}
Taking thresholds $x-b_j$ and $x+b_j$ gives the same bound for $F_{\bb}(x+v)-F_{\bb}(x)$ uniformly in $x,\bb$. The event $\{\|\bm Y+\bb\|_\infty\le x\}$ is a rectangle for $x\ge0$ and is empty otherwise. Hence, with $v=K\ell^2/\sqrt N$,
\begin{align*}
 \sup_x|\Pr(M\le x)-F_{\bb}(x)|
 &\le \Pr\big(\big|M-\|\bm Y+\bb\|_\infty\big|>v\big)\\
 &\quad+C\{(\ell^8/N)^{1/6}+(\ell^4/\sqrt N)^{1/3}+v\sqrt{L_p}\}.
\end{align*}
Let $N\to\infty$ and then $K\to\infty$. The right side vanishes since $\ell^9=o(N)$.

For unrestricted shifts put $t_p=\sqrt{2\ln(2p)}$ and take $j$ attaining $\|\bb\|_\infty$. Since $\Var(Y_j)=1$, Lemma~\ref{lem:smfit} gives
\[
 M-t_p\ge
 \frac{\|\bb\|_\infty-t_p-O_{\mathrm P}(1)-O_{\mathrm P}(t_p\ell^{3/2}/\sqrt N)}
      {1+O_{\mathrm P}(\ell^{3/2}/\sqrt N)} .
\]
The last term in the numerator is $o_{\mathrm P}(1)$ since $t_p\ell^{3/2}/\sqrt N=O(\ell^2/\sqrt N)$. This proves the divergence under the stated separation.
\end{proof}

For the null quantiles let $F=F_{\bm0}$. Each marginal is continuous and each open annulus in the maximum norm has positive Gaussian probability. Thus $F$ is continuous and strictly increasing on $[0,\infty)$. For $v>0$, define
\[\begin{gathered}
 f(\bm y)=\|\boldsymbol{\Gamma}^{1/2}\bm y\|_\infty,\qquad
 g(\bm y)=\min\{1,(f(\bm y)-x)_+/v\},\\
 \bm y_t=\cos(t)\bm y+\sin(t)\bm y',
\end{gathered}\]
where $\bm y,\bm y'$ are independent standard Gaussian vectors. The rows of $\boldsymbol{\Gamma}^{1/2}$ have norm one, so $f$ is one-Lipschitz. Since $\dot{\bm y}_t$ is standard Gaussian independent of $\bm y_t$, integrating along the path yields
\begin{align*}
 2F(x)\{1-F(x+v)\}
 &\le \E|g(\bm y)-g(\bm y')|
 \le\int_0^{\pi/2}\E|\nabla g(\bm y_t)^{\top}\dot{\bm y}_t|\,dt\\
 &=\sqrt{\pi/2}\,\E\|\nabla g(\bm y)\|
 \le\sqrt{\pi/2}\{F(x+v)-F(x)\}/v .
\end{align*}
The lower bound counts both orders of $f(\bm y)\le x$ and $f(\bm y')>x+v$. Gradients exist almost everywhere by Lipschitz continuity, so Fubini's theorem justifies the path calculation. Setting $x=F^{-1}(a)$ and $x+v=F^{-1}(b)$ gives
\begin{equation}\label{eq:medquant}
 0\le F^{-1}(b)-F^{-1}(a)\le\frac{\sqrt{\pi/2}}{2\epsilon^2}(b-a),
 \qquad \epsilon\le a<b\le1-\epsilon,\quad 0<\epsilon<1/2 .
\end{equation}

\subsection{Two standardizations under a common factor}\label{app:scalar}
Return to the original scale of the errors. We compare the population scales in \eqref{eq:smcov} and the standardized two-sample maximum of \citet{clp}. Suppose $\Sig=\Sig_\rho$ as in Section~\ref{sec:mc} and $0\le\rho<1$ is fixed. Put $\bm u=\bm1_p/\sqrt p$, $c_\circ=\E\|\bm e\|^{-1}$ and
\[
 H_p=(\bm u^\top\bm v_s)^2,\qquad \beta_p=\E H_p,\qquad
 \kappa_p=\frac{\E(H_p/\|\bm e\|)}{c_\circ},\qquad
 w_\circ=\frac{\E v_{sj}^2}{c_\circ^2}=\frac1{pc_\circ^2}.
\]
By rotational invariance about $\bm u$, the sign covariance and the scaled derivative are scalar on $\bm u^\perp$. Their traces are $1$ and $p-1$. Writing $\mP=\bm u\bm u^\top$ gives
\begin{align*}
 \E(\bm v_s\bm v_s^\top)&=\beta_p\mP+\frac{1-\beta_p}{p-1}(\I_p-\mP),\\
 \mA_s/c_\circ&=(1-\kappa_p)\mP+\left(1-\frac{1-\kappa_p}{p-1}\right)(\I_p-\mP).
\end{align*}
As $P_{jj}=1/p$, the two scale formulas give
\begin{equation}\label{eq:scaleratio}
 \frac{\Omega_{jj}}{w_\circ}
 =\frac{\beta_p}{(1-\kappa_p)^2}+
 \frac{1-\beta_p}{\{1-(1-\kappa_p)/(p-1)\}^2}.
\end{equation}

Write $Z_p=\sqrt p\,\bm u^\top\bm V$. Assumption~\ref{a:model} gives
\[
 D_s^2=1-\rho+\rho Z_p^2,\qquad
 H_p=\frac{\{\rho+(1-\rho)/p\}Z_p^2}{D_s^2},\qquad
 \kappa_p=\frac{\E(H_p/D_s)}{\E(1/D_s)} .
\]
The radius cancels in the last ratio by independence. The Gaussian representation of the uniform direction gives $Z_p\td Z\sim N(0,1)$. With $D_\rho=(1-\rho+\rho Z^2)^{1/2}$ and $H_\rho=\rho Z^2/D_\rho^2$, the bounds $0\le H_p\le1$ and $D_s\ge\sqrt{1-\rho}$ yield
\[
 \beta_p\to \beta_\rho=\E H_\rho,\qquad
 \kappa_p\to \kappa_\rho=\frac{\E(H_\rho/D_\rho)}{\E(1/D_\rho)} .
\]
At $\rho=0$, $\beta_p=\kappa_p=1/p$ and $r_j=p/(p-1)$ exactly. For $0<\rho<1$, both $\beta_\rho$ and $\kappa_\rho$ lie in $(0,1)$, hence
\[
 r_j^2\to1-\beta_\rho+\frac{\beta_\rho}{(1-\kappa_\rho)^2}>1.
\]
Setting $r_\circ^2$ equal to the common ratio in \eqref{eq:scaleratio} gives $\Delta_r=0$ in \eqref{eq:ssproportion}.

\section{Validity of the sign bootstrap}\label{app:sb}

\begin{proof}[Proof of Theorem~\ref{th:sb}]
Use the notation of Appendix~\ref{sec:smapp} and work on the regular original fit. Separate translations of the groups leave all residuals unchanged. Define
\begin{align*}
 \hh z_{gi}&=l_0/\|\hh{\bm e}_{gi}\|,&
 \hh a_g&=\overline{\hh z}_g,&
 \hh{\mH}_g&=\overline{\hh z\hh{\vv}\hh{\vv}^\top}_g,\\
 \hh a_s&=\sum_g\tau_g\hh a_g,& \hh{\mH}_s&=\sum_g\tau_g\hh{\mH}_g,&
 \hh{\mJ}&=\hh a_s\I_p-\hh{\mH}_s .
\end{align*}
The group estimates in Lemma~\ref{lem:smfit} yield
\begin{align*}
 |\hh a_g-a|+\|\hh{\mH}_g-\mH_s\|_{\op}&=O_{\mathrm P}(N^{-1/2}),&
 |\hh{\mH}_g-\mH_s|_{a,2}&=O_{\mathrm P}(\ell/\sqrt N),\\
 \max_{g,i}\hh z_{gi}&=O_{\mathrm P}(N^{1/(4+\eta)}),&
 \langle\hh z^4\rangle+\ell^{-2}\langle|\hh{\vv}|_a^4\rangle&=O_{\mathrm P}(1).
\end{align*}
For the second line use $\hh z\le2z$ and $|\hh{\vv}|_a\le2(|\bm u_s|_a+z|\bm t_g|_a)$ with probability tending to one. Thus $\hh{\mJ}=l_0\hh{\mA}_s$ satisfies the reference bounds of Lemma~\ref{lem:smfit}. For $\hh{\Om}_g=\overline{\hh{\bm\psi}\hh{\bm\psi}^{\top}}_g$ using this pooled derivative, the groupwise covariance estimate gives
\begin{equation}\label{eq:sbg}
 \max_{g,j,h}\frac{|(\hh{\Om}_g-\Om)_{jh}|}{l_0^2a_ja_h}
 =O_{\mathrm P}(\ell^{3/2}/\sqrt N).
\end{equation}
With $\hh{\mD}=\diag(\sqrt{\hh\Omega_{jj}})$, put
\[
 \ww_{gi}=(-1)^{g+1}\frac{\sqrt m}{n_g}\hh{\mD}^{-1}\hh{\bm\psi}_{gi},
 \qquad \bm S^*=\sum_{g,i}\varepsilon_{gi}\ww_{gi}.
\]
The conditional covariance is
\[
 \mV_*=\sum_{g,i}\ww_{gi}\ww_{gi}^{\top}
 =\hh{\mD}^{-1}(\tau_2\hh{\Om}_1+\tau_1\hh{\Om}_2)\hh{\mD}^{-1}.
\]
Here $m/n_1=\tau_2$ and $m/n_2=\tau_1$, so the weights are reversed relative to $\hh{\Om}$. By \eqref{eq:sbg} and $\Omega_{jj}\asymp l_0^2a_j^2$,
\begin{equation}\label{eq:sbweights}
 \max_{j,h}|(\mV_*-\boldsymbol{\Gamma})_{jh}|
 =O_{\mathrm P}(\ell^{3/2}/\sqrt N),\qquad
 \sum_{g,i}\|\ww_{gi}\|_\infty^4=O_{\mathrm P}(\ell^2/N),
\end{equation}
since $\hh{\bm\psi}/l_0=\hh{\mJ}^{-1}\hh{\vv}$ and
$\sum_{g,i}\|\ww_{gi}\|_\infty^4\le O_{\mathrm P}(N^{-2})\sum_{g,i}|\hh{\vv}_{gi}|_a^4$.

Write $\E_*$ for conditional expectation given the data and projections. On a sign event $\mathcal E$ of conditional probability at least $1-C/\ell$,
\[
 \|\overline{\varepsilon\hh{\vv}}_g\|\le\sqrt{\ell/n_g},\quad
 |\overline{\varepsilon\hh{\vv}}_g|_a\le
 C\{\ell\,\overline{|\hh{\vv}|_a^2}_g/n_g\}^{1/2},\;
 \|\bm S^*\|_\infty\le C\{\ell\max_j(\mV_*)_{jj}\}^{1/2}.
\]
In fact $\E_*\|\overline{\varepsilon\hh{\vv}}_g\|^2=1/n_g$, so the first failure probability is at most $1/\ell$. For any fixed vectors $\bm d_i$ conditional on the data, write $\sigma^2=\max_j\sum_i d_{ij}^2$. For $\sigma,x>0$,
\[
 \Pr_*\big\{\|\textstyle\sum_i\varepsilon_i\bm d_i\|_\infty>x\big\}
 \le2p\exp\{-x^2/(2\sigma^2)\}.
\]
This follows from $\cosh(t)\le e^{t^2/2}$ and the union bound. Apply it to $d_{ij}=\hh v_{gij}/(n_ga_j)$ and to the weights in $\bm S^*$. In the refit bounds below, $O_{\mathrm P}$ controls the supremum over $\mathcal E$ by a function of the data.

For the signed observations use
\[
 \vv=\varepsilon\hh{\vv},\qquad z_0=\hh z,\qquad a_0=\hh a_s,\qquad
 \mH_0=\hh{\mH}_s,\qquad r_N=\sqrt{\ell/N}.
\]
At zero the group derivatives are $\hh a_g\I_p-\hh{\mH}_g$ because $\varepsilon^2=1$. The bounds on $\hh z,\hh{\vv}$ and the definition of $\mathcal E$ imply
\[
 \max_g\|\overline{\varepsilon\hh{\vv}}_g\|=O_{\mathrm P}(r_N),\qquad
 \max_g|\overline{\varepsilon\hh{\vv}}_g|_a=O_{\mathrm P}(\ell/\sqrt N),\qquad
 r_N\max_{g,i}\hh z_{gi}=o_{\mathrm P}(1).
\]
Consequently \eqref{eq:smfitinput} holds uniformly over $\mathcal E$. The fitted quantities in that argument are now
\[
 \bm t_g^*=\hh{\bm\eta}_g^*/l_0,\qquad
 \bm\xi=\varepsilon\hh{\bm\psi}/l_0,\qquad
 \bm\xi'=\hh{\bm\psi}^*/l_0 .
\]
Equations~\eqref{eq:smfitlinear} and \eqref{eq:smfitcov}, with $\hh\Omega_{jj}\asymp l_0^2a_j^2$ uniformly with probability tending to one, give
\begin{align*}
 \|\bm t_g^*\|&=O_{\mathrm P}(\sqrt{\ell/N}),&
 |\bm t_g^*|_a&=O_{\mathrm P}(\ell/\sqrt N),\\
 |\bm t_g^*-\overline{\varepsilon\hh{\bm\psi}}_g/l_0|_a
   &=O_{\mathrm P}(\ell^{3/2}/N),&
 \max_j|\hh\Omega_{jj}^*/\hh\Omega_{jj}-1|
   &=O_{\mathrm P}(\ell^{3/2}/\sqrt N).
\end{align*}
Thus, with probability tending to one, every refit in $\mathcal E$ is regular. Uniformly on this set,
\begin{align*}
 \Big\|\sqrt m\,\hh{\mD}^{-1}(\hh{\bm\eta}_1^*-\hh{\bm\eta}_2^*)-\bm S^*\Big\|_\infty
 &=O_{\mathrm P}(\ell^{3/2}/\sqrt N),\\
 |M^*-\|\bm S^*\|_\infty|
 &\le O_{\mathrm P}(\ell^{3/2}/\sqrt N)(1+\|\bm S^*\|_\infty)
 =O_{\mathrm P}(\ell^2/\sqrt N).
\end{align*}

We keep the error in the threshold separate from the error in probability. For $\bm z\in\R^p$ put $T_{\bm z}(\xx)=\max_j(|x_j|-z_j)$ and set $v=\ell^{-3/4}$, $\beta=L_p/v$. The smooth maximum
\[
 h_{\bm z}(\xx)=\beta^{-1}\ln\sum_{j=1}^p
 \{\exp(\beta(x_j-z_j))+\exp(\beta(-x_j-z_j))\}
\]
lies between $T_{\bm z}(\xx)$ and $T_{\bm z}(\xx)+v$. Let $g$ be a smooth nonincreasing function equal to one on $(-\infty,0]$ and zero on $[1,\infty)$. For $f_{t,\bm z}(\xx)=g((h_{\bm z}(\xx)-t)/v)$,
\[
 \ind\{T_{\bm z}(\xx)\le t-v\}\le f_{t,\bm z}(\xx)\le\ind\{T_{\bm z}(\xx)\le t+v\}.
\]

Write $\|D^r f\|_1$ for the sum of the absolute entries of the $r$th derivative tensor. Let $\bm\zeta$ take values $\pm\bm e_j$ with probabilities proportional to $\exp(\beta(\pm x_j-z_j))$. Then
\[
\begin{gathered}
 h_{\bm z}(\xx+\bm d)-h_{\bm z}(\xx)
 =\beta^{-1}\ln\E\exp(\beta\bm\zeta^\top\bm d),\\
 \|\E\bm\zeta^{\otimes r}\|_1\le\E\|\bm\zeta\|_1^r=1 .
\end{gathered}
\]
Expanding $\ln(1+y)$ at $y=0$ with $y=\E\exp(\beta\bm\zeta^\top\bm d)-1$ gives $\|D^r h_{\bm z}\|_1\le C_r\beta^{r-1}$ for $1\le r\le4$. Indeed the order-$r$ coefficients are sums of products of moment tensors with total order $r$. Thus the chain rule gives
\[
 \sup_{t,\bm z,\xx}\|D^r f_{t,\bm z}(\xx)\|_1
 \le C_r\sum_{j=1}^r v^{-j}\beta^{r-j}
 \le C_r\ell^{r-1}v^{-r},\qquad r=2,4 .
\]

Let $\bm Z_*=\sum_{g,i}Z_{gi}^\circ\ww_{gi}$ where the $Z_{gi}^\circ$ are i.i.d.\ standard normals independent of the data and signs. Replace each sign in turn, conditional on the remaining summands. The scalar moments agree through order three. For $f=f_{t,\bm z}$ the fourth-order remainder gives
\[
 |\E_* f(\bm S^*)-\E_*f(\bm Z_*)|
 \le C\ell^3v^{-4}\sum_{g,i}(1+\E(Z_{gi}^\circ)^4)\|\ww_{gi}\|_\infty^4 .
\]
Take $\Ga_s$ independent of $\bm Z_*$ and the data. Gaussian integration by parts for $\bm Z(u)=\sqrt u\,\bm Z_*+\sqrt{1-u}\,\Ga_s$ yields for $0<u<1$
\[
 \frac{d}{du}\E_* f(\bm Z(u))
 =\frac12\sum_{j,h}(\mV_*-\boldsymbol{\Gamma})_{jh}
       \E_*[\partial_j\partial_h f(\bm Z(u))].
\]
One may integrate by parts directly in the underlying independent standard normal variables, allowing singular covariances. Integrating in $u$ and applying \eqref{eq:sbweights} yields
\begin{align*}
 \delta_N^*&=\sup_{t,\bm z}|\E_* f_{t,\bm z}(\bm S^*)-\E f_{t,\bm z}(\Ga_s)|\\
 &\le C\left\{\ell^3v^{-4}\sum_{g,i}\|\ww_{gi}\|_\infty^4+
 \ell v^{-2}\max_{j,h}|(\mV_*-\boldsymbol{\Gamma})_{jh}|\right\}\\
 &=O_{\mathrm P}(\ell^8/N+\ell^4/\sqrt N)=o_{\mathrm P}(\ell^{-1/2}).
\end{align*}
The last rate follows from $\ell^9=o(N)$.

Write $K_{\bm z}(x)=\Pr(T_{\bm z}(\Ga_s)\le x)$. Applying the two smooth cutoffs at $t=x\pm v$ gives
\[
 K_{\bm z}(x-2v)-\delta_N^*
 \le\Pr_*(T_{\bm z}(\bm S^*)\le x)
 \le K_{\bm z}(x+2v)+\delta_N^* .
\]
In particular, \eqref{eq:ssanti} at thresholds $(\bm z^\top,\bm z^\top)^\top$ implies
\begin{equation}\label{eq:sbrect}
 \sup_{\bm z\in\R^p}
 \left|\Pr_*(|S_j^*|\le z_j,\ j\le p)-\Pr(|G_{sj}|\le z_j,\ j\le p)\right|
 \le\delta_N^*+Cv\sqrt{L_p}=o_{\mathrm P}(1).
\end{equation}
For $\bm z=\bm0$, $K_{\bm0}=F_{\bm0}$. Since $\ell^2/\sqrt N=o(v)$, on a data event of probability tending to one the uniform refit error on $\mathcal E$ is at most $v$. With
\[
 e_N=\delta_N^*+\Pr_*\{\big|M^*-\|\bm S^*\|_\infty\big|>v\}
 \le\delta_N^*+C/\ell
\]
on this data event, we have $e_N=o_{\mathrm P}(\ell^{-1/2})$ and
\begin{equation}\label{eq:sbbracket}
 F_{\bm0}(x-3v)-e_N\le\Pr_*(M^*\le x)\le F_{\bm0}(x+3v)+e_N .
\end{equation}
The same inequalities hold for the left limits by continuity. Equation~\eqref{eq:ssanti} bounds the uniform cdf error by $e_N+Cv\sqrt{L_p}=o_{\mathrm P}(1)$. This argument applies to arbitrary shifts by separate translation invariance.

Since $p_M^{\rm sb}=1-\Pr_*(M^*<M)$, the left-limit bound implies
\[
 \left|p_M^{\rm sb}-\{1-F_{\bm0}(M)\}\right|
 \le\sup_x|\Pr_*(M^*\le x)-F_{\bm0}(x)|=o_{\mathrm P}(1).
\]
Under $H_0$, continuity and strict increase of $F_{\bm0}$ on $[0,\infty)$ give
\[
 \sup_{0<t<1}\left|\Pr\{F_{\bm0}(M)\le t\}-t\right|
 \le\sup_x|\Pr(M\le x)-F_{\bm0}(x)|\to0
\]
by Theorem~\ref{th:sm}. Hence $p_M^{\rm sb}$ has the uniform limit.

Fix $a\in(0,1)$. On $e_N<\min(a,1-a)/2$, the two quantile levels stay in a compact subinterval of $(0,1)$. From \eqref{eq:sbbracket},
\[
 \{M\ge u_{a-e_N}+3v\}\subseteq\{p_M^{\rm sb}\le a\}
 \subseteq\{M\ge u_{a+e_N}-3v\}.
\]
By \eqref{eq:medquant}, both cutoffs differ from $u_a$ by at most $C_a e_N+3v=o_{\mathrm P}(\ell^{-1/2})$. For $\|\bb\|_\infty=O(\sqrt\ell)$ and fixed $\epsilon>0$, both random cutoffs lie within $\epsilon/\sqrt\ell$ of $u_a$ with probability tending to one. By Theorem~\ref{th:sm} and \eqref{eq:ssanti},
\[
 \left|\Pr(p_M^{\rm sb}\le a)-\{1-F_{\bb}(u_a)\}\right|
 \le \Pr(|M-u_a|\le\epsilon/\sqrt\ell)+o(1)
 \le C\epsilon+o(1).
\]
Letting $\epsilon\downarrow0$ proves the local power formula.

Under the separation condition, Theorem~\ref{th:sm} gives $M-t_p\tp\infty$ with $t_p=\sqrt{2\ln(2p)}$. On $M\ge t_p$, a Gaussian union bound yields
\[
 1-F_{\bm0}(M)\le 2p\exp(-M^2/2)=\exp\{-(M^2-t_p^2)/2\}.
\]
The right side converges to zero in probability, so $p_M^{\rm sb}\tp0$.
\end{proof}

\section{Equivalence and distinct rejection regions}\label{app:sscompare}

Use the notation of Appendix~\ref{sec:smapp} and the sign event $\mathcal E$ of Appendix~\ref{app:sb}. Set $\Delta_N=\ell^{3/2}/\sqrt N$, $B_j=\E u_{sj}^2$ and
\[
 \mB_{\rm CLP}=\E(\bm v_s\bm v_s^\top),\qquad
 \mK_{\rm CLP}=\I_p-\mA_s/c_\circ=\mH_s/a.
\]

\begin{lemma}\label{lem:twoscales}
Under Assumptions~\ref{a:model} and~\ref{a:sm} with $\tau_1\to\tau\in(0,1)$, the two population scales satisfy $w_{\circ j}\asymp\Omega_{jj}\asymp l_0^2a_j^2$ and $1\le r_j\le C$ uniformly in $j$. For arbitrary location differences,
\begin{equation}\label{eq:ssrelerr}
 \max_j\left\{
 \left|\frac{\hh w_{\circ j}}{w_{\circ j}}-1\right|
 +\left|\frac{\hh\Omega_{jj}}{\Omega_{jj}}-1\right|
 \right\}=O_{\mathrm P}(\Delta_N).
\end{equation}
The bound holds uniformly for the refits on $\mathcal E$. All the corresponding denominators are positive with probability tending to one.
\end{lemma}
\begin{proof}[Proof of Lemma~\ref{lem:twoscales}]
In the eigenbasis of $\Sig$, coordinate reflections make $\mB_{\rm CLP}$ and $\mK_{\rm CLP}$ diagonal. Since $\mJ=a(\I_p-\mK_{\rm CLP})$, Lemma~\ref{lem:smbounds} and $a=l_0c_\circ\asymp1$ give
\[
\begin{gathered}
 \Om=c_\circ^{-2}(\I_p-\mK_{\rm CLP})^{-2}\mB_{\rm CLP},\\
 0\le\|\mK_{\rm CLP}\|_{\op}=1-\lambda_{\min}(\mJ)/a\le1-c_0
\end{gathered}
\]
for a constant $c_0>0$. Comparing eigenvalues, then taking diagonals in the original coordinates, yields
\[
 w_{\circ j}=B_j/c_\circ^2\le\Omega_{jj}
 \le(1-\|\mK_{\rm CLP}\|_{\op})^{-2}w_{\circ j}.
\]
Thus $B_j\asymp a_j^2$ and the scale bounds follow from $\Omega_{jj}\asymp l_0^2a_j^2$.

The symmetrization bound in the proof of Lemma~\ref{lem:smfit}, applied to $u_{sj}^2/a_j^2$, and the bounded second moment of $z$ yield
\[
\begin{gathered}
 \E\max_j\frac{|\overline{u_{sj}^2}_g-B_j|}{a_j^2}
 \le C\sqrt{\ell/n_g}\,(\E|\bm u_s|_a^4)^{1/2}
 \le C\Delta_N,\\
 |\bar z_g-a|=O_{\mathrm P}(N^{-1/2}).
\end{gathered}
\]
Use the direction and inverse length bounds of Lemma~\ref{lem:smfit} with $(\vv,z_0)=(\bm u_s,z)$ for the data and $(\varepsilon\hh{\vv},\hh z)$ for the signed residuals. For either centering operation let $\vv',z'_0$ be the refitted direction and normalized inverse length. With $w_N=\ell/\sqrt N$ and $r_N\le\sqrt{\ell/N}$ there,
\begin{align*}
 \overline{|z'_0-z_0|}_g&\le2\overline{z_0^2}_g\|\bm t_g\|=O_{\mathrm P}(r_N),\\
 \overline{|\vv'-\vv|_a^2}_g
 &\le 8\{\overline{z_0^2}_g|\bm t_g|_a^2+\overline{z_0^2|\vv|_a^2}_g\|\bm t_g\|^2\}
 =O_{\mathrm P}(w_N^2+\ell r_N^2),\\
 \max_j\frac{|\overline{(v'_j)^2-v_j^2}_g|}{a_j^2}
 &\le\{\overline{|\vv'-\vv|_a^2}_g\,\overline{|\vv'+\vv|_a^2}_g\}^{1/2}
 =O_{\mathrm P}(w_N\sqrt\ell).
\end{align*}
The proof of Theorem~\ref{th:sb} gives these bounds uniformly on $\mathcal E$ for $\bm t_g=\bm t_g^*$. Signs preserve squared directions and lengths. Hence, both for the observations and for their refits on $\mathcal E$,
\[
\begin{gathered}
 \max_g|\hh c_g/c_\circ-1|=O_{\mathrm P}(\sqrt{\ell/N}),\\
 \max_{g,j}|\hh B_{gj}/B_j-1|=O_{\mathrm P}(\Delta_N).
\end{gathered}
\]
The ratio $\hh w_{\circ j}/w_{\circ j}$ is a convex combination of $(\hh B_{gj}/B_j)(c_\circ/\hh c_g)^2$. The proofs of Lemma~\ref{lem:smfit} and Theorem~\ref{th:sb} give the SMT bounds. All ratios to the population scales exceed $1/2$ with probability tending to one.
\end{proof}

\begin{proof}[Proof of Corollary~\ref{co:ssequiv}]
In the equicorrelation model \eqref{eq:scaleratio} gives the common squared ratio. In general, for an eigenvalue $\lambda_i$ of $\Sig$ the corresponding eigenvalue of $\mK_{\rm CLP}$ is
\[
 \frac{\lambda_i}{\tr\Sig}\,
 \frac{\E(pV_i^2D_s^{-3})}{\E D_s^{-1}}
 \le C\frac{\lambda_i}{\tr\Sig}.
\]
Indeed $\E D_s^{-1}\ge1$ and H\"older's inequality bounds the numerator by
$\{\E(pV_i^2)^4\}^{1/4}(\E D_s^{-4})^{3/4}$. The population bound in the proof of Lemma~\ref{lem:twoscales} gives
\[
 0\le\max_j(r_j-1)\le\frac{\|\mK_{\rm CLP}\|_{\op}}{1-\|\mK_{\rm CLP}\|_{\op}}
 \le C\lambda_{\max}(\Sig)/\tr\Sig .
\]
Hence $L_p\lambda_{\max}(\Sig)/\tr\Sig\to0$ implies \eqref{eq:ssproportion} with $r_\circ=1$.

Now assume \eqref{eq:ssproportion}. Write $\hh r_j=(\hh\Omega_{jj}/\hh w_{\circ j})^{1/2}$, and similarly for $\hh r_j^*$. By \eqref{eq:ssrelerr},
\[
 q_N=\max_j|\hh r_j/r_\circ-1|+
 \sup_{\mathcal E}\max_j|\hh r_j^*/r_\circ-1|
 =O_{\mathrm P}(\Delta_r+\Delta_N)=o_{\mathrm P}(L_p^{-1}).
\]
Here $\sup_{\mathcal E}$ ranges over signs in $\mathcal E$, and $L_p\Delta_N\le\ell^{5/2}/\sqrt N\to0$. The common numerators give
\begin{equation}\label{eq:ssrefit}
 |M_{\rm CLP}/r_\circ-M|\le q_N M,\qquad
 |M_{\rm CLP}^*/r_\circ-M^*|\le q_N M^*\quad\text{on }\mathcal E .
\end{equation}
For the stated shifts, Theorem~\ref{th:sm} and a Gaussian union bound give $M=O_{\mathrm P}(\sqrt{L_p})$. The first inequality therefore proves the asserted statistic approximation.

Let $v=\ell^{-3/4}$ and take $e_N$ from \eqref{eq:sbbracket}. Put
\[
\begin{gathered}
 \epsilon_N=e_N+\Pr_*(\mathcal E^c)=o_{\mathrm P}(\ell^{-1/2}),\\
 a_-=(1-q_N)/(1+q_N),\qquad a_+=1/a_- .
\end{gathered}
\]
On $q_N<1/2$, intersecting the events in \eqref{eq:ssrefit} with $\mathcal E$ and using the left limits in \eqref{eq:sbbracket} gives, for $x\ge0$,
\begin{align*}
 F_{\bm0}\left(\frac{x}{1+q_N}-3v\right)-\epsilon_N
 &\le\Pr_*(M_{\rm CLP}^*/r_\circ<x)\\
 &\le F_{\bm0}\left(\frac{x}{1-q_N}+3v\right)+\epsilon_N .
\end{align*}
At $x=M_{\rm CLP}/r_\circ$, use $(1-q_N)M\le x\le(1+q_N)M$ and compare with \eqref{eq:sbbracket} at $M$. By \eqref{eq:ssanti},
\begin{align*}
 |p_{\rm CLP}-p_M^{\rm sb}|
 &\le 2\epsilon_N+F_{\bm0}(a_+M+3v)-F_{\bm0}(a_-M-3v)\\
 &\le 2\epsilon_N+C\sqrt{L_p}(v+q_N M)=o_{\mathrm P}(1).
\end{align*}
Theorem~\ref{th:sb} gives the common null limit.

For fixed $\alpha\in(0,1)$ define, on $\epsilon_N<\min(\alpha,1-\alpha)/2$ and $q_N<1/2$,
\[
 U_N=a_+(u_{\alpha-\epsilon_N}+3v),\qquad
 D_N=a_-(u_{\alpha+\epsilon_N}-3v).
\]
If $M\ge U_N$, then $M_{\rm CLP}/r_\circ\ge(1+q_N)(u_{\alpha-\epsilon_N}+3v)$, so its bootstrap left limit is at least $1-\alpha$. Conversely, a left limit at least $1-\alpha$ implies
\[
 (1+q_N)M\ge M_{\rm CLP}/r_\circ
 \ge(1-q_N)(u_{\alpha+\epsilon_N}-3v).
\]
The corresponding bounds for SMT follow by taking $q_N=0$ in the cutoff calculation. Since $a_-\le1\le a_+$, with probability tending to one,
\[
 \{M\ge U_N\}\subseteq\{P\le\alpha\}\subseteq\{M\ge D_N\},
 \qquad P\in\{p_{\rm CLP},p_M^{\rm sb}\}.
\]
By \eqref{eq:medquant} and the Gaussian bound $u_\alpha=O(\sqrt{L_p})$,
\[
 |U_N-u_\alpha|+|D_N-u_\alpha|
 \le C(\epsilon_N+v+q_N\sqrt{L_p})=o_{\mathrm P}(L_p^{-1/2}).
\]
For any fixed $\epsilon>0$, Theorem~\ref{th:sm} and \eqref{eq:ssanti} thus give
\[
 \Pr\{\ind(p_{\rm CLP}\le\alpha)\ne\ind(p_M^{\rm sb}\le\alpha)\}
 \le\Pr\{|M-u_\alpha|\le\epsilon/\sqrt{L_p}\}+o(1)
 \le C\epsilon+o(1).
\]
Let $\epsilon\downarrow0$ and apply Theorem~\ref{th:sb} to obtain the common local power.
\end{proof}

\begin{proof}[Proof of Example~\ref{ex:ssblocks}]
Write $\uu_t=\bm1_{\mathcal I_t}/\sqrt{p\pi_t}$. The covariance is $\Sig=\sum_t p\pi_t\uu_t\uu_t^\top+p^{-2}\I_p$ since $\E W^2=1$. The radius has the law of $W\chi_p$, with independent factors and independent uniform direction. For each fixed $b$ with $p+b>0$,
\[
 \E(\chi_p/\sqrt p)^b=(2/p)^{b/2}\Gamma((p+b)/2)/\Gamma(p/2)\to1 .
\]
The moments of $W$ therefore verify Assumption~\ref{a:model} after reducing $\eta$ to at most one. In the eigenbasis with the ten block directions first,
\[\begin{gathered}
 D_s^2\ge c_0p\sum_{t=1}^{10}V_t^2,\qquad
 \sum_{t=1}^{10}V_t^2\sim{\rm Beta}(5,(p-10)/2),\\
 \E D_s^{-5}\le C p^{-5/2}\frac{\Gamma(p/2)}{\Gamma((p-5)/2)}\le C .
\end{gathered}\]
This checks Assumption~\ref{a:sm}. Multiplication by $W$ leaves $\bm v_s$ unchanged and multiplies $c_\circ$ and $\mA_s$ by $\gamma^{-1}$. Hence $r_j$ is unchanged and $\sqrt{\Omega_{jj}}$ is multiplied by $\gamma$. We first calculate the population scales at $W=1$.

Set $Q_p=\|\bm e\|^2/p$, $Q=\sum_t\pi_t Z_t^2$. The model gives
\[\begin{gathered}
 Q_p-Q=\frac{2}{p^2}\sum_t Z_t\sum_{j\in\mathcal I_t}\xi_j
       +\frac{1}{p^3}\sum_j\xi_j^2=O_{\mathrm P}(p^{-3/2}),\\
 \frac{\uu_t^\top\bm e}{\sqrt p}=\sqrt{\pi_t}Z_t+O_{\mathrm P}(p^{-3/2}).
\end{gathered}\]
By the spectral decomposition, $Q_p$ stochastically dominates $\chi^2_{10}/20$, so $\sup_p\E Q_p^{-b}<\infty$ for $0<b<5$. Define
\[
 c_\infty=\E Q^{-1/2},\qquad T_t=\E(Z_t^2/Q),\qquad
 d_t=\pi_t\E(Z_t^2Q^{-3/2})/c_\infty .
\]
The variables $(\uu_t^\top\bm v_s)^2$ are bounded by one and $Q_p^{-1/2}$ is bounded in $L^2$. Thus convergence in probability and uniform integrability give
\begin{align*}
 \sqrt p\,c_\circ&=\E Q_p^{-1/2}\to c_\infty,\\
 \uu_t^\top\mB_{\rm CLP}\uu_t&=\E(\uu_t^\top\bm v_s)^2\to\pi_t T_t,\\
 \uu_t^\top\mK_{\rm CLP}\uu_t
 &=\E\{Q_p^{-1/2}(\uu_t^\top\bm v_s)^2\}/(\sqrt p\,c_\circ)\to d_t.
\end{align*}
For a unit vector $\xx$ orthogonal to all ten block directions, $p\xx^\top\bm e\sim N(0,1)$. For $b=1,3/2$,
\[
 \E\{(\xx^\top\bm e)^2 Q_p^{-b}/p\}
 \le p^{-1}\{\E(\xx^\top\bm e)^4\,\E Q_p^{-2b}\}^{1/2}
 \le C p^{-3}.
\]
On the complement, $\mB_{\rm CLP},\mK_{\rm CLP},\Om$ have operator norms $O(p^{-3}),\allowbreak O(p^{-3}),\allowbreak O(p^{-2})$ by Lemma~\ref{lem:twoscales}. For $j\in\mathcal I_t$, only $\uu_t$ among the block directions has a nonzero $j$th coordinate, with square $1/(p\pi_t)$. Thus
\begin{align*}
 w_{\circ j}
 &=\frac{\uu_t^\top\mB_{\rm CLP}\uu_t}{p\pi_t c_\circ^2}+O(p^{-2})
   \longrightarrow T_t/c_\infty^2,\\
 \Omega_{jj}
 &=\frac{\uu_t^\top\mB_{\rm CLP}\uu_t}
 {p\pi_t c_\circ^2(1-\uu_t^\top\mK_{\rm CLP}\uu_t)^2}+O(p^{-2})
 \longrightarrow \frac{T_t}{c_\infty^2(1-d_t)^2}.
\end{align*}
All $d_t$ are positive and $\sum_t d_t=1$. Thus $r_{[t]}=(1-d_t)^{-1}$ and $\omega_t=r_{[t]}\sqrt{T_t}/c_\infty$.

Using $Q^{-3/2}=\Gamma(3/2)^{-1}\int_0^\infty y^{1/2}\exp(-yQ)\,dy$ and independence gives
\[
 d_t=\frac{1}{c_\infty\Gamma(3/2)}
 \int_0^\infty y^{1/2}\frac{\pi_t}{1+2y\pi_t}
       \prod_{a=1}^{10}(1+2y\pi_a)^{-1/2}\,dy .
\]
The product is common to all $t$, and $x/(1+2yx)$ is strictly increasing in $x>0$. Consequently $r_{[1]}>r_{[2]}=\cdots=r_{[10]}$.

To evaluate the constants, let $S=\sum_t Z_t^2$, $U=Z_1^2/S$ and $L(u)=1/20+u/2$. Then $S\sim\chi^2_{10}$ and $U\sim{\rm Beta}(1/2,9/2)$ are independent and $Q=SL(U)$. Define
\[\begin{gathered}
 f_1(u)=u,\qquad f_t(u)=(1-u)/9\quad(t>1),\\
 \mathcal B(f)=\frac{\Gamma(5)}{\Gamma(1/2)\Gamma(9/2)}
 \int_0^1\!f(u)u^{-1/2}(1-u)^{7/2}\,du .
\end{gathered}\]
By symmetry, $\E(Z_t^2/S\mid U,S)=f_t(U)$. Integrating out $S$ yields
\[
\begin{gathered}
 c_\infty=\frac{\Gamma(9/2)}{\sqrt2\,\Gamma(5)}\mathcal B(L^{-1/2}),\\
 T_t=\mathcal B(f_t/L),\qquad d_t=\pi_t\frac{\mathcal B(f_t L^{-3/2})}{\mathcal B(L^{-1/2})}.
\end{gathered}
\]
These integrals give $c_\infty\simeq1.19711$ and \eqref{eq:ssblockscale}.

Restore the scale $W$. It leaves $\boldsymbol{\Gamma}$ unchanged. The Gaussian vector with covariance $\Om$ has independent components in the common eigenbasis. Standardizing each original coordinate gives, for $j\in\mathcal I_t$,
\[
\begin{gathered}
 G_{sj}=\lambda_{t,p}G_t+\epsilon_j^{\perp},\qquad \lambda_{t,p}=\frac{(\uu_t^\top\Om\uu_t)^{1/2}}{\sqrt{p\pi_t\Omega_{jj}}}\to1,\\
 \max_j\E(\epsilon_j^\perp)^2=O(p^{-2}).
\end{gathered}
\]
Here $G_1,\ldots,G_{10}$ are independent standard normals. The variance bound follows from the estimate on the complement and $\min_j\Omega_{jj}\asymp1$. The Gaussian union bound gives $\max_j|\epsilon_j^\perp|=O_{\mathrm P}(p^{-1}\sqrt{L_p})$. Since $b_j=\gamma\omega_t\theta_t/\sqrt{\Omega_{jj}}$,
\[
 \max_t\max_{j\in\mathcal I_t}(|b_j-\theta_t|+|r_j-r_{[t]}|)\to0 .
\]
Thus, for $\mathcal T_p(\xx)=(\max_j r_j|x_j|,\|\xx\|_\infty)$,
\[
 \mathcal T_p(\Ga_s+\bb)\td
 \left(\max_t r_{[t]}|G_t+\theta_t|,\ \max_t|G_t+\theta_t|\right).
\]

In the expansions of Theorems~\ref{th:sm} and~\ref{th:sb}, replacing the estimated ratios by $r_j$ costs $O_{\mathrm P}(\Delta_N\sqrt\ell)$ by Lemma~\ref{lem:twoscales}, since $\|\bm Y+\bb\|_\infty+\sup_{\mathcal E}\|\bm S^*\|_\infty=O_{\mathrm P}(\sqrt\ell)$. Thus
\begin{align*}
 E_N:=\|(M_{\rm CLP},M)-\mathcal T_p(\bm Y+\bb)\|_\infty
 &=O_{\mathrm P}(\ell^2/\sqrt N),\\
 E_N^*:=\sup_{\mathcal E}\|(M_{\rm CLP}^*,M^*)-\mathcal T_p(\bm S^*)\|_\infty
 &=O_{\mathrm P}(\ell^2/\sqrt N).
\end{align*}
For any $x,y\in\R$, including a negative cutoff,
\[\begin{gathered}
 \{\mathcal T_p(\xx)\le(x,y)\}
 =\bigcap_j\{|x_j|\le z_j(x,y)\},\quad
 z_j(x,y)=\min(x/r_j,y),\\
 |z_j(x+v,y+v)-z_j(x,y)|\le |v|.
\end{gathered}\]
Use the rectangle bound in the proof of Theorem~\ref{th:sm} after translating by $\bb$ and \eqref{eq:sbrect} for the signed sum. Denote the rectangle errors by $d_N,d_N^*$. For $v>0$, \eqref{eq:ssanti} bounds the two uniform cdf errors relative to their Gaussian targets by
\[
\begin{gathered}
 d_N+\Pr(E_N>v)+Cv\sqrt{L_p},\\
 d_N^*+\Pr_*(\mathcal E^c)+\ind\{E_N^*>v\}+Cv\sqrt{L_p}.
\end{gathered}
\]
Set $v=K\ell^2/\sqrt N$. For fixed $K$, $v\sqrt{L_p}\to0$ and $\Pr_*(\mathcal E^c)\le C/\ell$. Taking $N\to\infty$ and then $K\to\infty$ proves the two joint limits.

For $D\in\{\mathrm{CLP},\mathrm{SMT}\}$, let $M_D$ denote the observed maximum, with $M_{\rm SMT}=M$, and write $F_D^*$ and $F_D$ for the conditional bootstrap cdf and limiting null cdf. Each $F_D$ is continuous, and strictly increasing on $(0,\infty)$ by the independent normal representation. Thus
\[
 \sup_x|F_D^*(x-)-F_D(x)|\vee\sup_x|F_D^*(x)-F_D(x)|\tp0 .
\]
To see this, use monotonicity on a finite quantile grid of $F_D$ and then let its mesh in probability shrink to zero.
For $q_D=F_D^{-1}(1-\alpha)$ and $0<\epsilon<q_D$, with probability tending to one,
\[\begin{gathered}
 F_D^*(q_D-\epsilon)<1-\alpha<F_D^*((q_D+\epsilon)-),\\
 \{M_D\ge q_D+\epsilon\}\subseteq
 \{1-F_D^*(M_D-)\le\alpha\}\subseteq\{M_D>q_D-\epsilon\}.
\end{gathered}\]
The shifted limiting maxima have no atoms at $q_D$. Letting $\epsilon\downarrow0$ therefore gives joint convergence of both decisions. Independence of the ten Gaussian coordinates gives
\begin{align*}
 \lim\Pr_{\bm\theta}(D\text{ rejects})&=1-H_{\bm\theta}(\bm\zeta_D),\\
 \lim\Pr_{\bm0}(\text{decisions differ})
 &=2\{1-\alpha-H_{\bm0}(\bm\zeta_{\rm CLP}\wedge\bm\zeta_{\rm SMT})\}.
\end{align*}
The second identity subtracts twice the probability of joint acceptance from the sum of the two acceptance probabilities.
The null equations reduce to
\[
\begin{gathered}
 q_{\rm SMT}=\Phi^{-1}\left(\frac{1+(1-\alpha)^{1/10}}{2}\right),\\
 \prod_{t=1}^{10}\{2\Phi(q_{\rm CLP}/r_{[t]})-1\}=1-\alpha .
\end{gathered}
\]
These give the reported half-widths and probabilities by substitution. Since $r_{[1]}>r_{[2]}=\cdots=r_{[10]}$, equal null mass and strict increase in every positive half-width force
\[
 \zeta_{{\rm CLP},1}<q_{\rm SMT}<\zeta_{{\rm CLP},2}.
\]
Otherwise one rectangle would strictly contain the other. Both differences contain open sets of positive normal probability, proving strict positivity of the disagreement probability.

If only $\theta_t\ne0$, symmetry and the normal likelihood ratio give
\[\begin{gathered}
 \frac{H_{\bm\theta}(\bm\zeta_D)}{1-\alpha}
 =\frac{\Phi(\zeta_{D,t}-\theta_t)-\Phi(-\zeta_{D,t}-\theta_t)}{2\Phi(\zeta_{D,t})-1}
 =e^{-\theta_t^2/2}A_{\theta_t}(\zeta_{D,t}),\\
 A_b(h)=\E\{\cosh(bG_t)\mid |G_t|\le h\}.
\end{gathered}\]
For $b\ne0$ and $h>0$, $\cosh(bx)$ increases strictly with $|x|$. With $\phi=\Phi'$,
\[
 A_b'(h)=\frac{2\phi(h)}{2\Phi(h)-1}\{\cosh(bh)-A_b(h)\}>0 .
\]
The smaller half-width in the affected block therefore yields strictly smaller acceptance probability at the same null size. CLP has strictly higher power for $t=1$, and SMT has strictly higher power for $t>1$.
\end{proof}

\section{The weighted Cauchy rule}\label{app:joint}

\begin{proof}[Proof of Theorem~\ref{th:outer}]
Write $X_j=\cot(\pi P_j)$ for $j=r,s$, with the endpoints in \eqref{eq:outer}. For $x\in\R$ and $y=y_\alpha(x)$, $wx+(1-w)y=t_\alpha$ gives
\[
 \{X_r\ge x\}\cap\{X_s\ge y\}\ \subseteq\ \{T\ge t_\alpha\}\
 \subseteq\ \{X_r\ge x\}\cup\{X_s\ge y\}.
\]
For local shifts, integrate the bounded conditional probability error of Theorem~\ref{th:power} and apply Theorem~\ref{th:sb} at level $r(y)$ to obtain
\[
\begin{gathered}
 \Pr(X_r\ge x)=\Pr(P_r\le r(x))=\pi_r(x)+o(1),\\
 \Pr(X_s\ge y)=\pi_s(y)+o(1).
\end{gathered}
\]
The intersection and union bounds yield \eqref{eq:powerbounds}.

For arbitrary shifts, \eqref{eq:powerexp} gives $\max_b(-Z_b)_+=O_{\mathrm P}(1)$, so $C$ is bounded below in probability. For $K>0$, Lemma~\ref{lem:cont} gives
\[\begin{gathered}
 d_K=\min_{\RR\in\mathcal R_+}\mathcal F_{\RR}(-K)>0,\\
 \Pr(P_r\ge1-d_K/2)
 \le \Pr(C<-K)+
 \Pr\left\{\sup_x|\mathcal F_{\hh{\RR}}(x)-\mathcal F_{\RR}(x)|\ge d_K/2\right\}.
\end{gathered}\]
The second term vanishes by \eqref{eq:fitcdf}. Letting $K\to\infty$ gives
\[
 \lim_{a\downarrow0}\limsup_N\Pr(P_r\ge1-a)=0.
\]

For $\|\bb\|_\infty=O(\sqrt\ell)$, Anderson's inequality \citep[Theorem~1]{anderson} on symmetric boxes and Theorem~\ref{th:sb} give
\[
 F_{\bb}(x)\le F_{\bm0}(x),\qquad
 \Pr(P_s>1-a)\le a+o(1).
\]
The Gaussian density is even with convex level sets. For singular laws, add vanishing isotropic noise and use continuity on the box boundaries. If $\|\bb\|_\infty/\sqrt\ell\to\infty$, then
\[
 \|\bb\|_\infty-\sqrt{2L_p}\to\infty,\qquad P_s\tp0
\]
by Theorem~\ref{th:sb}. Every subsequence has a further subsequence on which the ratio is bounded or diverges. Consequently, for arbitrary shifts,
\[
 \min(X_r,0)+\min(X_s,0)=O_{\mathrm P}(1).
\]
For each fixed $a\in(0,1)$ the fitted $Q_a(\hh{\RR})$ is tight by Lemma~\ref{lem:cont}. Theorems~\ref{th:power} and~\ref{th:sb} give
\[
\begin{gathered}
 \max_b h_b\tp\infty\ \Longrightarrow\ P_r\tp0,\\
 \|\bb\|_\infty-\sqrt{2L_p}\to\infty\ \Longrightarrow\ P_s\tp0.
\end{gathered}
\]
Since both weights are positive and the negative parts are tight, either condition yields $T\tp\infty$ and thus $P_{\rm C}\tp0$.
\end{proof}

\end{document}